%% file: main.tex
\documentclass[rmp,aps,twocolumn,amsmath,amssymb,longbibliography,floatfix]{revtex4-2}
\usepackage[utf8]{inputenc}
\usepackage{graphicx}
\usepackage{color}
\usepackage{soul}
\usepackage{hyperref}
\usepackage{tabularx}
\usepackage{miller} 

\newcommand{\simlt}
      {\ifmmode       { \raisebox{-.8em}{$<$}\atop\sim}
         \else        {$\raisebox{-.8em}{$<$}\atop\sim$}
      \fi}

\newcommand{\singlecolumnwidth}{\columnwidth}
\newcommand{\doublecolumnwidth}{\textwidth}

\usepackage{etoolbox}

\graphicspath{{./Figures/}}

\usepackage[version=4]{mhchem}

\begin{document}

\title{From surface spectroscopy to macroscopic properties in quantum materials: the strontium ruthenates as model systems}

\author{Carolina A. Marques}
\email[Correspondence to: ]{carolina.a.marques@tecnico.ulisboa.pt.}
\affiliation{CeFEMA and LapMET, Instituto Superior Técnico, Universidade de Lisboa, Av. Rovisco Pais, 1049-001 Lisboa, Portugal}
\affiliation{SUPA, School of Physics and Astronomy, University of St Andrews, North Haugh, St Andrews, KY16 9SS, United Kingdom}
\author{Luke C. Rhodes}
\affiliation{SUPA, School of Physics and Astronomy, University of St Andrews, North Haugh, St Andrews, KY16 9SS, United Kingdom}
\author{Phil D. C. King}
\affiliation{SUPA, School of Physics and Astronomy, University of St Andrews, North Haugh, St Andrews, KY16 9SS, United Kingdom}
\author{Peter Wahl}
\affiliation{SUPA, School of Physics and Astronomy, University of St Andrews, North Haugh, St Andrews, KY16 9SS, United Kingdom}
\affiliation{Physikalisches Institut, Universität Bonn, Nussallee 12, 53115 Bonn, Germany}

\begin{abstract}
Quantum materials harbour a plethora of ground states that are often in close proximity to each other and can be manipulated with modest stimuli, such as magnetic field or strain. However, understanding the fundamental physics of these materials is challenging due to their intertwined orders, complex chemistry and crystallography, including, e.g., intrinsic chemical inhomogeneity, as in the case of high temperature superconductors, and high sensitivity of their properties to structural details. This tunability is what leads to the exotic electronic states that make these materials worthy objects for experimental and theoretical studies, while promising a more energy-efficient platform for future technologies. The strontium ruthenates are a class of materials that covers a wide range of the properties of quantum materials: from unconventional superconductivity via quantum criticality and metamagnetism to itinerant ferromagnetism. Recent years have shown that while their surfaces tend to exhibit properties subtly and sometimes dramatically different from the bulk phenomena, they are an ideal playground to establish an understanding of the interplay of low energy electronic structure and the correlated phenomena found in them. These systems constitute model systems in which correlated phenomena can be studied in parameter regimes unreachable in their bulk counterparts. Progress in advanced spectroscopic techniques to establish the surface electronic structure, in particular angle-resolved photoemission spectroscopy and scanning tunneling microscopy, have enabled detailed insights into these properties. In this review, we provide an overview of recent progress in characterisation and understanding of the surface phenomena in strontium ruthenates, and the implications for their bulk properties.
\end{abstract}

\maketitle

\tableofcontents

\section{Introduction}

A key challenge in current research of quantum materials is bringing the properties of interest into parameter regimes that are useful. This is partially a materials science challenge, to, e.g., grow materials of the right composition or in the right form to be suitable for applications, but also one of understanding: The pathway to harness the properties of a material for embedding in technological devices runs through the understanding of the fundamental physical mechanisms responsible for the properties of interest - or as Max Planck put it, "insight must precede application". 

Quantum materials, where the electronic degrees of freedom dominate the ground state properties, host a range of technologically highly attractive properties. These include, for example, superconductivity at ambient pressure above the boiling point of liquid nitrogen\cite{Wu1987}, or large magnetoresistance\cite{jin_thousandfold_1994}, promising highly energy efficient devices\cite{larbalestier_high-tc_2001,manipatruni_scalable_2019,holmes_energy-efficient_2013} and fast switching rates for computational applications\cite{ahn_electric_2003,yang_oxide_2011,olejnik_terahertz_2018}. 
Yet, exploiting these properties in applications has been hampered by a combination of a lack of understanding of the underlying mechanisms responsible for them and their often complicated materials science. As an example, despite thousands of superconducting materials having been discovered, the conditions at which the superconducting phase occurs are often unsuitable to be technologically useful and economically viable, be it because it occurs at low temperatures or very high pressures, or because critical current densities do not reach technologically useful levels.  

The understanding of the ground state properties of quantum materials is so far challenging because of the importance of electron-electron interactions. The consequences of the interaction effects can be dramatic, such as, for example, through the occurrence of high-temperature superconductivity\cite{lee_doping_2006,keimer_quantum_2015}, the formation of heavy electronic states\cite{steglich_superconductivity_1979,stewart_heavy-fermion_1984,de_medici_janus-faced_2011} or exotic ordered states\cite{kivelson_electronic_1998,borzi_formation_2007,mydosh_hidden_2014}.

A theoretical description of these properties would ideally connect the macroscopic properties and how they depend on external parameters to microscopic phenomena, e.g., the crystal structure to details of the electronic states in the material. The macroscopic properties are often well studied, however, the details of the electronic states are harder to come by. While quantum oscillations measurements provide a powerful tool to characterize the properties of the Fermi surface in the bulk of the material, most spectroscopic methods that provide information about the energy dependence of the electronic states, are limited to a near surface region. 

On the theoretical side, in many materials the electronic interactions can be treated at a mean-field level\cite{Hohenberg1964}, i.e. one simply considers individual electrons existing in a charge background with some corrections (for example through the local density approximation\cite{Kohn1965}). Such description, e.g. within Density Functional Theory (DFT), has enabled practically predictive capabilities for many materials. However, in correlated materials this treatment is not sufficiently accurate due to strong electron-electron interactions which need to be treated in a true many-body picture. The mean field treatment remains surprisingly successful in capturing some aspects, such as the Fermi surface or the ground state crystal structure.  
The theoretical description of real materials by methods that include these correlation effects however still faces challenges: on one hand of a practical nature, because capturing the low energy electronic structure for multi-orbital systems is numerically extremely challenging, and for some aspects, such as a full treatment of electron-phonon coupling in correlated materials, we still lack quantitative methods. 
It is probably a safe bet that filling these gaps will hold the key to understanding many of the properties of strongly correlated electron materials, including an understanding of high-temperature superconductivity. Notably, the original motivation by Bednorz and M\"uller for studying these materials was an expectation for strong electron-lattice coupling.\cite{bednorz_perovskite-type_1988}

\begin{figure}
\includegraphics[width=\singlecolumnwidth]{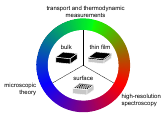} 
\caption{\textbf{Trilemma of quantum materials.} Challenge in obtaining a full description of the properties of quantum materials, connecting microscopic theory, high-resolution spectroscopic information and thermodynamic properties. It is mostly possible to obtain two of these for the same sample, with the third being challenging to get.}
\label{qmtrilemma}
\end{figure}

To obtain a quantitative understanding of the physics of quantum materials requires establishing the connection between their thermodynamic and transport properties, microscopic electronic structure and a theoretical model connecting the two. In practice, when trying to obtain all three of them, one is often faced with practical limitations which one might refer to as the \emph{quantum materials trilemma} (see Fig.~\ref{qmtrilemma}). While for high-quality single crystals, precise thermodynamic and transport measurements can be performed and linked with materials-specific theoretical models, high-resolution spectroscopic information, to map out the bulk electronic structure, is difficult due to the surface sensitivity of techniques such as angle-resolved photoemission spectroscopy (ARPES) and scanning tunneling microscopy (STM). Thin films, needed for incorporation into devices, can be studied both by surface-sensitive high-resolution electron spectroscopies and thermodynamic and transport methods, but a full microscopic theoretical description requires detailed structural knowledge of the epitaxial strain, interfacial reconstructions, coupling to the substrate and structural inhomogeneities.
For the surface of single crystals, STM and ARPES provide exceptionally detailed spectroscopic information about the electronic structure which can be compared to microscopic theoretical models including the full many body interactions once structural relaxations and reconstructions have been accounted for, but isolating the surface contribution from that of the bulk in thermodynamic and transport measurements is extremely challenging. This is the sector this review discusses, specifically for the strontium ruthenates.

\subsection{The ruthenates - a model system for correlated electron physics}

\begin{figure*}
\includegraphics[width=\doublecolumnwidth]{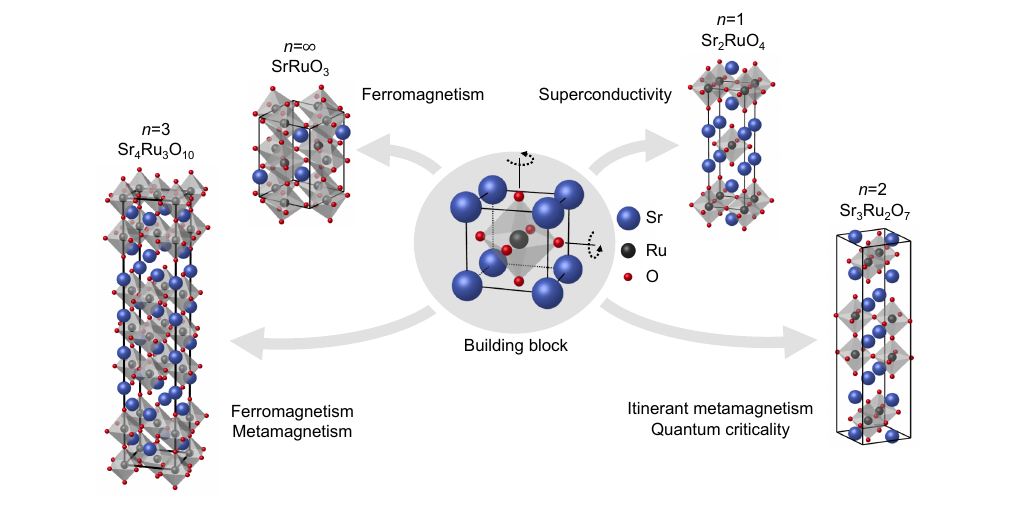} 
\caption{\textbf{Ruddlesden-Popper series of the Strontium Ruthenates.} The Ruddlesden-Popper series builds on an elementary block of \ce{SrRuO3} stacked in different basic units consisting of $n=1,2,3,...,\infty$ consecutive layers of \ce{RuO2} separated by \ce{SrO} layers. As the number of \ce{RuO6} octahedra per layer increases, the octahedra acquire first in-plane rotations ($n=2,3$) and in the $n\rightarrow\infty$ layer compound \ce{SrRuO3}, both in-plane rotations and out-of-plane tilts. The rotations and tilts result in changes to the unit cell of the crystal and its symmetries, giving rise to drastic changes to the ground state, from a superconductor ($n=1$), to itinerant metamagnetism close to a quantum critical point ($n=2$), and itinerant ferromagnetism ($n=3,\infty$).}
\label{crystalstructure}
\end{figure*}

To improve our understanding of electronic correlations, we need a system with a well-known ground state, ideally a Fermi liquid, that has electronic properties highly susceptible to small perturbations. One could think that the high-$T_\mathrm c$ cuprates would allow this as their electronic structure can be well accounted for by a one-band model. However, the ground state of the pristine compound is already in a highly correlated state, being a Mott insulator with a large energy gap that hinders any emergent phase to be stabilized using small perturbations. To reach superconductivity and, ultimately, a Fermi liquid state, considerable amounts of doping are required, leading to significant disorder. The resulting breaking of translational symmetry and broadening of the electronic states makes it difficult to disentangle correlation effects from the inhomogeneity and relate the properties of the low-energy electronic states to the macroscopic properties.

To establish an understanding of the physics of quantum materials it is desirable to have model systems that are clean, with a ground state that can be tuned by an external parameter other than doping, have anisotropic electronic properties to minimise three-dimensional effects, and where both the ground state properties as well as the low energy electronic structure can be established spectroscopically with high accuracy. A comprehensive description of the phenomena would capture both the low-energy electronic structure and how electron correlations result in stabilisation of different ground states dependent on an external tuning parameter.

The strontium ruthenate family provides such model systems, summarised in Figure~\ref{crystalstructure}:
\begin{enumerate}
    \item They exhibit a wide range of ground states in systems with similar crystal structure, built from the same building block;
   \item Electron-electron correlations play an important role in determining macroscopic properties;     
    \item The ground state can be controlled by subtle distortions to the crystal structure and modest values of magnetic field already in the pristine compound;
    \item Ultra-clean single-crystal samples are available;
    \item The transport properties are anisotropic, revealing a quasi two-dimensional nature of the electronic structure.
    \item The crystals cleave well and have high-quality non-polar surfaces, enabling high-quality spectroscopic data to be taken.
\end{enumerate}

The strontium ruthenates belong to a Ruddlesden-Popper series of layered perovskite transition metal oxides with stoichiometry \ce{Sr_{n+1}Ru_{n}O_{3n+1}} (Fig.~\ref{crystalstructure}). The members of the series can be built using the same \ce{SrRuO3} building block, with a Ru atom in the centre of an octahedron of oxygen atoms in a cube with Sr atoms at its corners. Using these elementary building blocks, one can build layers of $n$ corner-sharing \ce{RuO6} octahedra stacked along the $c$ direction separated by a pair of \ce{SrO} layers. The single layer, $n=1$, compound \ce{Sr2RuO4} has one \ce{RuO6} octahedron per layer, the double layer, $n=2$, compound \ce{Sr3Ru2O7} two \ce{RuO6} octahedra per layer and so on until the $n\rightarrow\infty$ compound \ce{SrRuO3} is reached, which consists of corner-sharing \ce{RuO6} octahedra in all three spatial dimensions. While the $n\rightarrow\infty$ compound has fairly isotropic properties, the $n=1,2, 3$ compounds cleave comparatively easily between the \ce{SrO} layers, making them suitable for surface characterizations.

As we progress through the series, each member exhibits distinct correlated ground states in the bulk: \ce{Sr2RuO4} ($n=1$) is an unconventional superconductor\cite{maeno_superconductivity_1994}, which is an unconventional superconductor with an unknown superconducting order parameter currently under debate\cite{rice_sr_1995,ishida_spin-triplet_1998,luke_time-reversal_1998, pustogow_constraints_2019, steppke_strong_2017, chronister2021evidence}, \ce{Sr3Ru2O7} ($n=2$) is a Fermi liquid that undergoes a metamagnetic transition\cite{perry_metamagnetism_2001}, including evidence for quantum criticality\cite{grigera_magnetic_2001} and an exotic electron nematic state\cite{borzi_formation_2007}, and \ce{Sr4Ru3O10} ($n=3$) is a ferromagnet with metamagnetic behaviour\cite{crawford_structure_2002}. Finally, \ce{SrRuO3} ($n\rightarrow\infty$), is an itinerant ferromagnet\cite{callaghan_magnetic_1966}, widely used as an epitaxial electrode in oxide devices.\cite{eom1992single, eom1993fabrication, koster2012structure} The increasingly fragile ferromagnetism with reduced $n$ was early on interpreted as evidence for the importance of ferromagnetic fluctuations for the superconductivity of \ce{Sr2RuO4} and used to argue for the importance of spin-triplet pairing in this compound\cite{rice_sr_1995}.

Evidence for the importance of electronic correlations in the strontium ruthenates comes not only from the emergent phases that form in them, but already from the electronic contribution to the specific heat - the traditional measure of `heavy fermion' behaviour. In the strontium ruthenates, the electronic contribution to the specific heat $C_\mathrm N=\gamma T$, ranges from $\gamma=20\frac{\mathrm{mJ}}{\mathrm{mol(Ru)}\mathrm{K}^2}$ in \ce{Sr4Ru3O10} to $\gamma=110\frac{\mathrm{mJ}}{\mathrm{mol(Ru)}\mathrm{K}^2}$ in \ce{Sr3Ru2O7} at zero magnetic field\cite{deguchi_gap_2004,obermair_magnetic_2005,rost_thermodynamics_2011,lin_specific_2004}, where from the free electron model one would expect a value of $\gamma$ that is about an order of magnitude smaller. This has also been revealed by ARPES measurements, where the measured electronic dispersions show significantly renormalised quasiparticle velocities as compared to DFT calculations.\cite{tamai_fermi_2008, allan_formation_2013, tamai_high-resolution_2019,ngabonziza_layer-dependent_2025} 
When Sr is substituted by Ca, an isoelectronic substitution, the $n=1$ and $n=2$ members of the Ruddlesden-Popper series exhibit transitions to Mott insulating ground states\cite{nakatsuji_quasi-two-dimensional_2000} or through a number of magnetic orders to a bad metal with heavy quasi-particles\cite{cao_multiple_1997,puchkov_layered_1998,qu_unusual_2008}, as expected in the presence of strong electron-electron correlations. The formation of these correlated phases is concomitant with structural modifications, hinting at an important role of small structural distortions in the properties of the ruthenates.

\subsection{High-purity samples and anisotropic transport}
\label{subsect:highpurity}

\begin{figure}
\includegraphics[width=\singlecolumnwidth]{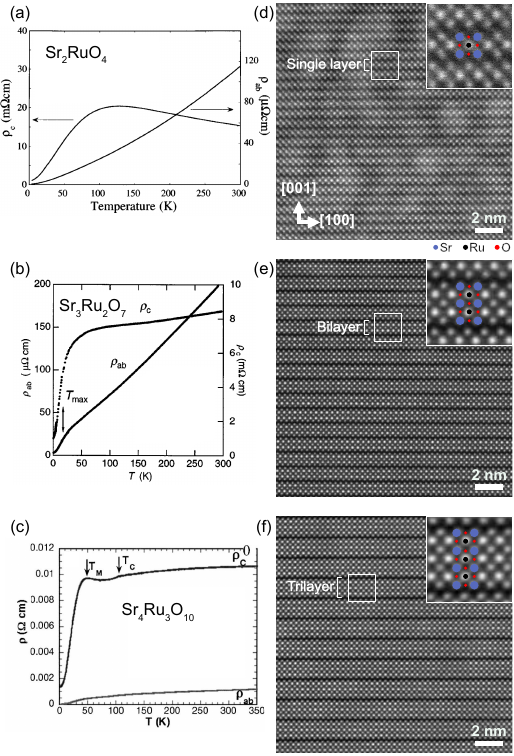} 
\caption{\textbf{Highly anisotropic transport and layered structure at the atomic scale.} (a-c) Out-of-plane resistivity $\rho_c$ and in-plane resistivity $\rho_{ab}$ of \ce{Sr2RuO4}, \ce{Sr3Ru2O7} and \ce{Sr4Ru3O10}, respectively, as a function of temperature showing Fermi liquid behaviour at low temperatures and anisotropy from $\rho_c/\rho_{ab}\approx1400$ in \ce{Sr2RuO4} to $\rho_c/\rho_{ab}\approx300$ in \ce{Sr3Ru2O7} and \ce{Sr4Ru3O10}. Panel (a) adapted from ref.~\cite{hussey_normal-state_1998}, (b) from ref.~\cite{ikeda_ground_2000}, and (c) from ref.~\cite{cao2003competing}. (d-f) Cross-sectional TEM images of \ce{Sr2RuO4}, \ce{Sr3Ru2O7} and \ce{Sr4Ru3O10}, respectively, showing the layered structure of each compound. Insets in (d-f) show a close-up with the atomic structure overlayed (black: ruthenium, blue: strontium red: oxygen).(panel (d) adapted from ref.~\cite{marques_magneticfield_2021}, (e) from ref.~\cite{marques_atomic-scale_2022}, and (f) from ref.~\cite{benedicic_interplay_2022}).}
\label{temstructure}
\end{figure}

The refinement of the growth of single crystals of the strontium ruthenates has enabled well-controlled growth of the $n=1,2, 3$ members of the series. Especially for the $n=1$ and $n=2$ members, samples with very high residual resistivity ratios (RRR$\gg 100$) have been grown,\cite{Kikugawa2015} evidencing ultra-low defect concentrations\cite{mackenzie_extremely_1998,perry_systematic_2004,grigera_disorder-sensitive_2004}, while high-quality samples of $n=3$ have also been reported.\cite{fittipaldi_crystal_2007}. It has been shown that also eutectics consisting of alternating layers of, for example, the $n=1$ and $n=2$ members\cite{fittipaldi_superconducting_2009} can be grown, creating effectively bulk heterostructure.

All three members with $n=1, 2, 3$ show Fermi liquid behaviour at low temperatures and highly anisotropic transport properties, Fig.~\ref{temstructure}(a-c), with high resistivity anisotropy between the $c$ and $ab$-plane directions. The resistivity anisotropy at low temperatures in \ce{Sr2RuO4} is up to $\rho_c/\rho_{ab}\approx1400$, with clean crystals reaching $\mathrm{RRR}\sim 800$\cite{mackenzie_extremely_1998}. In \ce{Sr3Ru2O7}, the resistivity anisotropy is $\rho_c/\rho_{ab}\approx300$ (at $T=0.3\mathrm K$) and the highest quality samples show $\mathrm{RRR}\sim 1000$\cite{perry_systematic_2004}, while in \ce{Sr4Ru3O10} an RRR=160\cite{xu_magnetic_2007} and $\rho_c/\rho_{ab}\approx380$\cite{zhou_electronic_2005} is observed. It reflects a highly two-dimensional nature of the electronic structure in these materials, as well as the incredibly high quality of the available samples.

The layered structure of single crystal samples of strontium ruthenates is directly seen in cross-sectional slices along the $c$-axis using transmission electron microscopy (TEM). The images allow characterization of inclusions of other species and intergrowth.
Fig.~\ref{temstructure}(d-f) show TEM images of single crystals of the $n=1\ldots 3$ members of the Ruddlesden-Popper series of the strontium ruthenates, showing clearly the structure with one to three $\ce{RuO2}$ layers and no evidence of inclusions of other members, stacking faults or larger defects.

The combination of high quality samples and highly two-dimensional electronic structure allow for a systematic study and deep understanding of their electronic structure, and enable exploration of how different parameters and interactions change it, including the role of electronic correlations, allowing us to make a link to macroscopic properties. 

\subsection{The surface as a laboratory for emergent phenomena}
Ever since the advent of high-resolution surface spectroscopies and their application to strongly correlated electron materials, the question has lingered what the impact of the surface is on the correlated states. It is well-known that the surface of high-quality single crystals can undergo significant reconstruction, with one of the most prominent examples, due to the technological applications of silicon, being the $(7\times 7)$-reconstruction of the Si(111) surface.\cite{Binnig1983} In multi-component materials, different surface terminations may result in different correlated states in the surface layer.

In general, the surface can result in a number of structural modifications with striking consequences for the electronic structure:
\begin{enumerate}
\item The broken structural inversion symmetry at the surface, in combination with spin-orbit coupling, results in Rashba physics of the surface electronic system, where the spin-degeneracy is lifted\cite{bychkov_properties_1984,LaShell_au111_1996}. The consequence is a spin splitting, however without time-reversal symmetry breaking.

\item Surface relaxation is the most common impact of the surface on the crystal structure, found at the surface of practically any material. The presence of the surface results in small, often negligible, change in the positions of the atoms in the near-surface region. This will typically result in rather small changes in the band structure, which however in correlated materials should not be taken for granted due to their sensitivity to structural details. In some materials, the surface relaxation is not limited to the top layer\cite{sokolov_trends_1984}.

\item Surface reconstruction is a reduction of the translational symmetry in the surface layer and leads to a change in the surface Brillouin zone. The accompanying back-folding of the electronic states results in hybridization gaps and often significant changes to the band structure.

\item In some materials, the surface will be polar, i.e. not charge neutral, which can have dramatic consequences for the surface properties, ranging from band shifts to structural reconstructions to compensate for the surface polarity.
\end{enumerate}

Examples include the surface states at metalic surfaces, such as Cu(111)\cite{tamai_cu111_2013} and Ag(111)\cite{Nicolay_au111_ag111_2002}, which show Rashba spin-splitting, in Au(111) combined with the herringbone surface reconstruction\cite{barth_stm_au111_1990, LaShell_au111_1996, Hoesch_spin_au111_2004}. An extreme case are the delafossite oxides, where the surfaces are polar and either reconstruct heavily structurally, or become strongly doped due to the surface polarity -- leading to the emergence of Rashba-spin split, ferromagnetic, and charge-ordered surface layers atop a non-magnetic metallic bulk.\cite{sunko_maximal_2017,mazzola_itinerant_2018,yim_quasiparticle_2021,yim_avoided_2024,Siemann2025,zheng_exchange_2026}. In heavy fermion materials, the valence of the correlated $f$-states depends sensitively on the chemical environment. Some materials exhibit mixed valence states, where the average valence assumes non-integer values, which at the same time is from where the electronic correlation effects originate.\cite{varma_mixed-valence_1976,coleman_mixed_1987} In 4$f$ compounds, often a different valence is observed in the surface layer \cite{wertheim_surface_1978,abbati_photoemission_1986,laubschat_surface-electronic_1990} which may then result in radically different properties. Typically, the presence of the surface was seen as a detriment to studying the correlated ground states of materials, however, in some cases, surfaces are model correlated materials in their own right\cite{zheng_observation_2026,moreno_robust_2026}. We will show here that this viewpoint also applies to the strontium ruthenates.

Specifically for the ruthenates, due to their famed unconventional superconducting state, \ce{Sr2RuO4} has been a topic of intense research with surface sensitive probes. The surface of \ce{Sr2RuO4} has posed significant riddles through its reconstruction and uncertainty about how its surface electronic structure relates to that of the bulk. Unravelling the details of the electronic structure has taken more than a decade, with some details still not fully resolved. The double- and triple-layer compounds are no less interesting due to their metamagnetic properties, though significantly less studies. The premise of this review is that the similarity of the crystal and electronic structure between them implies that lesson learned from one provide insights into the physics for the others.

\subsection{Overview of this article}
In this review we discuss how the surfaces of the $n=1,2, 3$ members of the Ruddlesden-Popper family of the strontium ruthenates constitute ideal materials systems to explore structure-property relationships of quantum materials and develop a microscopic understanding of the importance of electronic correlations for their properties. In several of them, the properties of the surface layer are subtly, sometimes dramatically, different compared to the bulk, which provides a unique opportunity to explore how small structural distortions affect the ground state. What makes the journey exciting is that the strontium ruthenates are a class of materials whose enigmatic properties have challenged our understanding of correlated electronic states for the past thirty years -- with proposed ground states ranging from triplet superconductivity\cite{ishida_spin-triplet_1998} via the famed Fulde–Ferrell–Larkin–Ovchinnikov (FFLO) state\cite{kinjo_superconducting_2022} to quantum criticality\cite{grigera_magnetic_2001} and nematic electron liquids\cite{borzi_formation_2007}. Condensing this down to the most pressing challenges to achieve a better theoretical understanding of their ground state properties, we will seek to uncover how studies of their surfaces can contribute to resolving the following questions:
\begin{enumerate}
\item What is the nature of the superconducting state in \ce{Sr2RuO4}?
\item What is the origin of the field-induced nematicity in \ce{Sr3Ru2O7}?
\item What drives the metamagnetism in \ce{Sr4Ru3O10}?
\end{enumerate}
In this review, we will attempt to provide at least partial answers to these questions based on microscopic insights from imaging of the electronic states at the surface in real and momentum space. In doing so, we will only mention the bulk properties in so far as they are relevant for the discussion here, but otherwise would refer the reader to reviews that specifically focus on their characterization. Particularly for the superconductivity in \ce{Sr2RuO4} there are already a number of excellent review articles.\cite{Mackenzie2003,Mackenzie2017,maeno_still_2024}

\input{electronicstructure}

\input{probing_ek}

\input{surface_properties}

\input{summary}

\bibliography{main}
\end{document}

%% file: electronicstructure.tex
\section{Electronic structure of the ruthenates from bulk to surface}
\label{electructure}

Across the Ruddlesden-Popper series of the strontium ruthenates, the electronic structure shares similar features due to the common elementary building blocks and stacking of \ce{RuO2}-planes. In the layered perovskites, the transition metal ion, here ruthenium, is enclosed by an oxygen octahedron. Due to this structural element, the electronic properties of transition metal oxides, and the strontium ruthenates specifically, are highly sensitive to distortions and to the spatial orientation of the oxygen octahedra\cite{goodenough_electronic_2004}. In the Ruddlesden-Popper series of strontium ruthenates for $n=1-3$, this is specifically the in-plane octahedral rotations, while for larger $n\rightarrow\infty$ it is in addition the out-of-plane tilts, through which structural details have rather dramatic consequences for the electronic states.
The emphasis here is on describing the features of the electronic structure that are common across the members of the Ruddlesden-Popper series, with a detailed discussion of comparison with experiment in sections~\ref{sect214}, ~\ref{sect327} and ~\ref{sect4310}.

\begin{figure}
    \centering
    \includegraphics[width=\singlecolumnwidth]{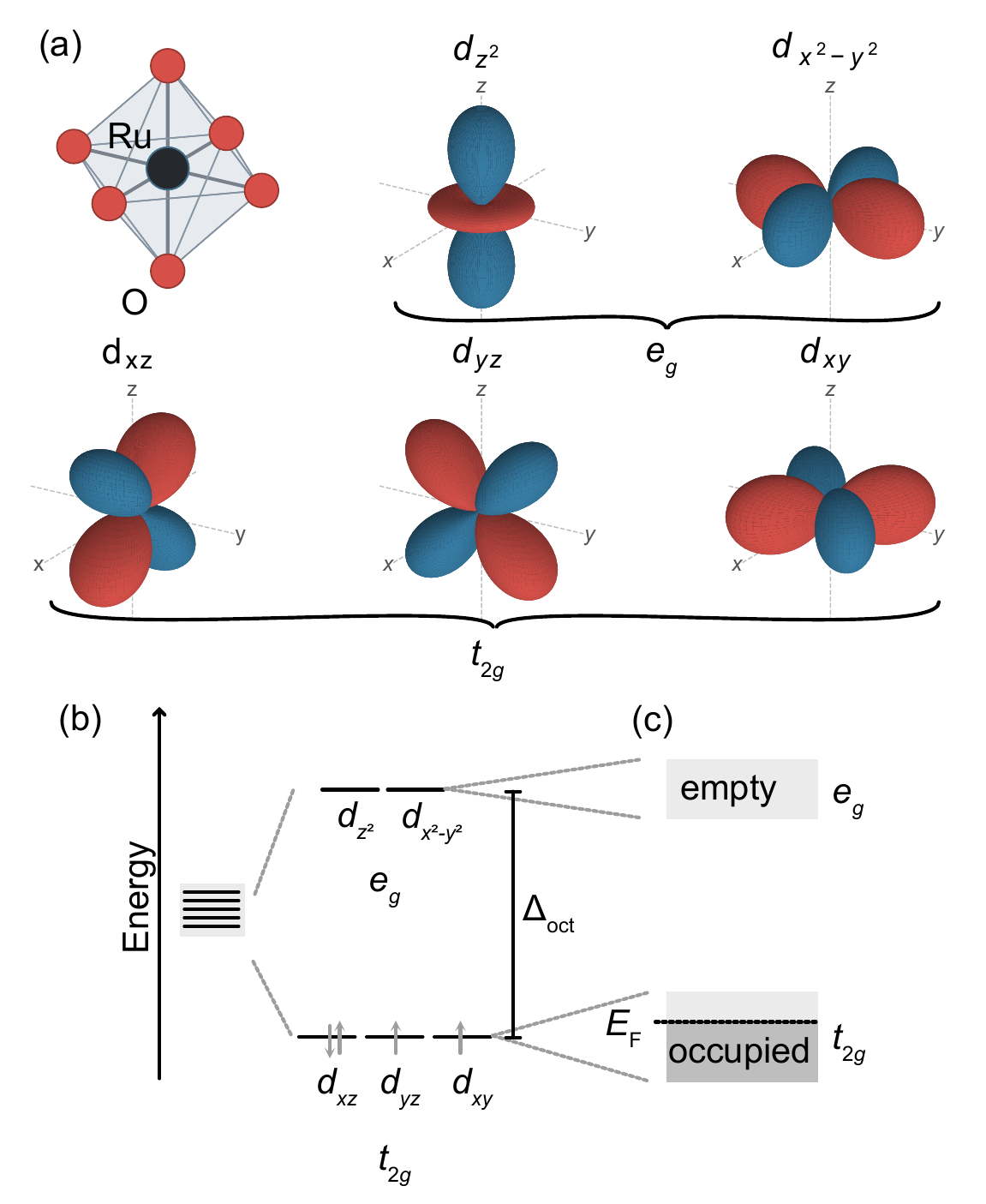}
    \caption{\textbf{Crystal field splitting in the ruthenates.} (a) A single \ce{RuO6} octahedron and the five $d$-orbitals of the Ru atom on the same coordinate system. The lobes of the $d_{z^2}$ and $d_{x^2-y^2}$ orbitals point towards the oxygen atoms (upper row), whereas those of the other three point between them. (b) The five degenerate $d$-orbitals in the 4d shell of the Ru atom split due to the ligand field into (c) the $t_{2g}$ end $e_g$ bands. The $d_{x^2-y^2}$ and $d_{z^2}$ orbitals are pushed to higher energy and are unoccupied. The three $t_{2g}$ orbitals are lower in energy, and host the four electrons in the $d$-shell. The resulting band structure has a partially occupied $t_{2g}$ manifold, whereas the $e_g$ orbitals remain unoccupied.}
    \label{fig:crystalfield}
\end{figure}

The low-energy electronic structure of the ruthenates can be understood surprisingly well from just a small number of basic ingredients, from which the various combinations generate the remarkable complexity observed in the experiment. We start by considering the crystal field environment of the Ru atoms. The ruthenates are $4d^4$ systems, with the ruthenium atoms in a local octahedral environment (Fig.~\ref{fig:crystalfield}(a)), which splits the $d$-orbitals into an unoccupied $e_g$ and a partially occupied $t_{2g}$ manifold (see Fig.~\ref{fig:crystalfield}(b)). The partially occupied valence bands can be derived from the three $t_{2g}$ orbitals -- $d_{xz},d_{yz}$ and $d_{xy}$, sharing the 4 valence electrons (see Fig.~\ref{fig:crystalfield}(c)).  

\subsection{Minimal tight binding description}
\label{sec:minimal-model}

\begin{figure}
    \centering
    \includegraphics[width=\singlecolumnwidth]{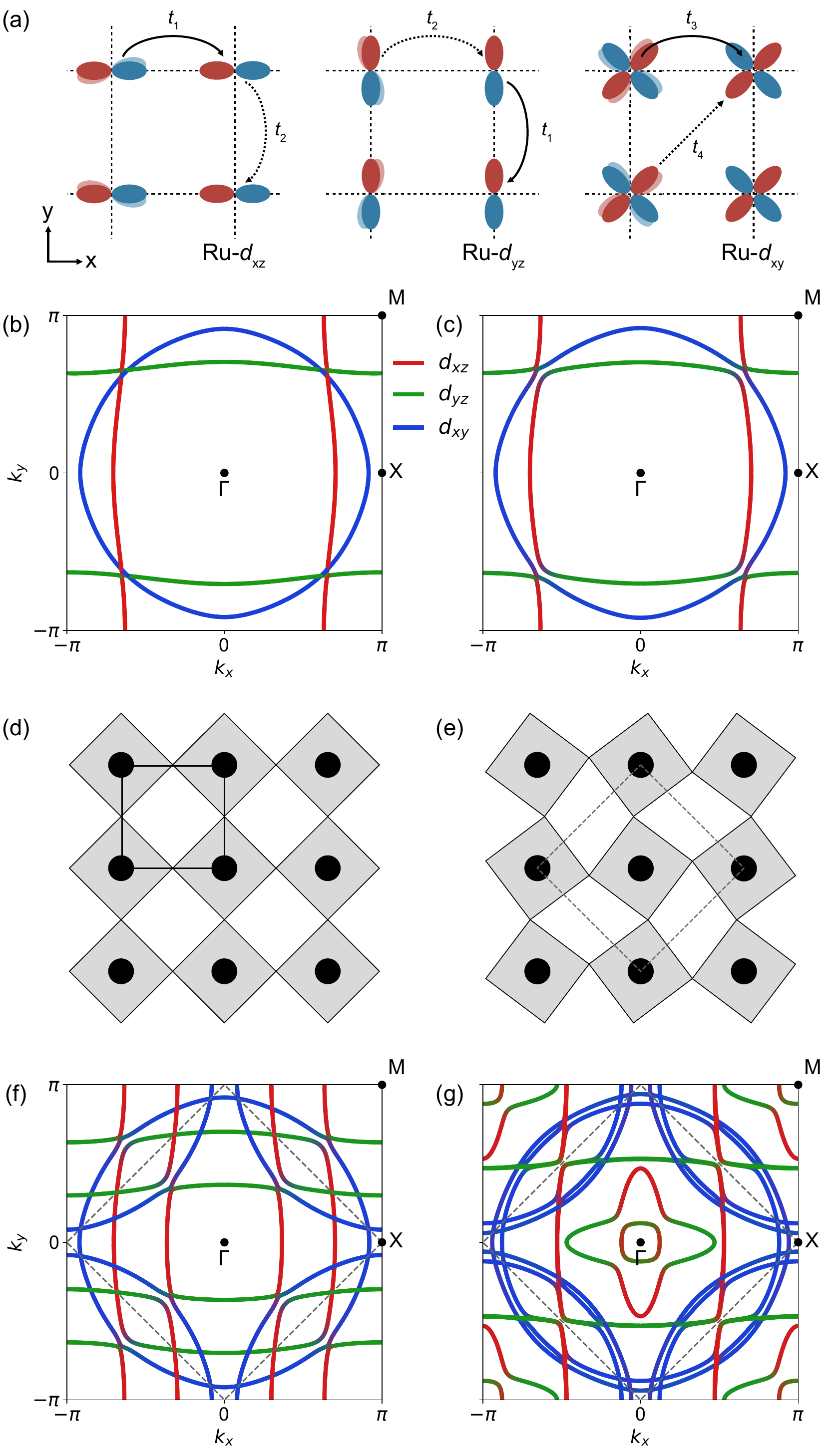}
    \caption{\textbf{Minimal description of the Fermi surface of the ruthenates.} (a) The Ru $t_{2g}$ orbitals in a square lattice, with arrows indicating the hopping parameters $t_1$ to $t_4$. The orbitals distorted due to in-plane octahedral rotations are represented as the shaded shapes. (b) The Fermi surface of the minimal hopping tight binding model using the parameters of Ref. \cite{Scaffidi2014}. (c) The same model as (b) with the inclusion of spin-orbit coupling. (d) \ce{RuO2} plane with a one atom unit cell, represented by the black square. (e) \ce{RuO2} plane with octahedral rotations, where adjacent octahedra rotate in opposite directions. The two-atom unit cell is indicated by the dashed gray square. (f) The same model as (c), but in the $\sqrt{2}\times\sqrt{2}$ unit cell. (g) The same as (f), but now for a bilayer system with an additional bilayer splitting\cite{raghu_microscopic_2009}., inspired by similar figures in \cite{raghu_microscopic_2009,mercure_quantum_2010}.}
    \label{fig:Sr2RuO4_tightBinding}
\end{figure}

Using the three $t_{2g}$ orbitals of the Ru atom, fig~\ref{fig:Sr2RuO4_tightBinding}(a), a minimal tight-binding description for the band structure of the ruthenates can be developed.\cite{noce_energy_1999,Scaffidi2014,Zabolotnyy2013,Ng_role_2000,Mazin_Ferromagnetic_1997}. The tight-binding Hamiltonian for the three bands can be written as

\begin{equation}
H(\mathbf{k})=	\begin{pmatrix}
E_{xz}(\mathbf{k}) & g(\mathbf{k}) & 0 \\
g(\mathbf{k})  & E_{yz}(\mathbf{k}) & 0 \\
0 & 0 & E_{xy}(\mathbf{k})
\end{pmatrix},
\label{Eq:Ham_bulk2}
\end{equation}
where 

\begin{equation}
\begin{split}
E_{xz}(\mathbf{k}) =& -2t_1\cos(k_x) - 2t_2\cos(k_y) - \mu \\
E_{yz}(\mathbf{k}) =& -2t_2\cos(k_x) - 2t_1\cos(k_y) - \mu \\
E_{xy}(\mathbf{k}) =& -2t_3(\cos(k_x) + \cos(k_y))\\
& - 4t_4\cos(k_x)\cos(k_y)-\mu_c.
\end{split}
\end{equation}

Although the exact values for the parameters differ in the literature, it has been common to define a bandwidth set by $t_1$ and define the other hoppings as a ratio of $t_1$ approximately as $t_2=0.1t_1$, $t_3=0.8t_1$, $t_4=0.3t_1$ and $t_5=0.01t_1$. The parameters $\mu$ and $\mu_c$ describe the chemical potential and the combined chemical potential and additional crystal field splitting between the $d_{xz}/d_{yz}$ and the $d_{xy}$ orbitals \cite{Scaffidi2014}. 

From these parameters, the main ingredients of the Fermi surface of the $n=1$ member \ce{Sr2RuO4} can be calculated, as shown in Fig.~\ref{fig:Sr2RuO4_tightBinding}(b). The bands derived from the $E_{xz}$ and $E_{yz}$ can be described as quasi-1D, with a strong momentum dependence in the $x/y$ direction, correspondingly, and a weak momentum dependence in the $90^\circ$ rotated direction. This quasi-1D nature stems from the symmetry of the $d_{xz}/d_{yz}$, which are orthogonal to each other, such that the hopping between $d_{xz}$ orbitals on adjacent sites along $x$ ($t_1$) is much larger than along $y$ ($t_2$), and vice-versa for the $d_{yz}$ orbitals, Fig.~\ref{fig:Sr2RuO4_tightBinding}(a).  Furthermore, the $d_{xy}$ orbital can be described mostly by an almost circular Fermi surface similar to the cuprates, requiring only nearest and next nearest neighbour hoppings.

Comparison with ARPES experiments \cite{damascelli_fermi_2000} for \ce{Sr2RuO4}, identified the importance of band hybridisation at the Fermi surface, induced by the presence of atomic spin orbit coupling. This can be parameterized through a parameter $\lambda$ to define the SOC strength in $H^\mathrm{SOC} = \lambda \mathbf{L}\cdot \mathbf{S}$, where $L$ and $S$ are the orbital angular momentum and Pauli matrices respectively, this is conventionally written in the literature in the spinor basis for the $t_{2g}$ orbitals. While inclusion of spin doubles the number of bands, here, because there are no hopping terms between the xy orbitals and the xz/yz orbitals of the same spin character, the Hamiltonian becomes block-diagonal in a reduced spinor basis, 

\begin{equation}
    \Psi_{\sigma}(\mathbf{k})=(c_{xz,\sigma}(\mathbf{k}),c_{yz,\sigma}(\mathbf{k}),c_{xy,-\sigma}(\mathbf{k}))^T.
\end{equation}

The spin-orbit coupling term in this basis is
\begin{equation}
H^\mathrm{SOC}_\sigma(\mathbf{k})=	\begin{pmatrix}
0&  -\sigma i\lambda & i\lambda \\
 \sigma i\lambda & 0& -\sigma\lambda \\
-i\lambda & -\sigma\lambda & 0
\end{pmatrix},
\label{Eq:Ham_soc}
\end{equation}

where $\sigma=\pm1/2$. Its impact on the Fermi surface of \ce{Sr2RuO4} can be observed in Fig.~\ref{fig:Sr2RuO4_tightBinding}(c). 

Octahedral rotations are such that adjacent \ce{RuO6} octahedra rotate in opposite directions. It changes the primitive unit cell in the in-plane direction from having one ruthenium atom per unit cell, Fig.~\ref{fig:Sr2RuO4_tightBinding}(d), to a $\sqrt{2}\times\sqrt{2}$ larger unit cell with two ruthenium atoms per unit cell, Fig.~\ref{fig:Sr2RuO4_tightBinding}(e). In momentum space, this reduces the size of the Brillouin zone by a factor of two and backfolds the band structure along the $\Gamma-$M direction (Fig.~\ref{fig:Sr2RuO4_tightBinding}(f)). In the presence of such structural distortions, a small coupling between the $d_{xz}$ and $d_{yz}$ orbitals is added to account for band hybridisations between the $d_{xz}$ and $d_{yz}$ dominated bands,

\begin{equation}
    g(\mathbf{k}) = -4t_5\sin(k_x)\sin(k_y).
\end{equation}

Additional perturbations of other hopping parameters are then introduced to further fine tune the band dispersion to experimental values\cite{raghu_microscopic_2009,puetter_microscopic_2010,marques_magneticfield_2021}. 
From similar arguments, one can also construct tight-binding models for other distortions of the oxygen octahedra\cite{abarca_morales_4-octahedra_2024}.

These same ingredients are also the building blocks for the $n\geq 2$ Ruddlesden Popper series strontium ruthenates, with the addition of an interlayer hopping that gives rise to a hybridisation between the \ce{RuO2} planes within a stack. For example, in the bilayer material \cite{raghu_microscopic_2009,puetter_microscopic_2010} an additional $t^{xz/yz}_z=t_1$ hopping term for the $d_{xz}/d_{yz}$ orbitals, and a smaller $t^{xy}_z=0.1t_1$ for the $d_{xy}$ orbital is added that produces a hybridisation between two sets of nearly equivalent bands as shown in Fig.~\ref{fig:Sr2RuO4_tightBinding}(g). 

\subsection{Octahedral rotations in the electronic structure}
\label{octrotations}

The effects of the octahedra rotations on the band structure of the strontium ruthenates can be illustrated by considering a single layer of \ce{Sr2RuO4}.

\begin{figure}
\centering
    \includegraphics[width=\singlecolumnwidth]{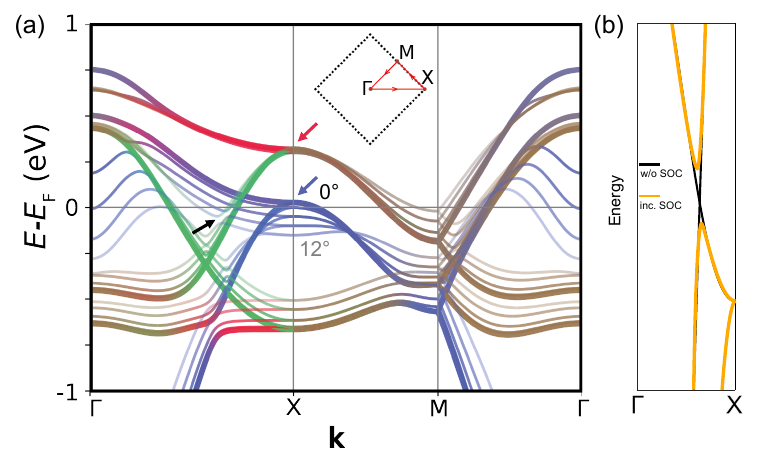}
    \caption{\textbf{Impact of octahedral rotations on the band structure.} (a) Band structure of  \ce{Sr2RuO4} with different octahedral rotation angles $\theta$ from $0^\circ$ (thick) to $12^\circ$ (thin) (adapted from \citet{profe_magic_2024}). The red arrow indicates the $d_{xz/yz}$ Van Hove singularity. The main changes are the Lifshitz transition at the X point, where the $d_{xy}$ Van Hove singularity crosses through the Fermi energy (blue arrow), and the hybridization gap of the $d_{xy}$ and $d_{xz/yz}$ bands due to a combination of spin-orbit coupling and the octahedral rotation (black arrow). The opening of this hybridization gap is shown schematically in panel (b), where the band structure without SOC (black) shows a crossing, whereas with SOC, a hybridization gap forms (adapted from \citet{marques_spin-orbit_2024}).}
    \label{fig:Sr2RuO4rotations}
\end{figure}

Without octahedral rotations, Fig.~\ref{fig:Sr2RuO4rotations}(a), the band structure has two saddle point Van Hove singularities (VHs's) at the X-point of the Brillouin zone, one with $d_{xz/yz}$ character away from the Fermi level, and another with $d_{xy}$ character a few meV above the Fermi level. When including octahedral rotations, the doubling of the unit cell folds these VHs's over each other, as seen in Fig.~\ref{fig:Sr2RuO4_tightBinding}(f). The rotations also change the hybridization between the Ru $t_{2g}$ orbitals, and of them with the $e_g$ orbitals.  
As a consequence, increasing the octahedral rotation angle leads to a shift in energy of the VHs of $d_{xy}$ character, moving it across the Fermi level to lower energies (compare Fig.~\ref{fig:Sr2RuO4rotations}), so that a few degree change in rotation angle $\theta$ result in a Lifshitz transition\cite{chandrasekaran_engineering_2024}. Simultaneously, the curvature of the $d_{xy}$ VHs at the X point decreases with $\theta$, changing sign for larger angles $\theta>10^{\circ}$. While the $d_{xy}$ saddle point VHs without rotations corresponds to a logarithmic singularity in the density of states, the changes in curvature of the VHs with increasing rotation angle can lead to polynomial singularities in the density of states with higher order exponents\cite{efremov_multicritical_2019, chandrasekaran_hovhs_2022}.
 
The octahedral rotations also result in mixing of the $d_{xy}$ orbital with the $d_{z^2}$ orbital\cite{kreisel_quasi-particle_2021}, which gives rise to an increased coupling in the $z$-direction with increased rotation angle, leading to a correlation between octahedral rotation and the resistivity anisotropy. The mixing between the $t_{2g}$ and $e_g$ orbitals leads to the appearance of an electron-like pocket at the $\Gamma$-point, which shifts to lower energies with increased rotation angle $\theta$.

The consequences of the octahedral rotations become even more prominent when spin-orbit coupling is included. While for no octahedral rotation, the orbitals of the $t_{2g}$ manifold only hybridize along the zone diagonal of the one atom unit cell \cite{haverkort_strong_2008}, with octahedral rotation, the spin-orbit coupling results in a hybridization gap along $\Gamma$-$X$ (compare Fig.~\ref{fig:Sr2RuO4rotations}), between the $d_{xy}$ states close to the VHs and the $d_{xz/yz}$ states at higher energies. The band crossing shifts down in energy with rotation angle $\theta$, and the hybridizaion gap width increases, which can lead to additional Lifshitz transitions. Such hybridization gaps are found to play a central role in the electronic structure near the Fermi energy for the materials studied in this review. In all three of them, it results in Van Hove singularities and partial gapping of the Fermi surface in the surface electronic structure, changing its ground state.

\subsection{Common motif of the electronic structure of ruthenates}

\begin{figure}
    \centering
    \includegraphics[width=\singlecolumnwidth]{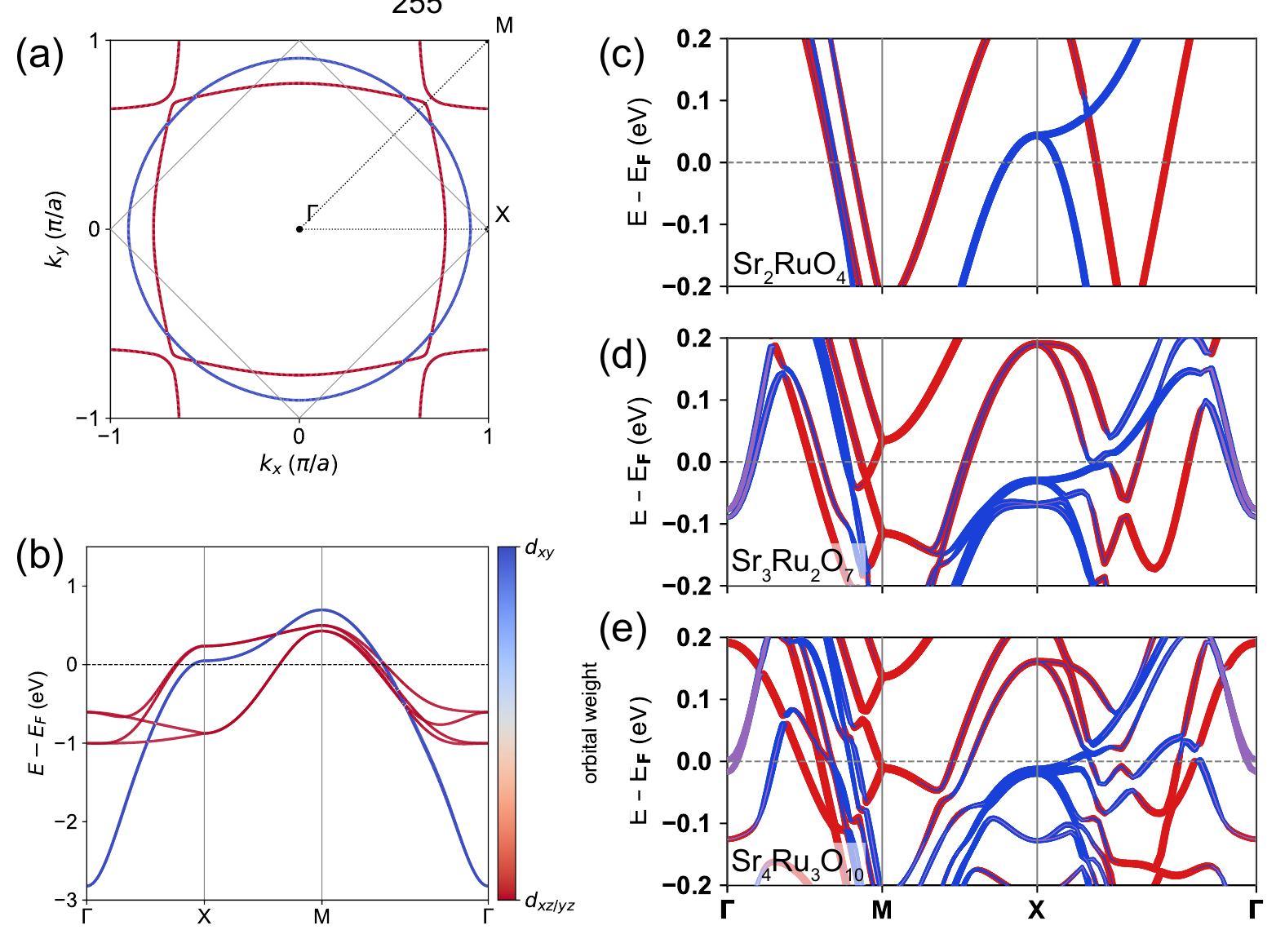}
    \caption{\textbf{Band structure of the ruthenates.} (a) The Fermi surface and (b) band structure of \ce{Sr2RuO4} obtained from DFT calculations. While for bulk \ce{Sr2RuO4}, the unit cell includes only one Ru atom, for \ce{Sr3Ru2O7} and \ce{Sr4Ru3O10}, a two atom unit cell is required, resulting in band folding. The Brillouin zone of the two atom unit cell is indicated by a grey square in (a). (c-e) show the band structure calculated by DFT of (c) \ce{Sr2RuO4}, (d) \ce{Sr3Ru2O7} and (e) \ce{Sr4Ru3O10} for comparison, using the same dimensions of the unit cell in the in-plane direction.}
    \label{fig:Sr2RuO4_dft2143274310}
\end{figure}

The Fermi surface and, apart from renormalizations, low energy electronic structure can also be obtained from Density Functional Theory (DFT) calculations,\cite{oguchi_electronic_1995, singh_relationship_1995} which provide a consistent picture with the tight-binding picture described in section~\ref{sec:minimal-model}. (Fig.~\ref{fig:Sr2RuO4_dft2143274310}(a, b)). The band structures of the double and triple layer compounds require multiple copies of the same basic unit of $t_{2g}$ orbitals (Fig.~\ref{fig:Sr2RuO4_dft2143274310}(c-e)), with avoided crossings due to octahedral distortions and spin-orbit coupling. As we will see in the following, the interplay of these octahedral distortions and spin-orbit coupling has dramatic consequences for the low energy band structure and drives much of the physics in the ruthenates.

\section{Surface reconstruction and relaxations}
\label{sec:oct_rot}

\begin{figure}[h]
    \centering
    \includegraphics[width=\singlecolumnwidth]{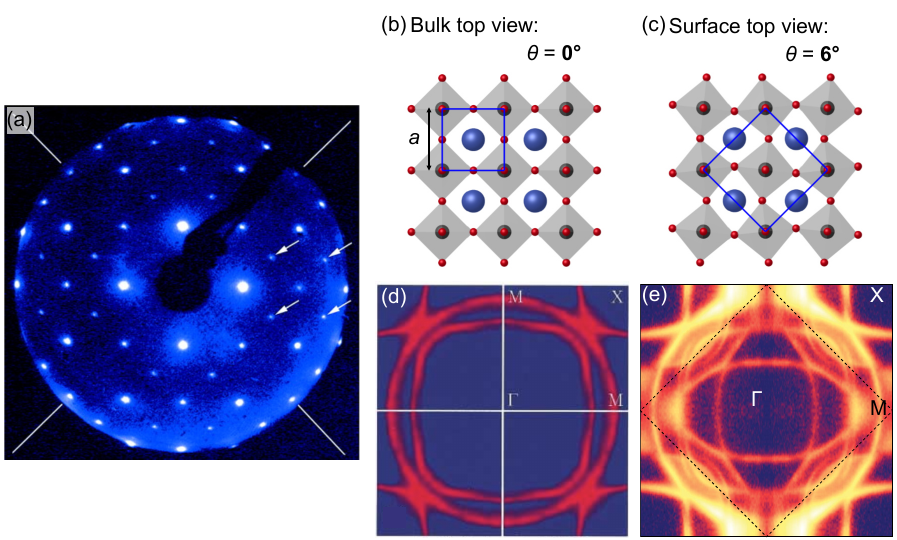}
    \caption{\textbf{Surface reconstruction in \ce{Sr2RuO4}.} (a) LEED image taken on a cleaved single crystal of \ce{Sr2RuO4}. The peaks indicated by arrows correspond to a two-atom unit cell due to the surface reconstruction. Reproduced from ref.~\cite{matzdorf_ferromagnetism_2000}. (b) Top view of the crystal structure of the bulk of \ce{Sr2RuO4}, where the octahedra all have the same orientation. The square indicates the one-atom unit cell. (c) Top view of the surface crystal structure, where adjacent octahedra rotate in-plane in opposite directions, leading to a two-atom unit cell (square). (d) ARPES showing the bulk Fermi surface after suppression of the surface states ($T=10\mathrm K$, $h\nu=28\mathrm{eV}$). (e) ARPES Fermi surface showing the surface states, with folding of the bands consistent with a two-atom unit cell. (d, e) reproduced from ref.~\cite{veenstra_determining_2013}.
  }
    \label{fig:surf-recons}
\end{figure}

In early characterizations of the surface of \ce{Sr2RuO4}, it became apparent that the surface undergoes a reconstruction that reduces the symmetry of the surface layer\cite{damascelli_fermi_2000}. Structural characterization by low-energy electron diffraction (LEED) demonstrated that in the surface layer, the ruthenium oxide octahedra rotate by $\theta\sim 8.5^\circ$, Fig.~\ref{fig:surf-recons}(a-c)\cite{matzdorf_ferromagnetism_2000,matzdorf_surface_2002}. From comparison with DFT calculations, the results were interpreted as stabilizing ferromagnetism in the surface layer,\cite{matzdorf_ferromagnetism_2000} an interpretation that was not confirmed in later experiments\cite{Shen2001}. As a consequence of the reconstruction, the surface electronic structure of \ce{Sr2RuO4} shows some similarities to that of \ce{Sr3Ru2O7}. In \ce{Sr3Ru2O7} and \ce{Sr4Ru3O10}, the corresponding rotations already exist in the bulk, and the surface layer exhibits only a small additional rotation due to surface relaxation. In \ce{Sr3Ru2O7}, this was observed in LEED measurements which suggested that there are increased octahedral rotations in the surface layer\cite{hu_surface_2010} and indeed also a small tilting, however STM measurements showed no evidence of tilting\cite{lee_heavy_2009,marques_atomic-scale_2022}. For \ce{Sr4Ru3O10}, no characterization of the surface structure by LEED has been reported yet, however, detailed studies by low temperature STM suggest that there is no evidence for octahedral tilts.\cite{benedicic_interplay_2022,marques_spin-orbit_2024}, while structural relaxations by DFT calculations indicate a small additional rotation of the octahedra in the surface layer\cite{marques_spin-orbit_2024}, similar to \ce{Sr3Ru2O7}.

Notably, in the case where the surface structure has been studied in detail, the surface reconstruction and relaxations found in the strontium ruthenates are largely well captured by DFT calculations: relaxation of surface slabs reproduces the experimentally observed increased octahedral rotation in the surface layer.\cite{veenstra_determining_2013} 
A table of octahedral rotations in the bulk and in the surface layer from measurements  and from DFT structural relaxations of the bulk unit cell and slabs is presented in Table~\ref{tab:Octahedral rotations}. The comparison between the two shows overall good qualitative agreement, though with some differences in the exact numerical values. It suggests that the correlation effects primarily affect the low energy electronic structure rather than the chemical bonding that dominates the structural details. However, when the VHs is driven through the Lifshitz transition, there is evidence for a simultaneous lattice softening \cite{noad2023giant}.

\begin{table}
\begin{tabularx}{\columnwidth}{lccc}
\toprule
& Sr$_2$RuO$_4$ & Sr$_3$Ru$_2$O$_7$ & Sr$_4$Ru$_3$O$_{10}$ \\
\hline
bulk (Exp) & $0.0$ \footnotemark[1] & $7.1$ \footnotemark[2]    & $5.3$/$10.5$/$5.3$ \footnotemark[3]
\\
surface (Exp) & $8.5$ \footnotemark[4] & $\sim 12$ \footnotemark[5] & --- \\
\hline
bulk (DFT)         & $0.0$ \footnotemark[6] & $8.6$ \footnotemark[7] & $8.1$/$12.1$/$8.1$ \footnotemark[8] \\
surface (DFT)      & $7.2$ \footnotemark[9], $7.6$ \footnotemark[6] & $11.3$/$8.7$ \footnotemark[7]  & $10.7$/$11.2$/$9.4$ \footnotemark[8]\\
\toprule
\end{tabularx}
\footnotetext[1]{\cite{Vogt1995}}
\footnotetext[2]{\cite{kiyanagi_investigation_2004}}
\footnotetext[3]{\cite{crawford_structure_2002}}
\footnotetext[4]{\cite{matzdorf_surface_2002}}
\footnotetext[5]{\cite{hu_surface_2010}}
\footnotetext[6]{\cite{marques_magneticfield_2021}}
\footnotetext[7]{\cite{marques_atomic-scale_2022}}
\footnotetext[8]{\cite{marques_spin-orbit_2024}}
\footnotetext[9]{\cite{valadkhani_why_2024}}

\caption{\textbf{Octahedral rotation angles for \ce{Sr2RuO4}, \ce{Sr3Ru2O7} and \ce{Sr4Ru3O10}.} For \ce{Sr3Ru2O7} and \ce{Sr4Ru3O10} the leftmost number indicates the rotation to the octahedra layer closest to the surface, followed by either the bottom octahedral layer for the bilayer system, or the middle then bottom octahedral layer for the trilayer system. For \ce{Sr2RuO4}, we report the range of DFT calculated values that depend weakly on choice of DFT parameters.}
\label{tab:Octahedral rotations}
\end{table}

%% file: probing_ek.tex
\section{Probing low-energy electronic structure in momentum space}

To understand the role of the surface in shaping strongly-correlated electronic states, it is necessary to know their electronic structure. This requires surface-sensitive probes which provide both real and momentum space information with high energy, spatial and \textit{k}-resolution. The two state-of-the-art spectroscopic techniques that allow measuring the electronic structure of the surface of a material with momentum space resolution are: (1) angle resolved photoemission spectroscopy (ARPES) and (2) quasiparticle interference imaging (QPI) as measured by a scanning tunneling microscope (STM).

\begin{figure*}
    \centering
    \includegraphics[width=0.9\doublecolumnwidth]{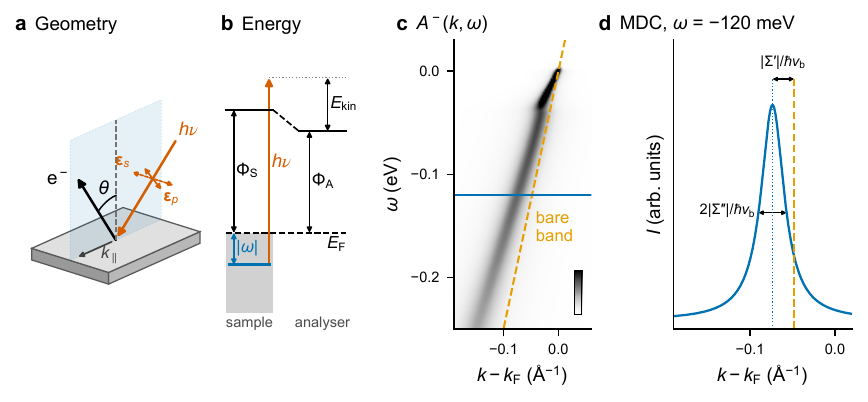}
    \caption{\textbf{Principles of ARPES.}
\textbf{(a)} Measurement geometry, and 
\textbf{(b)} schematic energy diagram of ARPES. 
\textbf{(c)} Simulated one-electron removal spectral function, $A^-(k,\omega)$, for a linear bare band (dashed, $\hbar v_\mathrm{b} = 2.5$~eV\,\AA) with a self-energy given from the sum of a Debye electron--phonon term (Debye energy 40~meV, coupling $\lambda = 0.7$), a Fermi-liquid electron--electron term ($-\Sigma'' \approx \beta\omega^2$ near $E_\mathrm{F}$, $\beta = 0.5$~eV$^{-1}$) and a constant impurity term, $|\Sigma''| = 5$~meV. The kink near $\omega = -40$~meV comes from the electron--phonon coupling.
\textbf{(d)} MDC at the energy of the solid blue line in (c). It is a Lorentzian whose peak (dotted blue line) is displaced by $|\Sigma'|/\hbar v_\mathrm{b}$ from the bare band (dashed yellow line).}
    \label{fig:arpes}
\end{figure*}
ARPES achieves this by exploiting the photoelectric effect~\cite{Hertz1887,Einstein1905}, and builds on Siegbahn's pioneering development of high-resolution electron spectroscopy~\cite{Siegbahn1982}. Monochromatic light of energy $h\nu$, from a gas-discharge lamp, laser or synchrotron, ejects electrons from the sample, whose kinetic energies and emission angles are measured (Fig.~\ref{fig:arpes}(a)). Because energy and in-plane momentum are conserved in the process, the measured energies and angles can be used to determine the binding energy and in-plane crystal momentum of the underlying electronic states. Within the approximations discussed below, the measured intensity is proportional to the one-electron removal spectral function, weighted by transition matrix elements; ARPES thus provides not only a measure of the band structure, but also a powerful probe of many-body interactions in solid materials. We outline the principles underlying this in the following sections; for more detailed reviews, see ~\cite{Hufner2003,damascelli_angle-resolved_2003,Sobota2021,King2021}.

\subsection{Kinematics of photoemission}
Assuming a conducting sample in electrical contact with the analyser, energy conservation gives the measured kinetic energy,
\begin{equation}\label{eq:Ekin}
E_\mathrm{kin} = h\nu - \Phi_\mathrm{A} + \omega,
\end{equation}
where $\Phi_\mathrm{A}$ is the analyser work function and $\omega = E - E_\mathrm{F} \lesssim 0$ is the energy of the occupied initial state measured from the Fermi level (Fig.~\ref{fig:arpes}(b)). Typically, $E_\mathrm{F}$ is calibrated from the Fermi edge of a metallic reference in contact with the sample, which determines $h\nu - \Phi_\mathrm{A}$. The binding energy $|\omega|$ is the excitation energy of the $(N-1)$-electron system left behind by photoemission, measured relative to its ground state.

Translational symmetry parallel to the sample surface means that the in-plane momentum is conserved during photoemission, modulo a surface reciprocal lattice vector $\mathbf{G}_\parallel$. For an electron emitted at a polar angle, $\theta$, from the surface normal, and neglecting the (typically small\footnote{The photon momentum is approximately 0.01~\AA$^{-1}$ at 21.2~eV -- the energy of a He lamp often used in traditional ARPES, making it reasonable to neglect in the analysis. However, it reaches $\approx\!0.5$~\AA$^{-1}$ at 1~keV, and so it should be included in analysis of soft-X-ray ARPES.}) photon momentum,
\begin{equation}\label{eq:kpar}
\begin{split}
k_\parallel &= \frac{\sqrt{2m_\mathrm{e}E_\mathrm{kin}}}{\hbar}\sin\theta \\
&\approx 0.5123\,\sqrt{E_\mathrm{kin}\,[\mathrm{eV}]}\,\sin\theta \ \text{\AA}^{-1}.
\end{split}
\end{equation}
 The surface potential breaks translational symmetry along the surface normal direction, and so $k_\perp$ is not conserved. It is usually estimated by assuming a free-electron-like final state offset by an inner potential $V_0$,
\begin{equation}\label{eq:kperp}
k_\perp = \frac{\sqrt{2m_\mathrm{e}\left(E_\mathrm{kin}\cos^2\theta + V_0\right)}}{\hbar},
\end{equation}
where $V_0$ is treated as an empirical parameter, usually fixed from the periodicity of the measured dispersion as $h\nu$ is varied~\cite{Himpsel1980}. The short photoelectron escape depth, $\lambda$ (see below), also causes an intrinsic broadening of $k_\perp$, of order $1/\lambda$, which can significantly broaden spectral features from states that disperse along the out-of-plane direction. However, for the ruthenates we consider here, their layered structure leads to a quasi-two-dimensional electronic structure as discussed above, simplifying the interpretation of ARPES spectra measured from these systems.
 
\subsection{Photoemission intensity and matrix elements}
The photoemission process should be described via a so-called one-step model,~\cite{Hufner2003} treated as a single coherent transition from an occupied initial state into a final state that behaves as an outgoing plane wave in vacuum matched onto a tail which decays into the solid (a time-reversed LEED state). This is often simplified using the three-step model of Berglund and Spicer,~\cite{Berglund1964} which treats optical excitation in the bulk, transport to the surface, and transmission into vacuum as separate, sequential steps. The photon-induced transition rate follows from Fermi's golden rule. To first order in the vector potential of the incident light, $\mathbf{A}$, the perturbation caused by the incident photon is $(e/2m_\mathrm{e})(\mathbf{A}\cdot\mathbf{p}+\mathbf{p}\cdot\mathbf{A})$. Neglecting $\nabla\cdot\mathbf{A}$, this reduces to $(e/m_\mathrm{e})\,\mathbf{A}\cdot\mathbf{p}$. Using the dipole approximation, the matrix element is further simplified to 
\begin{equation}\label{eq:arpes_matrix_element}
M_{fi}\propto\langle f|\boldsymbol{\varepsilon}\cdot\mathbf{r}|i\rangle,
\end{equation} where $\boldsymbol{\varepsilon}$ is the unit polarisation vector of the light (Fig.~\ref{fig:arpes}(a)). At the surface, the abrupt change in dielectric response can make $\mathbf{A}$ vary rapidly, so that $\nabla\cdot\mathbf{A}\neq0$. This gives an additional surface-photoemission contribution, although this is often neglected in conventional treatments of ARPES.

The matrix element (Eq.~\ref{eq:arpes_matrix_element}) can significantly modulate the measured photoemission intensity. In the simplest case, under the dipole approximation and where the incoming light and the detected electron both lie in a mirror plane of the crystal, the final state must be even under the mirror operation to yield finite intensity at the detector. Even (odd) initial states then couple only to the component of the polarisation vector lying in (normal to) that plane. Such selection rules are widely used to assign orbital character~\cite{Himpsel1980,Moser2017}. In real materials, however, the link between intensity and orbital character is rarely this direct. Away from mirror planes the strict selection rules no longer apply, and orbitals of both parities contribute. Even within a mirror plane, spin--orbit coupling mixes orbitals of opposite parity, so a single band can appear with both light polarisations~\cite{Miyamoto2012}. The intensity is further modulated by the photon-energy dependence of the atomic photoionisation cross-sections~\cite{Yeh1985}, and by interference between photoelectron emission from different atoms and orbitals in the unit cell~\cite{Shirley1995,Moser2017}. Such interference can make the same band appear with very different intensity in otherwise equivalent Brillouin zones~\cite{Shirley1995} and modulate the intensity around a single band or Fermi surface~\cite{Bawden2015, Moser2017,Day2019}. Final states that depart from the free-electron form, particularly at low kinetic energies, add further photon-energy-dependent variations~\cite{Bansil1999}. ARPES intensities, therefore, do not in general give a direct measurement of the spectral weight.

While the matrix element governs the excitation step, the second step of the three-step model, transport of the photoelectron to the surface, determines how deep into the sample ARPES probes. On its way out, the electron can scatter inelastically, largely by creating electronic excitations in the solid. The outgoing electron loses energy, generating a mostly structureless background together with discrete loss features at lower kinetic energy. The unscattered intensity from depth $d$ falls as $\exp[-d/(\lambda\cos\theta)]$, where $\lambda$ is the photoelectron attenuation length, often approximated by the inelastic mean free path (IMFP). Photoemission is thus highly surface sensitive: for photoelectrons leaving the sample along the surface normal, around 95\% of the measured signal comes from within $3\lambda$ of the surface, around 10--15~\AA{} at the kinetic energies typically used for ARPES.\cite{Seah1979,Tanuma1994} Consequently, ARPES requires atomically clean, well-ordered surfaces, and is highly sensitive to distinct surface electronic states.

\subsection{Spectral function and many-body effects}
In the typically-used sudden approximation, the photoelectron is assumed to leave before the remaining $(N-1)$-electron system relaxes. The final state then factorises into the photoelectron and the remaining $(N-1)$-electron system. In an interacting system, removing an electron of momentum $\mathbf{k}$ does not in general leave an eigenstate of the $(N-1)$-electron Hamiltonian, but a superposition of its eigenstates $|\Psi_m^{N-1}\rangle$, each of which contributes to the photoemission spectrum\cite{damascelli_angle-resolved_2003}. The measured intensity can thus be written as
\begin{equation}\label{eq:intensity}
\begin{split}
I(\mathbf{k},\omega) = &\left[I_0(\mathbf{k},h\nu,\boldsymbol{\varepsilon})\, f(\omega)\, A(\mathbf{k},\omega)\right]\otimes R(\Delta k,\Delta\omega)\\
&+ B(\mathbf{k},\omega).
\end{split}
\end{equation}
Here $I_0\propto|M_{fi}|^2$ contains the one-electron matrix element of Eq.~(\ref{eq:arpes_matrix_element}), and $f(\omega)$ is the Fermi--Dirac function. The product is convolved with the experimental resolution function $R$, usually approximated as a Gaussian in energy and momentum, and $B$ is the background from inelastically scattered electrons. At zero temperature the one-electron removal spectral function is
\begin{equation}\label{eq:Akw}
\begin{split}
A^-(\mathbf{k},\omega) = &\sum_m \left|\langle\Psi_m^{N-1}|c_\mathbf{k}|\Psi_i^N\rangle\right|^2\\
&\cdot \delta\!\left(\omega + \mu + E_m^{N-1} - E_i^N\right),
\end{split}
\end{equation}
with $c_\mathbf{k}$ the annihilation operator and $\mu$ the chemical potential. Together with the corresponding electron-addition part $A^+$, it makes up the full one-electron spectral function, $A = A^+ + A^- = -\pi^{-1}\,\mathrm{Im}\,G(\mathbf{k},\omega)$, where $G$ is the retarded Green's function. At finite temperature, the occupied spectral weight probed by direct photoemission is thus $f(\omega)A(\mathbf{k},\omega)$, modulated by one-electron matrix element effects. 

For non-interacting electrons, removing an electron leaves the remaining system in a single eigenstate, and $A$ reduces to a $\delta$-function at the one-electron band energy $\varepsilon_\mathbf{k}$; the solid-state analogue of Koopmans' theorem~\cite{Koopmans1934}. Interactions are included through the self-energy $\Sigma = \Sigma' + i\Sigma''$, with:
\begin{equation}\label{eq:Akw_sigma}
\begin{split}
G(\mathbf{k},\omega) &= \frac{1}{\omega - \varepsilon_\mathbf{k} - \Sigma(\mathbf{k},\omega)}, \\
A(\mathbf{k},\omega) &= -\frac{1}{\pi}\,\frac{\Sigma''(\mathbf{k},\omega)}{\left[\omega - \varepsilon_\mathbf{k} - \Sigma'(\mathbf{k},\omega)\right]^2 + \left[\Sigma''(\mathbf{k},\omega)\right]^2}.
\end{split}
\end{equation}
ARPES therefore measures the renormalised excitation spectrum rather than the bare band structure (Fig.~\ref{fig:arpes}(c)). Quasiparticle peaks lie approximately where $\omega = \varepsilon_\mathbf{k} + \Sigma'(\mathbf{k},\omega)$. Near $E_\mathrm{F}$, and for a momentum-independent $\Sigma$, the quasiparticle velocity is renormalised to $v^* = Zv_\mathrm{b}$, where $Z = (1-\partial\Sigma'/\partial\omega)^{-1}$ is the quasiparticle residue. The quasiparticle peak has a full width at half maximum in energy of $2Z|\Sigma''|$, corresponding to an inverse lifetime $\hbar/\tau = 2Z|\Sigma''|$. Assuming a momentum-independent $\Sigma$ and matrix elements that vary slowly in $k$, a momentum distribution curve (MDC, measured photoemission intensity as a function of momentum at fixed $\omega$) peaks where $\varepsilon_\mathbf{k} = \omega - \Sigma'(\omega)$. For a locally linear bare band with velocity $v_\mathrm{b}$, it is a Lorentzian with half-width at half-maximum $|\Sigma''(\omega)|/\hbar v_\mathrm{b}$ (Fig.~\ref{fig:arpes}(d)), allowing both the real and imaginary parts of the self-energy to be extracted, in principle, from the measured data. This, however, holds only relative to an assumed bare band, which is a major source of systematic uncertainty in such analyses.

\section{Probing low-energy electronic structure in real space}
\label{probingreal}

Both ARPES and STM are inherently surface sensitive techniques: while in ARPES the escape depth of the photoelectrons determines the probing depth resulting typically in a sensitivity to the top-most $\sim 1\mathrm{nm}$\cite{damascelli_angle-resolved_2003}, in STM the tunneling current is determined by the overlap of the wave functions of the sample with the tip wavefunction, restricting the states that contribute to the tunneling current to the top-most atomic layers. However, quasiparticle interference imaging (QPI) provides a considerable advantage: allows access to energy dispersion across the Fermi level, with sub-mV resolution. In the following, we will describe how STM allows indirect access to momentum-resolved information of the electronic states, for both occupied and unoccupied states, with high-energy resolution via QPI mapping. And how it can have access to structural degrees of freedom via magnetostriction.

\subsection{Scanning tunneling microscopy and spectroscopy (STM-STS)}

\begin{figure}
    \centering
    \includegraphics[width=\singlecolumnwidth]{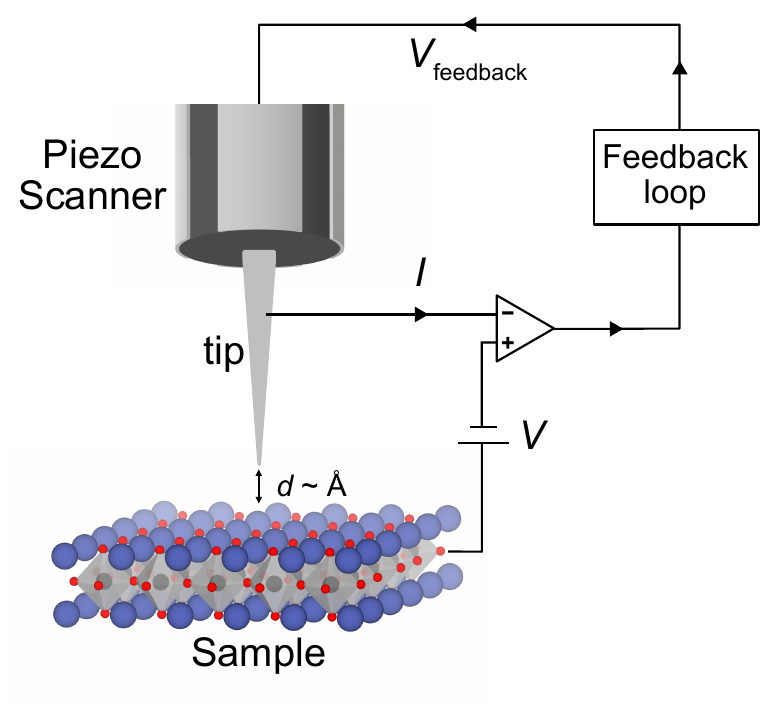}
    \caption{\textbf{Illustration of STM.} A sharp metallic tip is put a few \r{A}ngstr\"{o}m away from a sample surface. When a bias voltage $V$ is applied between tip and sample, a current $I$ flows through the vacuum between the two. The tip is scanned over the surface along $(x,y)$ by a piezoelectric scanner which also controls the tip-sample distance, $z$, due to a feedback loop that applies $V_{\mathrm{feedback}}$ to the scan piezo to keep the current at a preset value $I_{\mathrm{s}}$ . }
    \label{fig:stm}
\end{figure}

In scanning tunneling microscopy, an atomically-sharp metallic tip is scanned a few \AA~away over the surface of a sample, Fig.~\ref{fig:stm}. Due to the exponential decay of the tunneling current with the width of the tunneling junction, that is, the tip-sample distance $d$, the corrugation of the surface from the atomic lattice will change the tunneling current accordingly, as the tip is scanned over the surface at constant tip height. Measuring the current signal while scanning produces the topographic profile of the surface with atomic resolution. To get height information, one can use a feedback loop to change the tip-sample distance to maintain the current constant, allowing to extract real-space values. However, there is a caveat. Since the signal being probed is the tunneling current between the tip and the sample, this is influenced by the electronic properties of both.
The tunneling current between the tip and a sample is written as

\begin{equation}
\label{eq:curr}
\begin{split}
I=&-\frac{4\pi e}{\hbar} \int_{- \infty}^{+ \infty} |M|^2 \rho_\mathrm{s} (\omega) \rho_\mathrm{t} (\omega-eV)\\
 &\cdot [f(\omega - eV,T) - f(\omega,T)] \mathrm{d}\omega.
\end{split}
\end{equation}

where $| M |^2$ is the matrix element for the tunneling barrier, $\rho_\mathrm{s} (\omega)$ is the density of states (DOS) of the sample, $\rho_\mathrm{t} (\omega)$ is the DOS of the tip and $f(\omega,T)$ is the Fermi-Dirac distribution for temperature $T$ (assuming that tip and sample are at the same temperature).

Bardeen\cite{bardeen_tunnelling_1961} showed that the tunneling matrix element, $M$, only depends on the properties of the wavefunction inside the barrier. For a one dimensional potential barrier of energy $\phi_{\mathrm{eff}}$, the modulus squared of $M$ reduces to the transmission factor of the traveling wavefunction\cite{voigtlander_scanning_2015}, such that  $|M|^2=T(\phi_{\mathrm{eff}}, d) \propto e^{-2 \kappa d}$, responsible for the exponential behaviour of the current with tip-sample distance $d$. For bias voltages in the mV range, $|M|^2$ can be assumed to be constant in energy, and thus can be taken outside the integral. In addition, Eq.~\eqref{eq:curr} shows that the total tunneling current is a convolution of both the tip and sample DOS. It is instructive to consider the tip to have a featureless DOS in the relevant energy range of $\pm 200$~meV (e.g. W or Pt-Ir), i.e. $\rho_\mathrm{t}(\omega)=\bar{\rho}_\mathrm{t}$ is constant in energy and the total current becomes

\begin{equation}
\label{eq:I_propto_intRho}
\begin{split}
&I \approx C \int_{0}^{eV}  \rho_\mathrm{s} (\omega)  \mathrm{d}\omega,\\ 
&\textrm{with} \quad C=-\frac{4\pi e}{\hbar} |M|^2 \bar{\rho}_\mathrm{t}.
\end{split}
\end{equation}

This shows, following on from Bardeen's theory of tunneling in a planar tunnelling junction\cite{bardeen_tunnelling_1961} that the differential conductance, $g(V)=\mathrm{d}I/\mathrm{d}V(V)$ is proportional to the density of states of the sample, $g(V)\sim\rho_\mathrm{s}(eV)$, or, more specifically, the vacuum tail of the electronic states in the sample. The tunneling experiment is symmetric, i.e. the tip and sample density of states are probed on equal footing. In experiments, it is therefore of paramount importance to collect statistics with different tip apexes and use the spatial dependence of tunneling spectra to discriminate between tip and sample features. The exponential decay of the wave functions in the vacuum barrier means that STM predominantly probes the top-most surface layer, except in exceptional cases where, e.g., the surface layer exhibits a band gap.

For the acquisition of a tunneling spectrum, the feedback loop that would usually be used to maintain a constant tunneling current $I_0$ while recording a topographic image is turned off and the tip position kept constant, allowing to measure the response of $I(V)$ and $g(\mathbf{r},V)$ for a vacuum tunneling barrier of fixed width. The use of the feedback loop and specific setpoint conditions, i.e. a voltage $V_s$ and current $I_s$, to set the width of the barrier before stabilizing the tip position, results in the so-called set-point effect: The measured differential conductance $g(\mathbf{r},V)$ remains proportional to the density of states $\rho(\mathbf{r},V)$, i.e. $g(\mathbf{r},V)=C(\mathbf{r})\rho(\mathbf{r},V)$. The constant $C(\mathbf{r})$ is set by the feedback loop through
\begin{equation}
    C(\mathbf{r})=\frac{I_0}{\int_0^{eV_\mathrm s}\rho(\mathbf{r},E)\mathrm{d}E}.
\end{equation}
Even for a perfectly flat and homogeneous surface, the proportionality constant $C(\mathbf{r})$ becomes position dependent if there is any spatial variation in $\rho(\mathbf{r},E)$. When analyzing the spatial dependence of tunneling spectra, this so-called 'setpoint effect' needs to be accounted for\cite{rhodes_quasiparticle_2026}.

The energy resolution of tunneling spectroscopy is primarily limited by the temperature of the tip, so that sub-millielectronvolt energy resolution can be achieved by cooling the microscope to cryogenic temperatures below $T=4\mathrm{K}$. The effect of the finite temperature of the tip is a broadening which can be calculated from a convolution with the derivative of the Fermi function, i.e.
\begin{equation}
g(V)\sim-\int_{-\infty}^\infty\rho_\mathrm s(\omega)f^\prime(\omega-eV,T),
\label{eq:gv_propto_rho}
\end{equation}
where $f^\prime(E,T)=\frac{\mathrm d}{\mathrm d E}f(E,T)$.

While traditionally, STM has been primarily used as a tool to image the surface morphology and characterize local electronic states and excitations, via quasi-particle interference it also provides access to the electronic structure of a material.

The description here (eqs.~\ref{eq:I_propto_intRho} and \ref{eq:gv_propto_rho}) is based on the assumption that the tunneling current is exclusively due to elastic tunneling, i.e. that the electrons conserve their energy while tunneling. In reality, there are also contributions from inelastic tunneling which are often neglected. These can be due to excitation of vibrational excitations, such as phonons, or spin or magnon excitations. While for atoms and molecules contributions due to inelastic tunneling are rather well understood due to the localized nature of the excitations which usually consist of discrete modes, resulting in step-like features in $g(V)$ features\cite{stipe_single-molecule_1998,heinrich_single-atom_2004}, for collective excitations of phonon or magnon modes, the inelastic contributions are due to the phonon or magnon density of states, rather broad and not necessarily easy to discriminate. 

\subsection{Quasiparticle interference imaging (QPI)}

\begin{figure}[h!]
\includegraphics[width=\singlecolumnwidth]{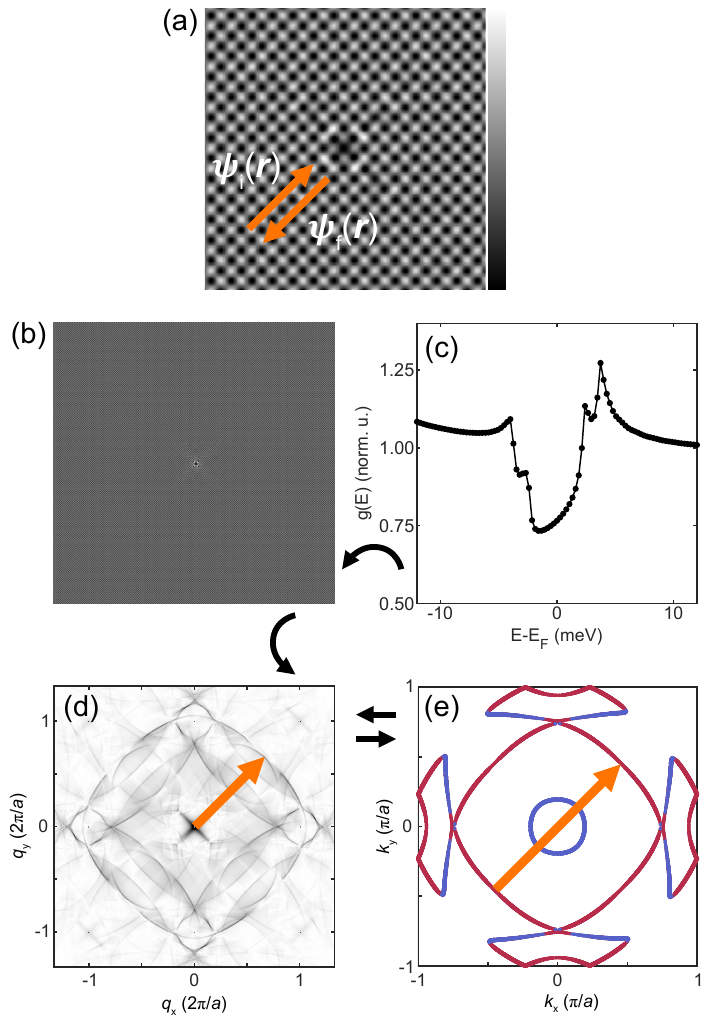}
   \caption{\textbf{Quasiparticle interference.} (a) Real space calculated image showing atomic lattice and an impurity at the center. Quasiparticles with wavefunction $\Psi_i(\mathbf{r})$ will scatter of the impurity to a state $\Psi_f(\mathbf{r})$, their interference results in the visible spatial modulation patterns around the impurity. (b) Quasiparticle interference map $g(\mathbf{r},eV)$ calculated in real space for $E=0\mathrm{meV}$ (ca. $70\times 70 \mathrm{nm}$). (c) Spatially averaged continuum LDOS $\langle g(\mathbf{r},eV)\rangle_\mathbf{r}$. (d) Absolute value of the Fourier transform $|\tilde{g}(\mathbf{q},eV)|$ of (b). The arrow indicates one dominating scattering vector $\mathbf{q}$. (e) Fermi surface of the model underlying the calculations in (a-d), where the $d_{xy}$, $d_{xz}$ and $d_{yz}$ orbital character are shown in blue, red and green, respectively.}
    \label{qpifigure}
\end{figure}

Information about the $k$-resolved electronic structure can be obtained from scattering at defects: near point defects (Fig.~\ref{qpifigure}(a)), the electronic states are perturbed, resulting in a spatial modulation of the density of states\cite{Crommie1993a, Hasegawa1993}. This can be measured from spatial maps $g(\mathbf{r},V)$ (Fig.~\ref{qpifigure}(b)), where at each point $\mathbf{r}$ of the map a full spectrum $g(\mathbf{r},V)$ as a function of voltage $V$ is measured (Fig.~\ref{qpifigure}(c)). Such map acquired on a uniform grid results in a three-dimensional data set. Upon Fourier transforming such a map to obtain $\tilde{g}(\mathbf{q},V)$, information on the dominant scattering vectors $\mathbf{q}$ is obtained (Fig.~\ref{qpifigure}(d)). The strongest scattering vectors in QPI are typically vectors which connect parallel portions of the constant energy contour (Fig.~\ref{qpifigure}(e)), however, in reality, with a number of additional selection rules due to spin, orbital character and the group velocity of the bands. For a recent review see \cite{rhodes_quasiparticle_2026}.

\subsection{Continuum Green's function calculations}
The intensity with which a particular scattering vector $\mathbf{q}$ is detected depends on many details of the specific material, including the shape of the electronic bands, their effective mass, their orbital character and spin. This means that in reality, disentangling which parts of the constant energy contours at energy $E$ contribute to a particular scattering vector requires numerical modelling. Initial works on modelling the QPI in ruthenates used the $T$-matrix formalism which neglects the tunneling matrix element and therefore often does not accurately capture the intensities or decay of the QPI to larger $\mathbf{q}$-vectors\cite{lee_quasiparticle_2010,akbari_multiorbital_2013,gao_probing_2013,zhang_quasiparticle_2020} and often neglected the surface reconstruction\cite{bhattacharyya_superconducting_2023}. In recent years, the continuum Green's function approach has proven very successful at providing realistic simulations of the quasi-particle interference from tight-binding models and wave functions obtained from {\it ab-initio} calculations.\cite{choubey_visualization_2014,kreisel_interpretation_2015} The continuum Green's function approach allows for adjustments of the underpinning tight-binding model, thus allowing optimizing tight-binding parameters against the experimental data.

While in quasi-2D materials and for energies close to the Fermi energy, QPI signals are often sharp, in systems which exhibit appreciable dispersion in the $z$-direction, this can result in significant broadening of the QPI features\cite{marques_tomographic_2021,rhodes_nature_2023, Lounis2011}.

\section{Determining the low energy electronic structure from ARPES and QPI}

\begin{figure*}
\includegraphics[width=\doublecolumnwidth]{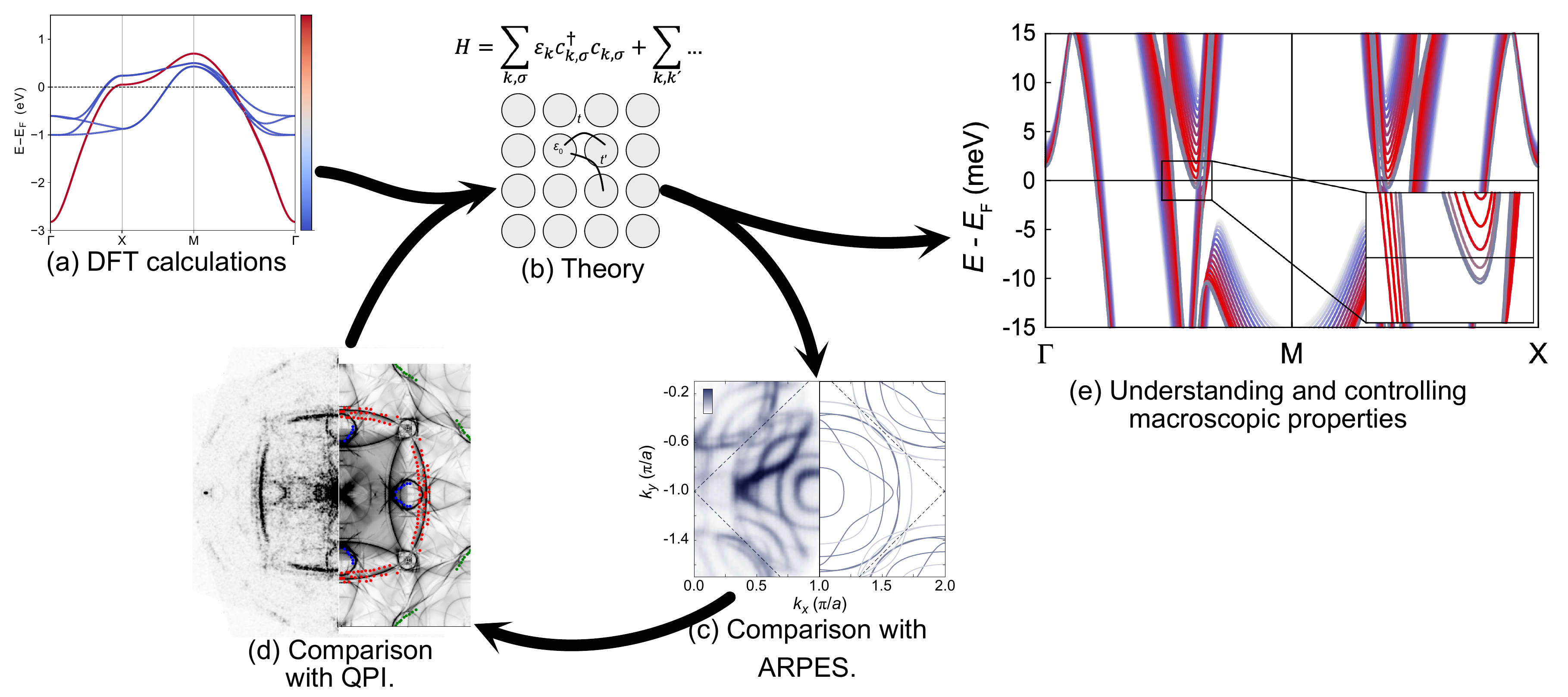}
   \caption{\textbf{Iterative scheme to fit quasiparticle interference.} Starting from (a) a DFT-derived tight-binding model, (b) additional terms can be added, e.g., to account for correlation effects, shifts of the chemical potential $\mu$, spin-orbit coupling $\lambda$, magnetism, e.g., through a magnetic exchange splitting $I$ or self energy effects through a quasi-particle lifetime $\tau$, (c) the parameters can be optimized by comparison with the spectral function as measured by ARPES and then (d) refined from a comparison of a continuum Green's function calculation with the experimental quasi-particle interference. Dependent on the quality of the agreement, the model (b) is adjusted and the iteration repeats. When a sufficiently good fit is achieved, (e) the model can be used to understand and control the properties, e.g. through external stimuli such a magnetic field or strain.}
    \label{iterativescheme}
\end{figure*}

Just as in the case of investigating the bulk properties of quantum materials, also for the surface electronic properties, one often requires insights from multiple techniques to obtain a full picture. In high-resolution spectroscopic measurements, ARPES and STM/QPI complement each other in a number of aspects. Most importantly, while ARPES can probe the electronic states to much higher binding energies, in QPI the signals often get broad and weak at higher negative bias voltages. However, ARPES can not probe the unoccupied states, while QPI has access to the energy dispersion across both occupied and unoccupied states. Similarly, for the theoretical approaches to model the band structure of quantum materials, density functional theory often has shortcomings at capturing details of the electronic structure and misses, e.g., renormalization effects, which can be easily modeled in tight-binding models, which however often lack the material-specificity. 

Combining ARPES and QPI with ab-initio modelling using DFT and projection onto tight-binding models provides a powerful framework to benefit from the strengths of both experimental methods, and enables fitting of electronic structures using tight-binding models informed by a materials-specific approach. While modelling of the spectral function for comparison with ARPES measurements is straightforward, efficient and realistic simulation of QPI became only recently generally available\cite{wahl_calcqpi_2025}. The iterative approach to improve and tune tight-binding models for quantum materials enabled by this combination is depicted in Fig.~\ref{iterativescheme}. To obtain a realistic description of the electronic structure, it is often useful to start from a DFT-projected tight-binding model (Fig.~\ref{iterativescheme}(a)), which is then modified to incorporate, e.g., emergent orders or correlation effects (Fig.~\ref{iterativescheme}(b)), and first optimize the tight-binding parameters from comparison of the spectral function with ARPES (Fig.~\ref{iterativescheme}(c)), which provides information about the electronic structure typically in a wider energy range and more directly than QPI. The comparison of QPI with continuum Green's function calculations allows for fine-tuning of the low energy electronic structure (see Fig.~\ref{iterativescheme}(d)), taking into account the changes in the electronic structure in parameter regimes not accessible by ARPES (e.g. in magnetic field, or at temperatures below $1\mathrm{K}$. Finally, such a model can be used as a basis to understand macroscopic properties from microscopic insights (see Fig.~\ref{iterativescheme}(e)). 

\subsection{Complementarity of ARPES and QPI}

The strength of combining characterization of the surface electronic structure from ARPES and QPI derives from their complementarity, both in regards to the parameters space they probe, and to the information they provide about the sample properties.
ARPES is a $k$-resolved measurement, providing the most direct "read-out" of the electronic structure and its self-energy contributions. However, it is limited to occupied states, and moderate temperatures and energy resolutions. While state of the art capabilities allow probing with $<1$~meV resolution and, in a few specialist setups, below 1~K, typical base temperatures are 5-10~K, with combined energy resolutions of a few meV. QPI, on the other hand, can probe both the occupied and unoccupied states with an energy resolution that is practically only limited by the temperature of the experiment, however the interpretation in terms of the band structure requires significant modelling. Raising the temperature above $\sim 20\mathrm K$ in an STM starts to pose experimental challenges due to thermal drift, but even more important due to contamination. In ARPES, measuring up to room temperature or beyond is possible, although care must again be taken with surface contamination. In QPI, it is possible to characterize the electronic structure in areas of only tens of nanometers, although it is difficult to measure on the micro-scale, whereas in ARPES, the probing area is limited to a minimum of around $1\mathrm{\mu m}$, but macroscopic regions of the sample can be spatially mapped. Through the ability to select the region that is studied on the atomic scale, the electronic structure can be characterized within a single domain\cite{armitage_electronic_2025}. Crucially for the study of field-driven phase transitions and quantum criticality, QPI measurements can be readily done in high magnetic fields. While initial pioneering studies have now allowed ARPES in low magnetic fields \cite{RYU2023147357,huang2023angle, huang2026magnetic,obando2026high}, the high-field regimes needed to study phase transitions remain well out of reach.

The main challenge of the use of QPI to study band structures is that for a full interpretation, typically comparison with a microscopic model of the band structure is required, which means that often a tight-binding model, either projected from a DFT calculation or using Slater-Koster integrals, is needed that is ideally constrained by ARPES measurements. For example in the ruthenates, the self-similarity of the electronic structure can otherwise easily result in erroneous assignment of features in QPI.

True to its name, \emph{quasiparticle} interference, sharp QPI signals can only be typically observed in a narrow energy range around the Fermi energy due to self energy effects. The lifetime broadening reflected in the imaginary part of the self energy and its increase with bias voltage is not the only factor that contributes to quick suppression and washing out of the signal, it often appears that the experimentally observed broadening is significantly larger than what is found from model calculations. This suggests that other processes contribute to the broadening, such as, for example, inelastic tunneling processes\cite{chi_quasiparticle_2025}. These will reduce the intensity and sharpness of the QPI signal with increasing energy, as more and more inelastic modes contribute.

Finally, for superconductors, ARPES has provided key insights into the structure of the superconducting gap of the cuprates through resolving the momentum space structure $|\Delta(\mathbf k)|$\cite{shen_1993_anisotropy,Ding1996}. QPI can in addition to the modulus of the order parameter also detect the relative sign between different parts of the normal state Fermi surface, providing information about the momentum-resolved sign structure of a superconducting gap. This is possible because for Bogoliubov quasiparticles, there is a fixed phase relation between the scattering patterns in the occupied and unoccupied states dependent on the sign structure of the order parameter on the bands that are involved in the scattering process\cite{hirschfeld_robust_2015,chi_extracting_2017,chi_determination_2017}.

\subsection{Correlating surface and bulk properties}

\begin{figure}
\includegraphics[width=\singlecolumnwidth]{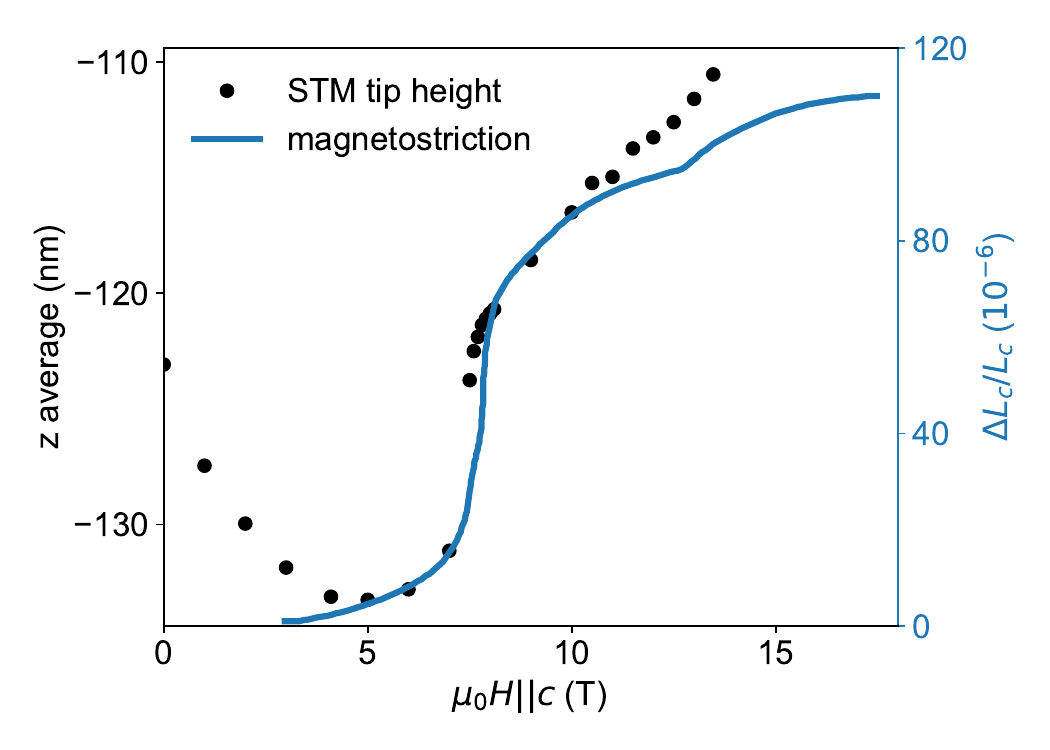}
   \caption{\textbf{Determining bulk properties from \emph{in-situ} STM measurements.} Tip-height $z$ measured in STM on a single crystal of \ce{Sr3Ru2O7} as a function of field at a temperature of $T=80\mathrm{mK}$ (black points), showing the transition to the polarized phase at $\sim 7.9\mathrm{T}$. The tip height is influenced by the magnetostriction of the materials in the STM head, but here the dominant change comes from the sample at the metamagnetic transition. Blue line is the magnetostriction measured in a dedicated set up of capacitive dilatometry at $20\mathrm{mK}$, showing the same transition. STM data from \citet{marques_atomic-scale_2022}, magnetostriction data extracted digitally from \citet{gegenwart_low-temperature_2006}.}
    \label{327magnetostriction}
\end{figure}

A common challenge in studies of bulk correlated electron materials is to relate the surface electronic structure to bulk properties. ARPES enables probing of the bulk electronic structure to some degree owing to its information depth.
STM is much more surface sensitive, the probing depth is often only the top-most layer and depends primarily on the wave function overlap, however allows probing bulk properties by recording volume changes of the sample with temperature or magnetic field. This provides a means to record the thermal contraction and magnetostriction of the sample with very high accuracy.\cite{crespo_thermal_2006,trainer_phase_2021,marques_atomic-scale_2022,benedicic_interplay_2022} As an example, for comparison, Fig.~\ref{327magnetostriction} shows the magnetostriction of \ce{Sr3Ru2O7} measured in STM and from a bulk measurement of capacitive dilatometry. Both show the metamagnetic transition at about $7.9\mathrm{T}$. In this way, the STM is sensitive to the bulk and surface properties simultaneously, enabling relating changes in the surface electronic structure directly to bulk phase transitions, or, alternatively, enabling confirmation whether the surface does indeed follow the same behaviour as the bulk without having to rely on the accuracy of, e.g., temperature or magnetic field control. While magnetostriction measurements as shown in Fig.~\ref{327magnetostriction}(a) are possible with a very high precision in an STM provided that the STM head is built from non-magnetic materials which do not themselves exhibit a strong magnetostriction (as, e.g., in \citet{white_stiff_2011}), measurements of the thermal contraction are in general more difficult because of significant thermal drift in the measurement and the temperature dependence of the piezo calibration. 

%% file: surface_properties.tex
\section{\NoCaseChange{\ce{Sr2RuO4}} -- suppressed superconductivity and emergent correlated states}
\label{sect214}

\subsection{Introduction}
The interest in \ce{Sr2RuO4} initially was not driven by a search for superconductivity, but included its potential as a metallic substrate as a back-gate for thin films of high-$T_c$ copper oxide superconductors\cite{lichtenberg_sr2ruo4_1992,lichtenberg_story_2002}. Its layered-perovskite crystal structure is compatible with that of the cuprates, enabling growth of superconducting films of high-tc materials on single crystals of \ce{Sr2RuO4}.\cite{lichtenberg_sr2ruo4_1992} Soon after the first synthesis of the material, however, the focus turned to its superconducting properties. It was the first copper-free layered perovskite to exhibit superconductivity\cite{maeno_superconductivity_1994}, and its discovery raised hopes that it could bring insight into the mechanism of high temperature superconductivity. The more measurements were done of the superconducting state of \ce{Sr2RuO4}, the more mysteries were found, with early reports claiming spin-triplet superconductivity,\cite{luke_time-reversal_1998, ishida_spin-triplet_1998} which however have been refuted by more recent work.\cite{pustogow_constraints_2019,Ishida2020}
One of the key drivers of studies of the ruthenates also by surface spectroscopic methods has been to unravel the nature of the superconducting order parameter in \ce{Sr2RuO4} -- a puzzle that remains unresolved after 30 years of intense research. While ARPES has played a key role in confirming the nodal character of the order parameter in the cuprates\cite{damascelli_angle-resolved_2003}, for \ce{Sr2RuO4}, the energy resolution is not sufficiently good to resolve its order parameter. STM is in principle ideally suited to resolve this question via Bogoliubov QPI\cite{rhodes_quasiparticle_2026}, however attempts to do so have failed to provide conclusive evidence. In this section, we will first introduce the electronic properties of bulk \ce{Sr2RuO4}, and then focus on the properties of the reconstructed surface layer. The surface, while initially seen as a hindrance to detecting superconductivity by STM, turns out to be a two-dimensional correlated material system that is worth studying in its own right, shining light into the mechanisms at play in its bulk properties but also of the other members of the strontium ruthenate family. 

\subsection{Electronic properties of the bulk}

\begin{figure}
    \includegraphics[width=\singlecolumnwidth]{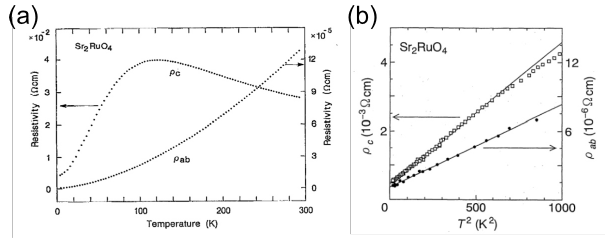}
    \caption{\textbf{Transport properties of \ce{Sr2RuO4}.} (a) Resistivity along the $a$/$b$-plane and along $c$ showing a strong anisotropy (adapted from \citet{lichtenberg_sr2ruo4_1992}). (b) The low temperature resistivity shows clear Fermi liquid behaviour with a $T^2$ scaling (taken from \citet{maeno_two-dimensional_1997}).}
    \label{properties214}
\end{figure}

\subsubsection{Normal state properties}
\begin{figure}
\includegraphics[width=\singlecolumnwidth]{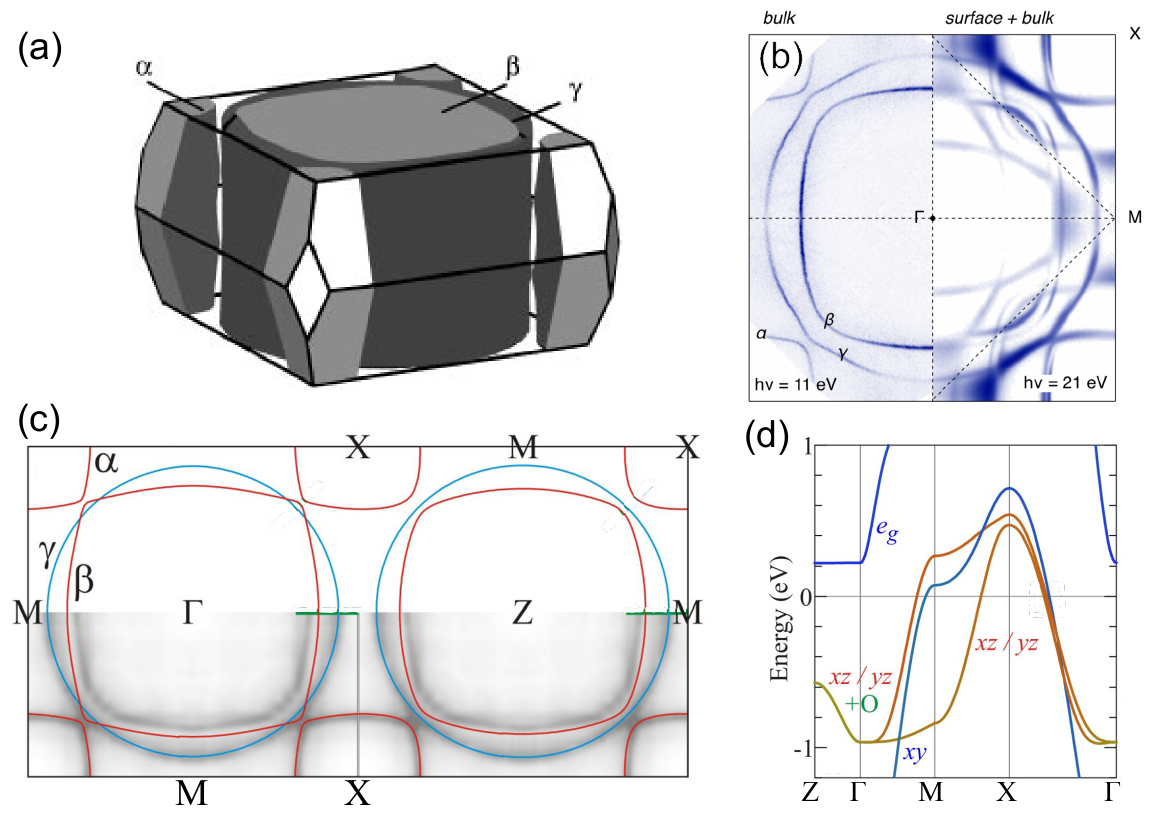} 
\caption{\textbf{Electronic structure from Quantum oscillations and ARPES.} (a) Fermi surface from quantum oscillations (panel reproduced from \citet{mackenzie_quantum_1996}), revealing three separate Fermi surface sheets which are highly two-dimensional. (b) Fermi surface from ARPES, showing the bulk electronic structure (reproduced from \citet{tamai_high-resolution_2019}). The bulk Fermi surface is measured following deliberate surface contamination to suppress the signal from the surface state. (c) Fermi surface from DFT and ARPES in comparison with (d) the bulk band structure. Panels (c,d) adapted from \citet{haverkort_strong_2008}.}
\label{qoarpes}
\end{figure}

As already mentioned in the introduction (section~\ref{subsect:highpurity}), the electronic structure of \ce{Sr2RuO4} is highly two-dimensional, evidenced by a resistivity anisotropy $\rho_c/\rho_{ab}$ larger than $500$\cite{lichtenberg_sr2ruo4_1992,mackenzie_quantum_1996}.
The samples exhibit the behaviour expected from a Fermi liquid: the resistivity at low temperatures shows Fermi-liquid like $T^2$-behaviour.\cite{mackenzie_quantum_1996,maeno_two-dimensional_1997}  Quantum oscillations show three bands crossing the Fermi energy, and confirm the anisotropy of the electronic structure: changes in the cross-sectional area of the Fermi surface sheets in the $c$-direction remain below $2\%$ (compare Fig.~\ref{qoarpes}(a))\cite{mackenzie_quantum_1996}, a finding also confirmed from ARPES\cite{yokoya_evidence_1996}.
Specific heat data shows an enhancement of the electronic density of states by a factor of 3.6\cite{maeno_two-dimensional_1997} compared to what would be expected from a DFT calculation, with similar values obtained from quantum oscillations\cite{mackenzie_quantum_1996}, showing moderately correlated behaviour.

\begin{table*}
\begin{ruledtabular}
    \begin{tabular}{llccc}
        Band & Dominant character & QO & ARPES & DMFT \\ \hline
        $\alpha$/$\beta$ & $d_{xz/yz}$ & $3.1$/$3.3$ & $3.2\ldots 4.4$ & $3.3$\\
        $\gamma$ & $d_{xy}$ & $3.1$ & $4.4\ldots 5$ & $4.5$ \\ \hline
        Reference & & \citet{mackenzie_quantum_1996} & \citet{tamai_high-resolution_2019} & \citet{Mravlje2011} \\
    \end{tabular}
    \end{ruledtabular}
    \caption{\textbf{Mass renormalizations in \ce{Sr2RuO4}.} Comparison of quasiparticle renormalisations inferred from quantum oscillations, ARPES and DMFT. The values for quantum oscillations are obtained from orbit-averaged cyclotron masses, for ARPES, the renormalization is that of the momentum-dependent velocity. From DMFT, the orbital-dependent quasiparticle residues are directly obtained. The values for DMFT are for $U=2.3\mathrm{eV}$ and $J=0.4\mathrm{eV}$. The renormalizations provided are $m^\star/m_\mathrm{LDA}$, where $m_\mathrm{LDA}$ is the band mass obtained from DFT in the local density approximation (LDA). The correspondence between these quantities is only approximate due to orbital hybridisation and spin-orbit coupling not considered here.}
    \label{renormalizations214}
\end{table*}

As introduced in section \ref{electructure}, the Fermi surface is governed by the $t_{2g}$ states of the Ru-4d orbitals, resulting in three bands crossing the Fermi energy. Quantum oscillations and ARPES reveal a Fermi surface of \ce{Sr2RuO4} composed of the three $t_{2g}$ bands (Fig.~\ref{qoarpes}(a, b)). DFT calculations (Fig.~\ref{qoarpes}(c, d)) capture the Fermi surface well, however to match the band structure with experiment requires significant mass renormalization, compare table~\ref{renormalizations214}. The renormalizations are close to a factor of $\sim 4$, but show some variations between bands of different orbital character. They are remarkably well captured by Dynamical Mean Field Theory (DMFT) calculations. This is also confirmed semiquantitatively in temperature-dependent ARPES measurements.\cite{hunter_fate_2023} Detailed comparison with ARPES measurements shows that the renormalization exhibits a significant apparent $k$-dependence\cite{tamai_high-resolution_2019}. This, however, can be shown to be due to the effect of marked orbital mixing due to spin-orbit coupling, and a self-energy which is dominantly local, but orbital-dependent.\cite{Mravlje2011,tamai_high-resolution_2019}. Moreover, both theory and experiment show that the effect of spin-orbit coupling itself is also enhanced due to correlation effects.\cite{kim_spin-orbit_2018,tamai_high-resolution_2019}. While for pure \ce{Sr2RuO4}, the $d_{xy}$ VHs is above the Fermi energy and can therefore only be seen in ARPES at elevated temperatures, doping with La allows to tune the VHs below the Fermi energy\cite{Shen2007}. It is estimated to be at about at about $15\mathrm{meV}$ above the Fermi energy.

\subsubsection{Superconductivity}

\begin{figure}
\includegraphics[width=\singlecolumnwidth]{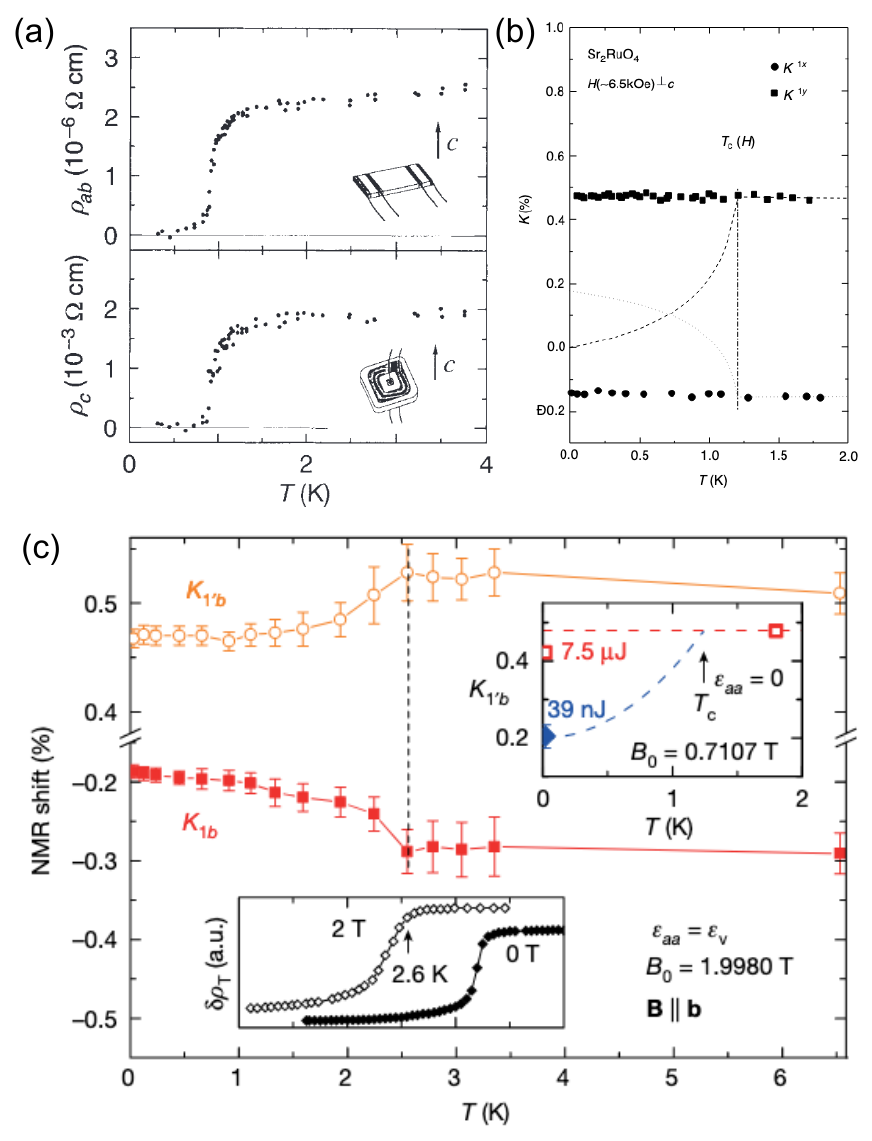} 
\caption{\textbf{Superconductivity and Knight shift in \ce{Sr2RuO4}.} (a) Superconducting transition of \ce{Sr2RuO4} as seen in resistivity.\cite{maeno_superconductivity_1994} (b) Original measurement of the Knight shift of $^{17}\mathrm{O}$, interpreted in terms of spin-triplet pairing due to the absence of a change in Knight shift when entering the superconducting state (panel reproduced from \citet{ishida_spin-triplet_1998}). (c) Recent measurements of the $^{17}O$-Knight shift showing a clear change when entering the superconducting state, shown here for a measurement under uniaxial strain (reproduced from 
\cite{pustogow_constraints_2019}). The inset demonstrates that the observation of the Knight shift depends sensitively on the energy of the NMR pulse.}
\label{knightshift}
\end{figure}

Ever since the discovery of superconductivity in \ce{Sr2RuO4}\cite{maeno_superconductivity_1994} (Fig.~\ref{knightshift}(a)), it has been argued that it may exhibit a triplet condensate\cite{rice_sr_1995,baskaran_why_1996} driven by ferromagnetic fluctuations\cite{rice_sr_1995} or Hund's coupling \cite{baskaran_why_1996}. This was supported by early work suggesting the absence of a Knight shift in the superconducting state of \ce{Sr2RuO4} from Nuclear Magnetic Resonance measurements\cite{ishida_spin-triplet_1998} (Fig.~\ref{knightshift}(b)) and signatures of time reversal symmetry breaking in $\mu$SR on entering the superconducting state\cite{luke_time-reversal_1998}. Both were interpreted as evidence for triplet pairing and have resulted in intense efforts to resolve the symmetry of the order parameter. Additional evidence for an unconventional superconducting order parameter comes from the extreme sensitivity of the superconductivity to defects: with increasing defect concentration the superconducting $T_\mathrm c$ is very quickly suppressed already for very low concentrations\cite{mackenzie_extremely_1998}. For a conventional $s$-wave superconductor with an isotropic gap, the $T_\mathrm c$ is expected to remain relatively insensitive to non-magnetic defects. 

While even after thirty years of research, the nature of the order parameter remains controversial, more recent measurements have brought a bit more clarity: new experiments measuring the Knight shift undertaken with a lower radiofrequency pulse energies show evidence for a Knight shift more consistent with singlet pairing\cite{pustogow_constraints_2019} (Fig.~\ref{knightshift}(c)). The interpretation of the signatures of time-reversal symmetry breaking observed in zero-field µSR experiments remains under debate. Recent measurements suggest that the magnitude of the spontaneous magnetic fields depends sensitively on crystal inhomogeneity\cite{li_origin_2026}, raising questions about the microscopic mechanism by which these fields are generated. The superconducting properties have also been found extremely sensitive to uniaxial strain\cite{hicks_strong_2014,steppke_strong_2017} with a maximum in $T_\mathrm c$ for moderate levels of uniaxial strain where the vHS moves through the Fermi level\cite{Barber2018,sunko_direct_2019,hunter_non-landau_2026}. This observation is difficult to reconcile with a purely odd-parity order parameter, for which the superconducting gap vanishes at the time-reversal-invariant momenta hosting the relevant Van Hove singularities. Theoretical studies which model the pairing from spin-fluctuations in a Hubbard-Kanamori model point towards a spin-singlet order parameter with $d$-wave symmetry\cite{romer_leading_2022,profe_competition_2024,profe_magic_2024}. A spin resonance reported in inelastic neutron scattering and interpreted as evidence for horizontal line nodes \cite{iida_horizontal_2020} could not be reproduced in subsequent measurements\cite{jenni_neutron_2021}. The absence of an established superconductivity-induced spin resonance limits the constraints that can presently be placed on the sign structure of the superconducting order parameter from neutron scattering. The symmetry of the order parameter remains an active topic of research.\cite{maeno_still_2024,mattoni_direct_2025,li_origin_2026}

\subsection{Emergent phenomena at the surface layer of \ce{Sr2RuO4}}

\subsubsection{Surface electronic structure -- interplay of octahedral rotations and spin-orbit coupling}
\label{sro214socgap}

\begin{figure}
    \includegraphics[width=\singlecolumnwidth]{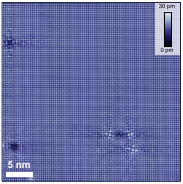}
    \caption{\textbf{Topography of the SrO-terminated surface of \ce{Sr2RuO4}.} Topography after low-temperature cleave of a single crystal of \ce{Sr2RuO4}, showing the SrO terminated surface.  
    Figure adapted from \citet{marques_magneticfield_2021}.
    }
    \label{214surfaceandspectra}
\end{figure}

The ruthenates cleave well between the \ce{SrO} layers, and routinely exhibit atomically clean surfaces of the \ce{SrO} termination (compare Fig.~\ref{214surfaceandspectra})\cite{barker_stm_2003,pennec_cleaving-temperature_2008,wang_quasiparticle_2017}, making them suitable for studies by ARPES and quasi-particle interference imaging.  

\begin{figure}
\includegraphics[width=\singlecolumnwidth]{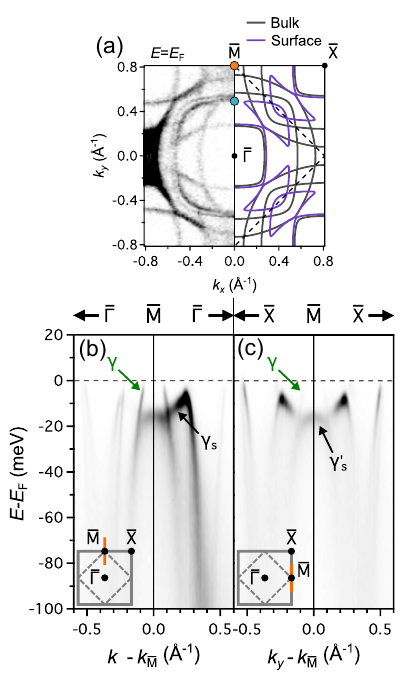}
\caption{\textbf{Surface electronic structure of \ce{Sr2RuO4}.} (a) Fermi surface of the surface electronic structure as seen on a clean surface by ARPES superimposed with the bulk states (left half) and tight-binding model of the surface and bulk electronic structure. (b, c) Cuts through the Brillouin zone measured on a clean surface along $\bar{\Gamma}-\bar{M}-\bar{\Gamma}$ and $\bar{X}-\bar{M}-\bar{X}$.  Adapted from \citet{morales_hierarchy_2023}.}
\label{arpes214}
\end{figure}

One of the earliest controversies about the electronic structure of \ce{Sr2RuO4} stemmed from the surface reconstruction, Fig.~\ref{fig:surf-recons} and what appeared to be contradictory results from ARPES and quantum oscillations\cite{Lu1996Sr2RuO4VHS,Puchkov1998Sr2RuO4ARPES}: ARPES measurements from clean surfaces show a Fermi surface as in Fig.~\ref{arpes214}(a) which appears completely at odds with the electronic structure determined from bulk measurements (Fig.~\ref{qoarpes})\cite{damascelli_fermi_2000,veenstra_determining_2013,morales_hierarchy_2023}. Likewise, LEED and STM show evidence for a different surface structure\cite{matzdorf_ferromagnetism_2000,matzdorf_surface_2002}. In LEED, in addition to the diffraction peaks expected for the one-atom unit cell, additional peaks at $\sqrt{2}\times\sqrt(2)$ positions are observed, Fig.~\ref{fig:surf-recons}(a), revealing a doubling of the unit cell. The structure refinement to fit the evolution of the peak intensity $I$ with the electron beam energy $eV$ reveals a rigid in-plane octahedral rotation in the surface layer, confirming that the \ce{SrO} surface undergoes a surface reconstruction. This reconstruction was interpreted in terms of the surface becoming ferromagnetic based on DFT calculations.

\begin{figure}
    \includegraphics[width=\singlecolumnwidth]{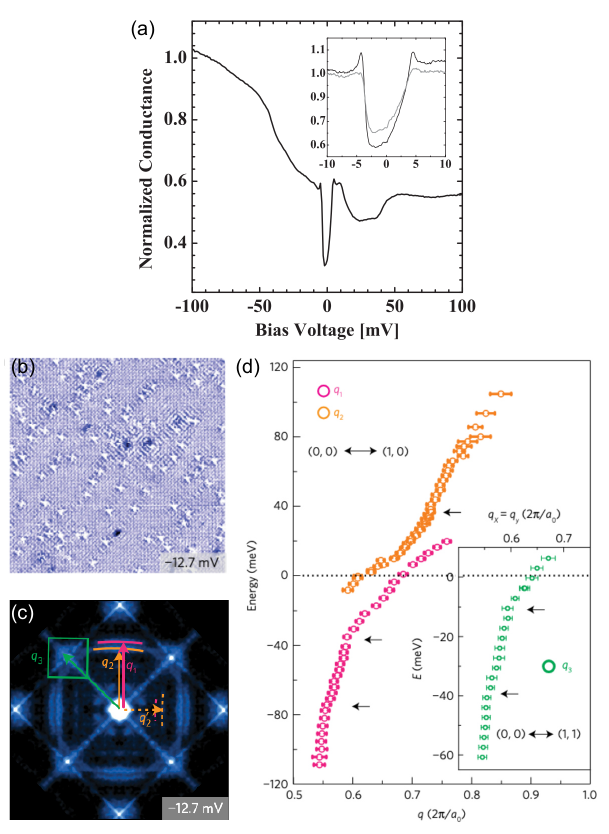}
    \caption{\textbf{QPI of \ce{Sr2RuO4}.} (a) Differential conductance spectrum measured at 20~mK. Figure from~\cite{barker_stm_2003}. (b) Differential conductance map ($T=4.3\mathrm{K}$, $34\times34\mathrm{nm}^2$) and (c) Fourier transformation, showing clear signatures of quasiparticle interference. (d) Energy dependence of two of the most prominent q-vectors, $q_1$ and $q_2$. Figure adapted from \citet{wang_quasiparticle_2017}.}
    \label{qpi214-1}
\end{figure}

In the surface layer, the octahedral rotation means that the surface undergoes a Lifshitz transition, with the $d_{xy}$ VHs now below the Fermi energy (compare Fig.~\ref{arpes214}(b, c)). 
In combination with the octahedral rotation, which results in orbital mixing, the spin-orbit coupling induces hybridization gaps in the surface electronic structure as discussed in sect.~\ref{octrotations} (see Fig.~\ref{fig:Sr2RuO4rotations}). Most notably, the hybridization between the $d_{xy}$ and $d_{xz/yz}$ bands results in a hybridization gap right at the Fermi energy. This hybridization gap has been observed in both ARPES and STM\cite{morales_hierarchy_2023,chandrasekaran_engineering_2024,kondo_anomalous_2024}.
In ARPES, the lower edge of the hybridization gap is directly visible just below the Fermi level, Fig.~\ref{arpes214}(c), while in STM it is seen as a significant depletion of the differential conductance close to zero bias by about $40\%$, seen in tunneling spectra, Fig.~\ref{qpi214-1}(a), suggesting a similar reduction in the DOS. This depletion in the DOS is difficult to explain from the bulk electronic structure, and was in the past interpreted as evidence for a correlated state\cite{wang_quasiparticle_2017} or as emerging due to the formation of a CDW-like order\cite{marques_magneticfield_2021}. From a DFT calculation without spin-orbit coupling, the density of states is largely expected to be flat in the vicinity of the Fermi energy, except for the $d_{xy}$ VHs, which results in a peak. In addition to gap-like features, the differential conductance has two step-like features at $\pm40\mathrm{mV}$ which have been interpreted as due to inelastic tunneling\cite{wang_quasiparticle_2017} and excitation of vibrational modes in the \ce{SrO} layer. High-resolution electron energy loss spectroscopy shows signatures of vibrational excitations in the same energy range due to modes associated with vertical motion of the Sr atoms, and a tilt-mode associated with the \ce{RuO6} octahedron\cite{ismail_surface_2003}.

The spectral function measured by ARPES broadens out quickly with increasing energy beyond binding energies of about $100\mathrm{meV}$\cite{tamai_high-resolution_2019,morales_hierarchy_2023}, suggesting a strong influence of electronic correlation effects as well as possibly due to coupling to bosonic modes\cite{Aiura2004RuthenateKinks,akebi_low-energy_2019}.

While the octahedral rotations could be expected to result in stronger correlations compared to the bulk and eventually an orbital selective Mott transition (OSMT) as argued for \ce{Ca_{2-x}Sr_xRuO4}\cite{nakatsuji_quasi-two-dimensional_2000,anisimov_orbital-selective_2002}, such an increase in correlations is not clearly seen in experiment. It has been argued that the orbital mixing induced by spin-orbit coupling and octahedral rotations suppresses formation of an OSMT\cite{kondo_anomalous_2024}. We return to a discussion of the signatures of electronic correlations in Section~\ref{correlations214}.

First measurements of the quasi-particle interference of \ce{Sr2RuO4} already showed that the two-dimensional nature of these materials results in sharp features (see Fig.~\ref{qpi214-1}(b,c)) \cite{wang_quasiparticle_2017}. The Fourier transform of the real-space differential conductance maps, Fig.~\ref{qpi214-1}(c), shows the atomic peaks at $(0,\pm1), (\pm1,0)$ corresponding to the one-atom unit cell, and in addition, peaks at $(\pm1/2,\pm1/2)$ consistent with the two-atom unit cell. The initial interpretation of these QPI measurements was typically linked to the bulk electronic structure, which enables basic assignment of the bands, though a detailed comparison with ARPES shows that the scattering vectors are indeed more consistent with the surface electronic structure detected in ARPES.\cite{tamai_high-resolution_2019}. The quasiparticle interference shows evidence for an avoided crossing reminiscent of renormalisation effects close to the Fermi energy (Fig.~\ref{qpi214-1}(c)),\cite{wang_quasiparticle_2017}, which however can be explained as a signature of the spin-orbit gap (compare Fig.~\ref{arpes214}(b, c)).\cite{rhodes_revealing_2026}

\begin{figure*}
    \includegraphics[width=\doublecolumnwidth]{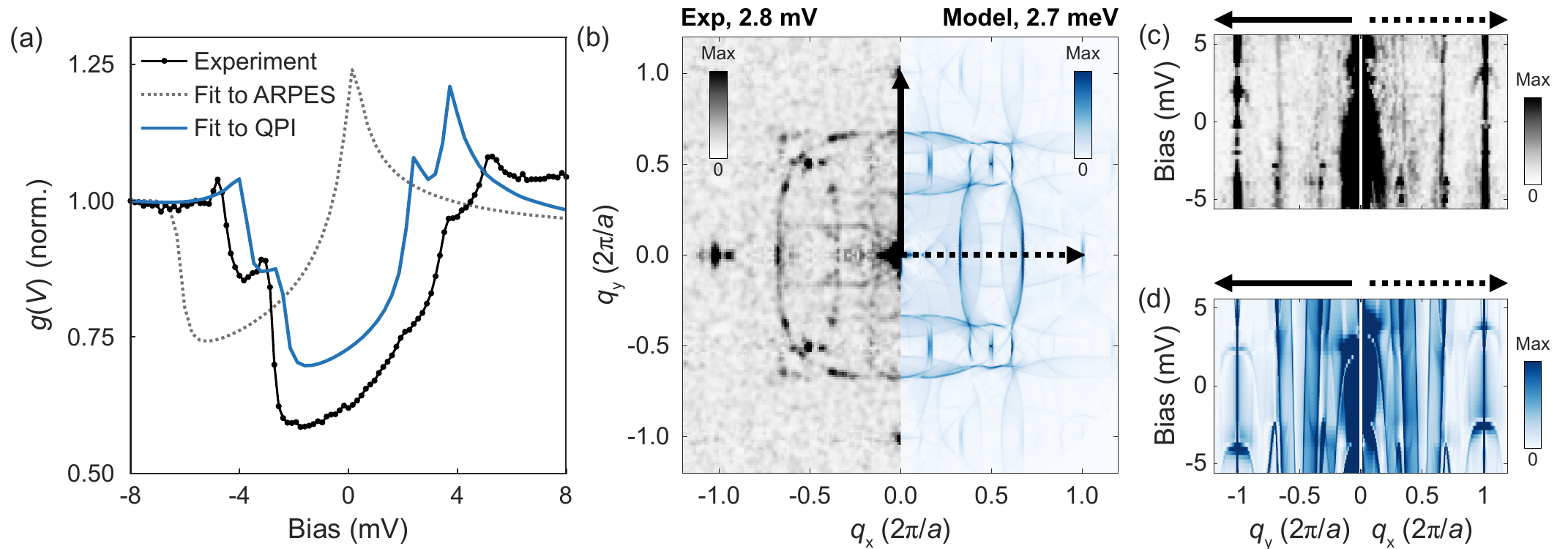}
    \caption{\textbf{Comparison of optimized tight-binding model with QPI.} (a) Tunneling spectrum compared to the calculated differential conductance for the electronic band structure matched to ARPES (dashed gray line) and refined to match the QPI (blue line). (b-d) comparison of experimentally measured and calculated QPI for a constant energy cut (b) and sections through the QPI along the two high-symmetry directions (c, d). The patterns are reproduced with remarkable agreement. Figure adapted from \citet{chandrasekaran_engineering_2024}.}
    \label{qpi214-2}
\end{figure*}

A more detailed description of the surface electronic structure can be achieved by using tight-binding models projected from DFT calculations as a starting point, and then matching them to the electronic structure as measured by ARPES and further refinement to match the QPI signal.\cite{chandrasekaran_engineering_2024}
Fig.~\ref{qpi214-2} shows the agreement obtained between continuum QPI calculations and experimental data for \ce{Sr2RuO4}, following such refinement of the band structure against ARPES (Fig.~\ref{arpes214}) and with further adjustments to improve the agreement with QPI. The pronounced gap-like feature in the tunneling spectrum where the differential conductance is suppressed by almost $40\%$ is well reproduced by the SOC-induced hybridization gap\cite{morales_hierarchy_2023,chandrasekaran_engineering_2024}. 
To capture details of the spectrum requires introducing a symmetry breaking term which splits the Van Hove singularities at the edges of the spin-orbit coupling induced gap. Once these terms are added, the experimentally observed quasi-particle interference patterns are reproduced with a remarkable level of detail in the continuum-QPI calculations(Fig.~\ref{qpi214-2}(b-d)), down to details including the symmetry-breaking changes of the band structure on an energy scale of $\sim1\mathrm{meV}$, and how the intensity of the peaks due to the atomic lattice behave as a function of energy. The origin of this nematic term is an open question, but possibilities include strain in the material from inclusions or mounting of the sample.

It is also notable that the spin-orbit coupling induced gap ends up symmetric around the Fermi energy, which is suggestive that the precise value of the octahedral rotation angle is stabilized by the opening of this gap and confirming a significant feedback between the structural and electronic degrees of freedom during formation of the surface reconstruction.

\subsubsection{Correlations effects in the surface layer}
\label{correlations214}

For the bulk of \ce{Sr2RuO4}, the impact of correlation effects is well understood. A comparison of the self-energy obtained from ARPES measurements with dynamical mean field theory calculations reveals excellent agreement.\cite{tamai_high-resolution_2019} The DMFT self energy shows orbital-dependent band renormalizations by a factor of 3 to 4 and a significant broadening of the quasiparticle states once one considers energies larger than $\sim 100\mathrm{meV}$. Notable features of the DMFT calculations are significant enhancement of the spin-orbit coupling due to correlation effects and the importance of Hund's coupling, clearly placing \ce{Sr2RuO4} in a separate class of correlated materials than, e.g., the cuprates, where correlation effects appear largely captured by a Mott-Hubbard Hamiltonian.
The correlation effects in the surface layer result in band renormalizations that are similarly strong, if not stronger, compared to the bulk.\cite{kondo_orbital-dependent_2016} The naive expectation would be that the octahedral rotations result in stronger correlation effects by reducing the band width of the $d_{xz/yz}$ bands, whereas for the $d_{xy}$ band, the VHs moves below the Fermi energy, resulting in a different band filling. Nevertheless, a recent study of the surface layer suggests that the self energy is rather similar to that of the bulk, supported by detailed analysis of ARPES spectra and comparison with DMFT calculations.\cite{rhodes_revealing_2026} Similar to the bulk, the surface layer shows significantly enhanced spin-orbit coupling.\cite{kondo_anomalous_2024,rhodes_revealing_2026}

\subsubsection{Stabilizing higher order Van Hove singularities}

\begin{figure}
    \includegraphics[width=\singlecolumnwidth]{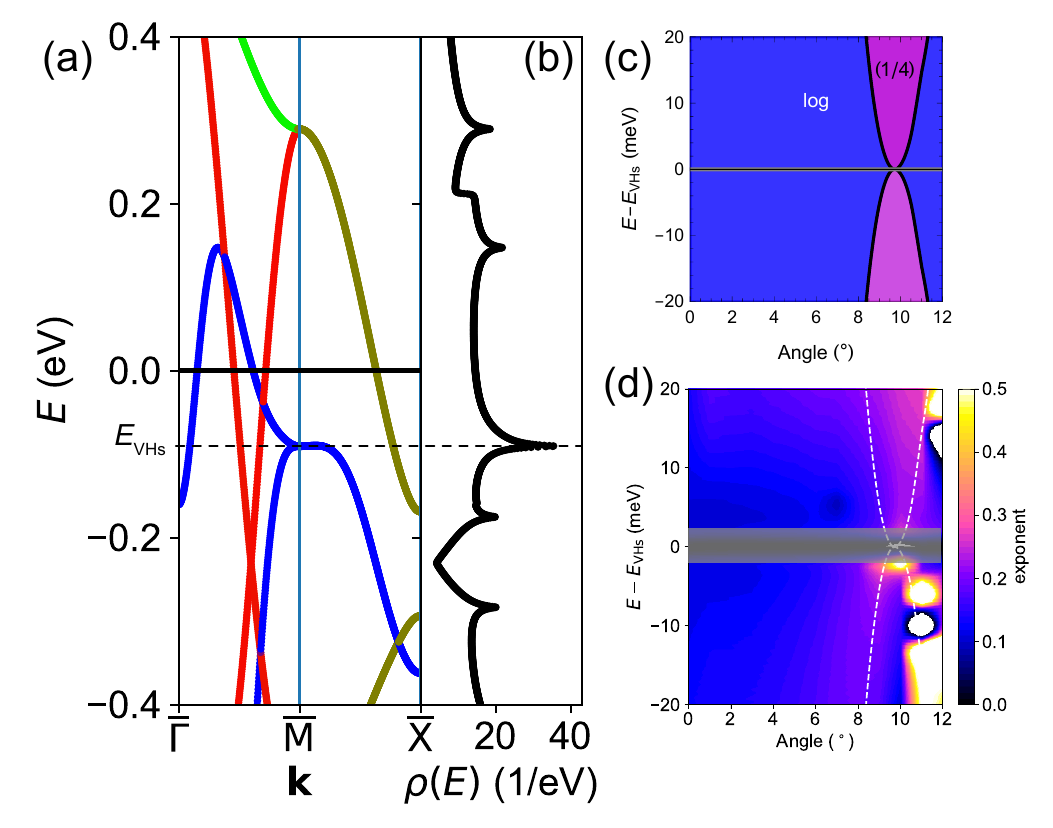}
    \caption{\textbf{Higher-order Van Hove singularities in \ce{Sr2RuO4}.} (a,b) Band structure (a) and density of states (b) for a tight-binding model of the electronic structure of \ce{Sr2RuO4}, highlighting the $d_{xy}$ Van Hove singularity. (c-d) schematic theoretical phase diagram of the order of the Van Hove singularity (c) and the numerically calculated one (d). It can be seen how the $d_{xy}$ Van Hove singularity is a logarithmic singularity for most octahedral rotation angles except close to $\theta\sim 10^\circ$, where it develops into a VHs with strength $1/4$. Taken from \citet{chandrasekaran_engineering_2024}.}
    \label{vhs214}
\end{figure}

In the context of understanding the exponents of temperature dependence of thermodynamic quantities in \ce{Sr3Ru2O7}, it has been argued that octahedral rotations play a role in determining the strength of the Van Hove singularities in the band structure.\cite{efremov_multicritical_2019}
In the surface layer of \ce{Sr2RuO4}, the changes in the band structure with octahedral rotation not only give rise to the spin-orbit-coupling induced gap that is observed in ARPES and QPI, but they can be shown to also influence the strength of the Van Hove singularities (see also sect.~\ref{octrotations}) and introduce additional ones at the edges of the SOC-induced gap\cite{chandrasekaran_engineering_2024}. The Van Hove singularities can be driven to become higher order singularities with structural distortions as shown exemplarily for the $d_{xy}$ VHs in Fig.~\ref{vhs214}. The $d_{xy}$ Van Hove singularity as modelled from a DFT-derived tight-binding model (Fig.~\ref{vhs214}(a)) is the most prominent feature in the density of states (Fig.~\ref{vhs214}(b)) within $\pm100\mathrm{meV}$ of the Fermi energy. Both, from analytical theory (Fig.~\ref{vhs214}(c)) as well as from the logarithmic derivative of the density of states with respect to energy (Fig.~\ref{vhs214}(d)), the order of the VHs undergoes a change from logarithmic to a higher-order VHs with exponent $1/4$ at rotation angles $\theta\sim10^\circ$, however it does not reach the value of $1/2$ suggested for \ce{Sr3Ru2O7}\cite{efremov_multicritical_2019}. The change in the order of the VHs with octahedral rotation angle highlights the interplay between structural and electronic degrees of freedom in ruthenates.

\subsubsection{Emergent orders}

\begin{figure}
    \includegraphics[width=\singlecolumnwidth]{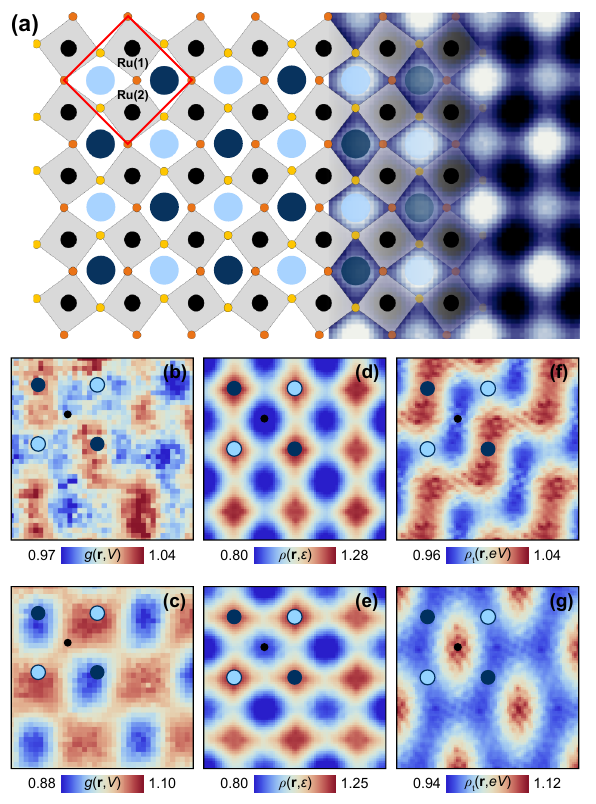}
    \caption{\textbf{Checkerboard charge modulation.} (a) Model and image of the checkerboard charge modulation found in the surface layer of \ce{Sr2RuO4}. (b, c) Experimental differential conductance maps $g(\mathbf{r}, V )$ taken at the energy of the vHs at (b) positive energy, $V = 3.5\mathrm{mV}$ and (c) negative energy, $V = -3.5\mathrm{mV}$ at which the checkerboard order is most prominent. (d, e) Continuum LDOS $\rho(\mathbf{r}, E)$ calculated at  a height $z = 5\mathrm{\AA}$ above the surface at (d) $V= 5\mathrm{meV}$ and (e) $V= -5\mathrm{meV}$. (f, g) calculated differential conductance map $\rho_t(\mathbf{r}, eV )$ at (f) $V = 5\mathrm{mV}$ and (g) $V = -5\mathrm{mV}$, emulating the effect of the feedback loop of the STM (see main text) for $E_\mathrm{set} = 10\mathrm{meV}$. The intensity of all images has been normalized by the spatial average, color bars indicate relative intensity. Filled dark and light blue circles mark the positions of Sr atoms, black filled circles of the Ru atoms. Figure adapted from \citet{kreisel_quasi-particle_2021}.}
    \label{checkerboard}
\end{figure}

Already in the first STM studies of \ce{Sr2RuO4}, clear evidence for checkerboard charge order in the surface layer was detected\cite{matzdorf_ferromagnetism_2000}, however without being able to provide a conclusive explanation for its origin: the octahedral rotations themselves leave the Ru atoms (and the Sr atoms) in symmetry-equivalent positions, and therefore are not expected to give rise to a charge modulation. The checkerboard charge order is strongest on an energy scale consistent with the SOC-induced hybridization gap\cite{marques_magneticfield_2021}, and is centred on the Sr atoms. The latter is unexpected, because the description of the low energy electronic structure only considers the Ru $t_{2g}$ orbitals. Based on symmetry arguments, one can show that a Sr-centred checkerboard charge order implies a $C_4$ symmetry breaking which renders the in-plane oxygen bonds between the two principal crystallographic directions inequivalent. While such symmetry breaking has been reported, its origin is unclear, possibly including extrinsic effects such as strain from sample mounting.
Initially, models of the low energy electronic structure described the checkerboard charge order and $C_4$ symmetry breaking by two separate terms in the Hamiltonian\cite{marques_magneticfield_2021,kreisel_quasi-particle_2021}, achieving good agreement between the calculations and experiment.
In experimental data, the checkerboard charge order shows a phase shift between positive and negative bias voltages (see Fig.~\ref{checkerboard}), as would be expected for an electronically driven charge density wave.

Other possible explanations for surface or near-surface emergent order have been proposed. Most recently it has been suggested that the surface of \ce{Sr2RuO4} may exhibit loop current orders\cite{fittipaldi_unveiling_2021,mazzola_signatures_2024}. $\mu$-spin rotation, which is sensitive to local magnetic fields in the sample, shows evidence for time-reversal symmetry breaking, suggesting that something in the \ce{Sr2RuO4} samples becomes magnetic. Later analysis of the dichroic signals in photoemission\cite{mazzola_signatures_2024} has been interpreted as supporting evidence. 
It appears, however, that the low energy electronic structure of the surface of \ce{Sr2RuO4} can be captured in models that do not incorporate a loop current order. Continuum local density of state calculations for tight-binding models that include loop current orders suggest that spin-polarized STM experiments would be able to detect such a loop current state if it exists\cite{morisseau_how_2026}.

\subsection{Controlling octahedral distortions}
Both, the structural distortion as well as the response of the bulk electronic structure suggest that uniaxial and biaxial strain provide pathways to control the electronic structure and tune correlation effects.

The impact of uniaxial strain on the bulk superconductivity has been studied in detail, showing a dramatic increase of the superconducting transition temperature with uniaxial strain by almost a factor of three\cite{steppke_strong_2017}. This increase has been ascribed to the $d_{xy}$ VHs crossing the Fermi energy\cite{Barber2018}, an effect that was confirmed from ARPES measured on samples where the surface states have been suppressed\cite{sunko_direct_2019}.

\begin{figure}
    \centering
    \includegraphics[width=\singlecolumnwidth]{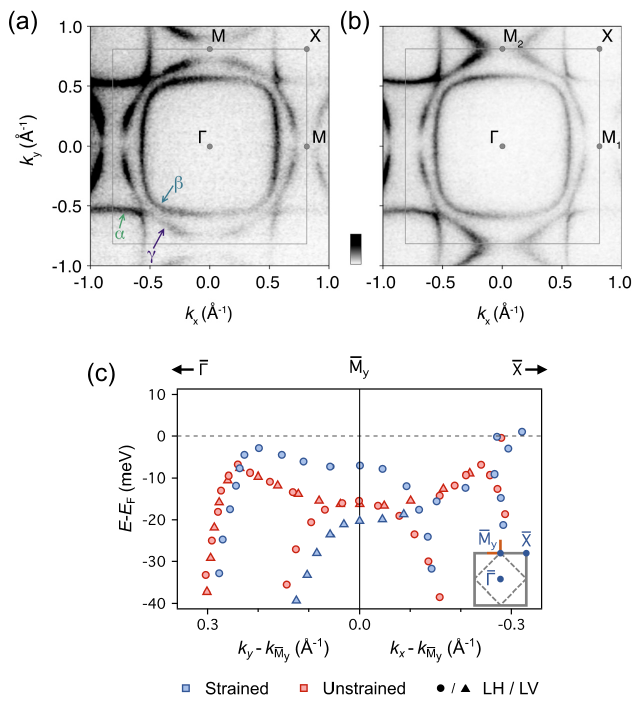}
    \caption{\textbf{Influence of uniaxial strain on surface electronic structure.} Fermi surface from ARPES for (a) unstrained \ce{Sr2RuO4} and (b) uniaxially strained \ce{Sr2RuO4}. In these measurements, the surface bands have been suppressed by cleaving the samples in air. (c) Surface electronic structure of \ce{Sr2RuO4} with and without uniaxial strain, showing a clear splitting of the $d_{xy}$ VHs due to the strain. (panels a, b from \citet{sunko_direct_2019} and panel c from \citet{morales_hierarchy_2023}.}
    \label{fig:kingstrain}
\end{figure}

\begin{figure*}
    \centering
    \includegraphics[width=\doublecolumnwidth]{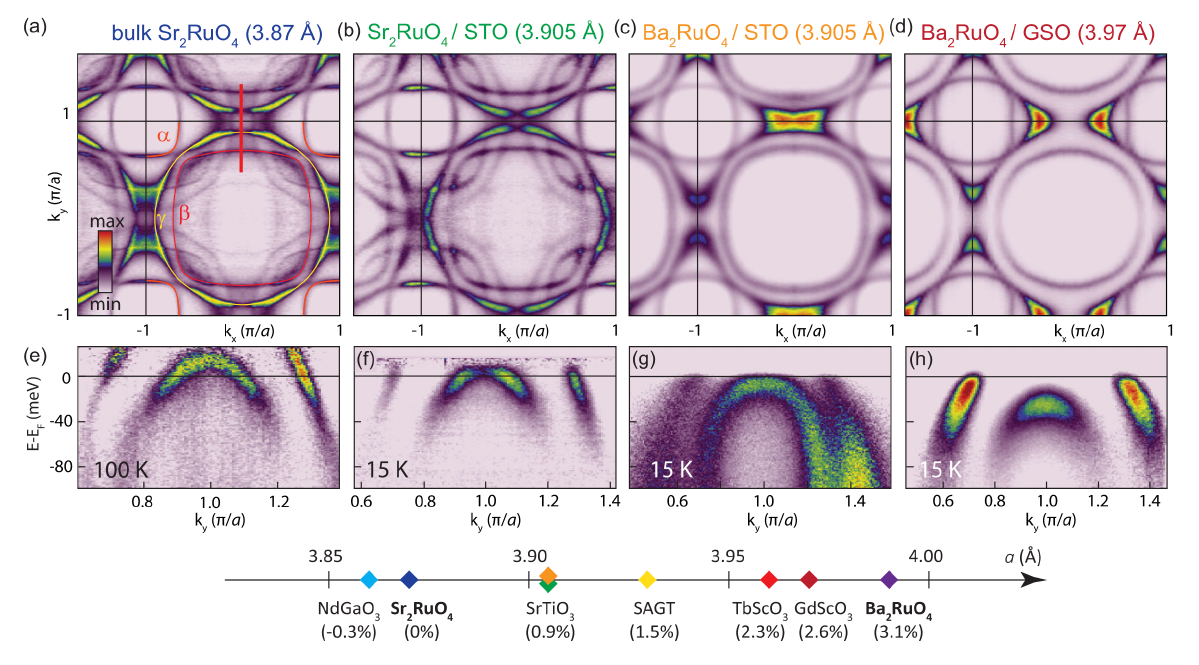}
    \caption{\textbf{Influence of epitaxial strain on electronic structure.} (a-d) Fermi surface obtained from ARPES measurements of thin films of (a,b) \ce{Sr2RuO4} and (c,d) \ce{Ba2RuO4} on a bulk sample (a) and different substrates (b-d) with increasing lattice constant from left to right. It can be seen how the epitaxial strain and increased lattice constant removes the backfolding due to the octahedral rotation and how the VHs moves from above the Fermi energy (a,b) to below the Fermi energy (c,d). This is more clearly seen in cuts through the $M$-point of the tetragonal Brillouin zone where the VHs is located. Reproduced from \citet{burganov2016strain}.}
    \label{fig:burganovstrain}
\end{figure*}

ARPES measurements on a \ce{Sr2RuO4} sample with uniaxial strain applied along the $(100)$ direction show that the $d_{xy}$ VHss in the direction normal to the strain moves below the Fermi energy, while the other pair remains above (Fig.~\ref{fig:kingstrain}(a,b)).\cite{sunko_direct_2019} To avoid the detrimental effects of stray electric fields on the detection of the photoelectrons as might occur for a piezo-electric strain cell\cite{hicks_piezoelectric-based_2014}, the measurements were performed exerting the uniaxial strain by using differential thermal contraction, requiring multiple samples to map the electronic structure evolution across the Lifshitz transition. In later work\cite{hunter_non-landau_2026}, a similar strain set up was combined with the sample milled into a wedge shape using focussed ion beam techniques, so that the sample can be studied under different applied strain by changing the position probed on the sample. These measurements revealed that the broadening of the $d_{xy}$ band dispersion shows non-Fermi-liquid like behaviour as the $d_{xy}$ VHs is tuned through the Fermi energy, however no evidence for a quantum phase transition is found since no singularity in the mass enhancement was resolved.

The impact of uniaxial strain on the surface layer is more complex: rather than simply modifying hopping terms, as is to first order the case in the bulk, or changing the octahedral rotation, the experimentally observed changes to the electronic structure (Fig.~\ref{fig:kingstrain}(c)) are best described by models where the uniaxial strain distorts the octahedra, modifying Ru-O bond lengths, but having minimal impact on octahedral rotations or tilts themselves.\cite{morales_hierarchy_2023} The 4-fold degenerate $d_{xy}$-vHS at the M-point splits under uniaxial strain, providing a rather direct measure of the energy scan associated with the induced strain. At the same time, the strain drives multiple Lifshitz transitions in the surface electronic structure, moving the upper edge of the spin-orbit coupling induced gap below the Fermi level in selected momentum-space directions. It also brings the minimum of the $e_g$-derived states -- hybridised with the $d_{xy}$ bands -- below the Fermi level, creating a new Fermi pocket analogous to the so-called $\delta$ sheet in Sr$_3$Ru$_2$O$_7$ (see Section~\ref{sect327}). Moreover, these results suggest that to change the octahedral rotation in the surface requires either biaxial strain or hydrostatic or chemical pressure.

\begin{figure}
    \centering
    \includegraphics[width=\singlecolumnwidth]{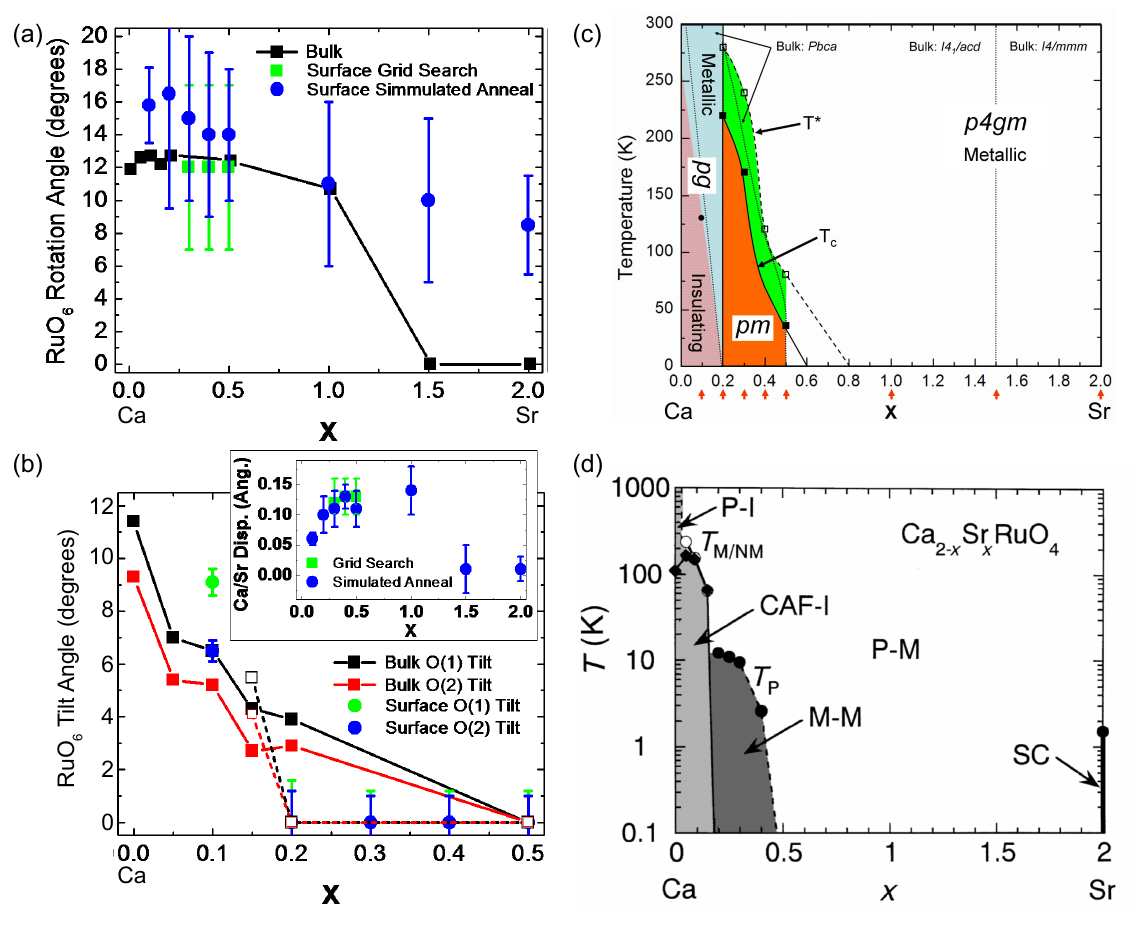}
    \caption{\textbf{Surface and Bulk phase diagram of \ce{Ca_{2-x}Sr_xRuO4}.} (a, b) Octahedral rotations (a) and tilts (b) in the surface layer of \ce{Ca_{2-x}Sr_xRuO4}. Octahedral rotations are larger in the surface layer than in the bulk, whereas octahedral tilts are comparable. (c) surface phase diagram resulting from the structural characterization in (a,b), with the structural transition $T_c$ between a phase $p4gm$ symmetry with only octahedral rotations and the $pg$ phase with lower symmetry due to tilts. (d) Bulk phase diagram of \ce{Ca_{2-x}Sr_xRuO4} for comparison, showing a paramagnetic insulating (P-I) phase near $x=0$, followed by a canted antiferromagnetic insulator (CAF-I), a magnetic metal (M-M) and a paramagnet metal (P-M). Only \ce{Sr2RuO4} ($x=2$) exhibits superconductivity. Panels a-c adapted from \citet{moore_manifestations_2008}, (d) from \citet{nakatsuji_quasi-two-dimensional_2000}.}
    \label{fig:plummerphasediagram}
\end{figure}

As one might expect from geometric considerations, the octahedral rotation in the surface layer can be reduced by increasing the lattice constant or through biaxial strain. This has been shown by epitaxial strain and replacing \ce{Sr} by \ce{Ba} which has a larger ionic radius\cite{burganov2016strain}. While \ce{Ba2RuO4} as a bulk material does not exist, growth of thin films by MBE has been successful. From ARPES measurements, it can be seen that the backfolding is lifted with increasing epitaxial strain, which shows that the rotation in the surface layer is weakened (see Fig.~\ref{fig:burganovstrain}(a-d)). At the same time, the $d_{xy}$ VHs of the bulk (or sub-surface) electronic structure moves from above the Fermi energy (Fig.~\ref{fig:burganovstrain}(a, b)) to below the Fermi energy (Fig.~\ref{fig:burganovstrain}(c, d)).  

Rather than applying external forces to induce structural changes and control the octahedral rotations, an alternative route is to use internal (chemical) pressure. Chemically, the cation Sr can be isoelectronically substituted either by Ca or Ba. Ca has a smaller ionic radius, and so results in a positive chemical pressure, reducing the size of the unit cell, which induces octahedral rotations and tilts. 

\begin{figure*}
    \centering
    \includegraphics[width=\doublecolumnwidth]{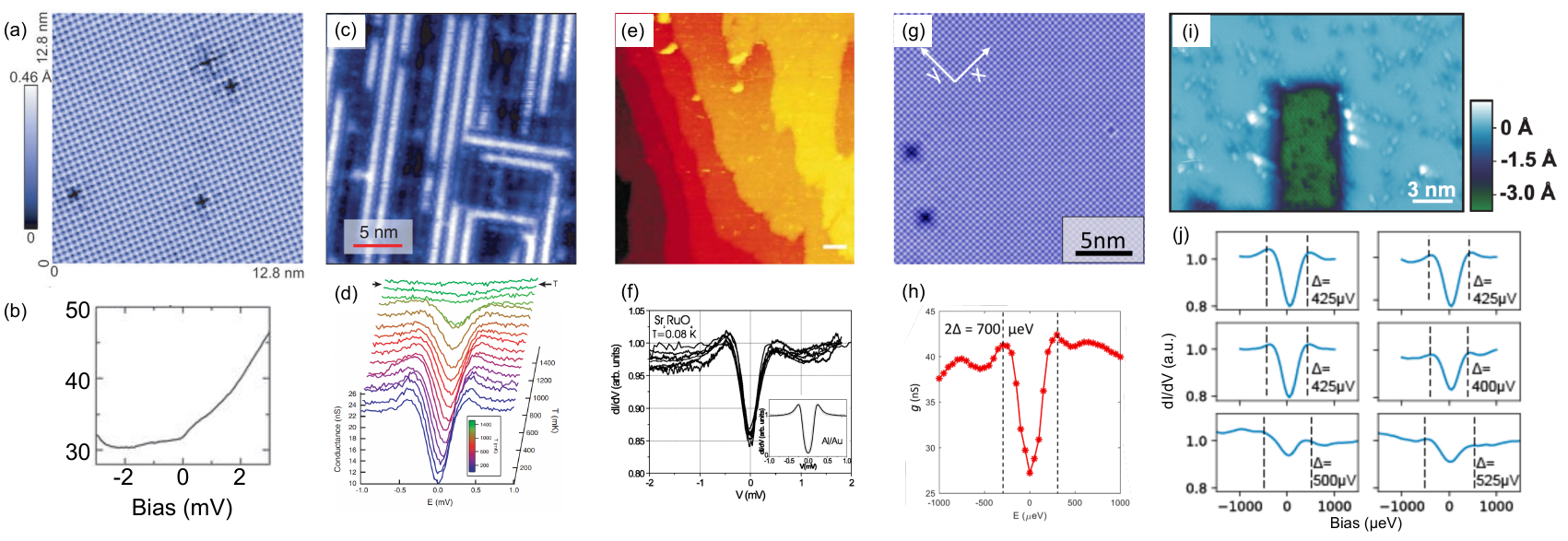}
\caption{\textbf{Types of surface cleaves of \ce{Sr2RuO4} and spectroscopy of the superconducting gap.} (a) Clean reconstructed surface showing (b) no superconudcting gap. Reproduced from \citet{Lupien2005}. (c) Disordered surface and (d)temperature dependence of superconducting gap measured at this surface. Reproduced from \citet{firmo_evidence_2013}. (e) Surface after air-cleaving a \ce{Sr2RuO4} single crystal and and (f) respective spectra showing a superconducting gap. Reproduced from \citet{upward_direct_2002}. (g) SrO terminated surface and (h) a low-energy dI/dV spectrum showing a gap around the Fermi level. Reproduced from \citet{sharma_momentum-resolved_2020}. (i, j) Topography and dI/dV spectra taken inside of a trench of the SrO terminated surface, showing a gap. Adapted from \citet{mueller2024superconducting}.}
    \label{fig:214-surf-sc-didv}
\end{figure*}

The phase diagram of the bulk system \ce{Ca_{2-x}Sr_{x}RuO4} has been studied in quite some detail and exhibits transitions to magnetically ordered and Mott insulating states.\cite{nakatsuji_quasi-two-dimensional_2000} The surface mirrors this behaviour, showing comparable structural distortions (Fig.~\ref{fig:plummerphasediagram}(a, b)) however with a stronger tendency to octahedral rotations in the surface layer -- even for the pure compound, which for the bulk is tetragonal, the octahedral rotation persists. Overall, though, the surface phase diagram, Fig.~\ref{fig:plummerphasediagram}(c), is not dissimilar to that of the bulk, Fig.~\ref{fig:plummerphasediagram}(d).
The substitution by Ba indeed results in negative chemical pressure\cite{li_floating_2015}, with an increasing unit cell, and is expected to result in reduced octahedral rotations in the surface layer. To date, the experimental evidence for this, and the resulting changes in the surface electronic structure, have not been reported. It has also been suggested that the octahedral rotation can be controlled by electric fields: dosing of alkali atoms on the surface of \ce{Sr2RuO4} results in a suppression of the scattering peaks associated with the surface reconstruction, suggesting that the reconstruction is lifted.\cite{kyung_electric-field-driven_2021}


\subsection{Implications for superconductivity}

\begin{figure}
    \centering
    \includegraphics[width=\singlecolumnwidth]{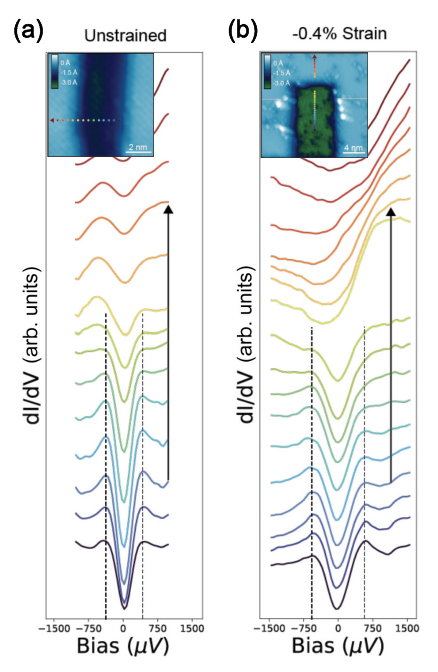}
    \caption{\textbf{Influence of uniaxial strain on superconducting gap.} Scanning tunneling spectroscopy of a gap-like feature attributed to superconductivity seen in faults of the surface layer (see insets in (a, b), where the density of states of the sub-surface layer is probed. (a) measurement without strain, (b) with uniaxial strain, showing a significant increase of the gap size from $425\mathrm{\mu eV}$ to $750\mathrm{\mu eV}$. (figure adapted from \citet{mueller2024superconducting}).}
    \label{fig:muellerstrain}
\end{figure}

One of the main motivations to study \ce{Sr2RuO4} using low temperature scanning tunneling microscopy and spectroscopy has been to resolve the question of the superconducting order parameter. Bogoliubov quasiparticle interference is a technique that can in principle resolve this, providing information not only on the momentum-space structure of $\Delta(\mathbf{k})$, but also its sign structure.\cite{hanaguri_coherence_2009,hirschfeld_robust_2015,chen_direct_2019,profe_magic_2024} We will here provide an overview of studies that specifically target the superconductivity at the surface of \ce{Sr2RuO4} and what insights could be gained from that. 
Bogoliubov QPI requires atomically clean surfaces to be able to detect the signal due to quasi-particle interference, yet the atomically clean surface of \ce{Sr2RuO4} reconstructs due to the octahedral rotations, suppressing superconductivity in the surface layer seemingly completely (Fig.~\ref{fig:214-surf-sc-didv}(a, b)). Several studies have consistently failed to detect any signature of a superconducting gap\cite{barker_stm_2003,Lupien2005,kambara_scanning_2006,marques_magneticfield_2021}. Notably, rough surfaces of \ce{Sr2RuO4}, which either exhibit other surface structures (compare Fig.~\ref{fig:214-surf-sc-didv}(c, d)) or are not atomically clean (Fig.~\ref{fig:214-surf-sc-didv}(e, f))), do exhibit signatures of superconducting gaps with the expected field and temperature dependence\cite{upward_direct_2002, suderow_nodeless_2009, firmo_evidence_2013}, however in those cases the surface morphology is unsuitable for a measurement of quasi-particle interference, thus not allowing for insight into the sign-structure of the order parameter. The only report of a gap-like structure close to the Fermi energy on a clean surface (Fig.~\ref{fig:214-surf-sc-didv}(g, h)) and from which a $d_{x^2-y^2}$ gap anisotropy was inferred from QPI, does not demonstrate its superconducting origin from temperature or field dependence\cite{sharma_momentum-resolved_2020}. More recently, the superconducting gap has been found in hole-like structures (Fig.~\ref{fig:214-surf-sc-didv}(i,j)),  while again a suppression of the gap was found on adjacent clean surface areas.\cite{mueller2024superconducting} The hole-like structure appear to enable tunneling into the subsurface layers where the superconductivity is not suppressed.\cite{valadkhani_why_2024} 

Only few publications have studied the impact of uniaxial strain on the electronic states in \ce{Sr2RuO4} using STM, and no systematic study on the evolution of the tunneling spectrum with uniaxial strain at the \ce{SrO} surface of \ce{Sr2RuO4} has been published to date. A study on \ce{Sr2RuO4} using a differential thermal contraction strain cell has reported a change in the energy gap consistent with what might be expected from the change in superconducting $T_c$ for a bulk sample subjected to uniaxial strain (Fig.~\ref{fig:muellerstrain}).\cite{mueller2024superconducting}

The absence of a superconducting gap from tunneling spectra obtained on the clean surface layer raises interesting questions about why the reconstruction seemingly completely suppresses the superconductivity and what this reveals about the superconducting pairing mechanism and symmetry. 

\begin{figure}
   \includegraphics[width=\singlecolumnwidth]{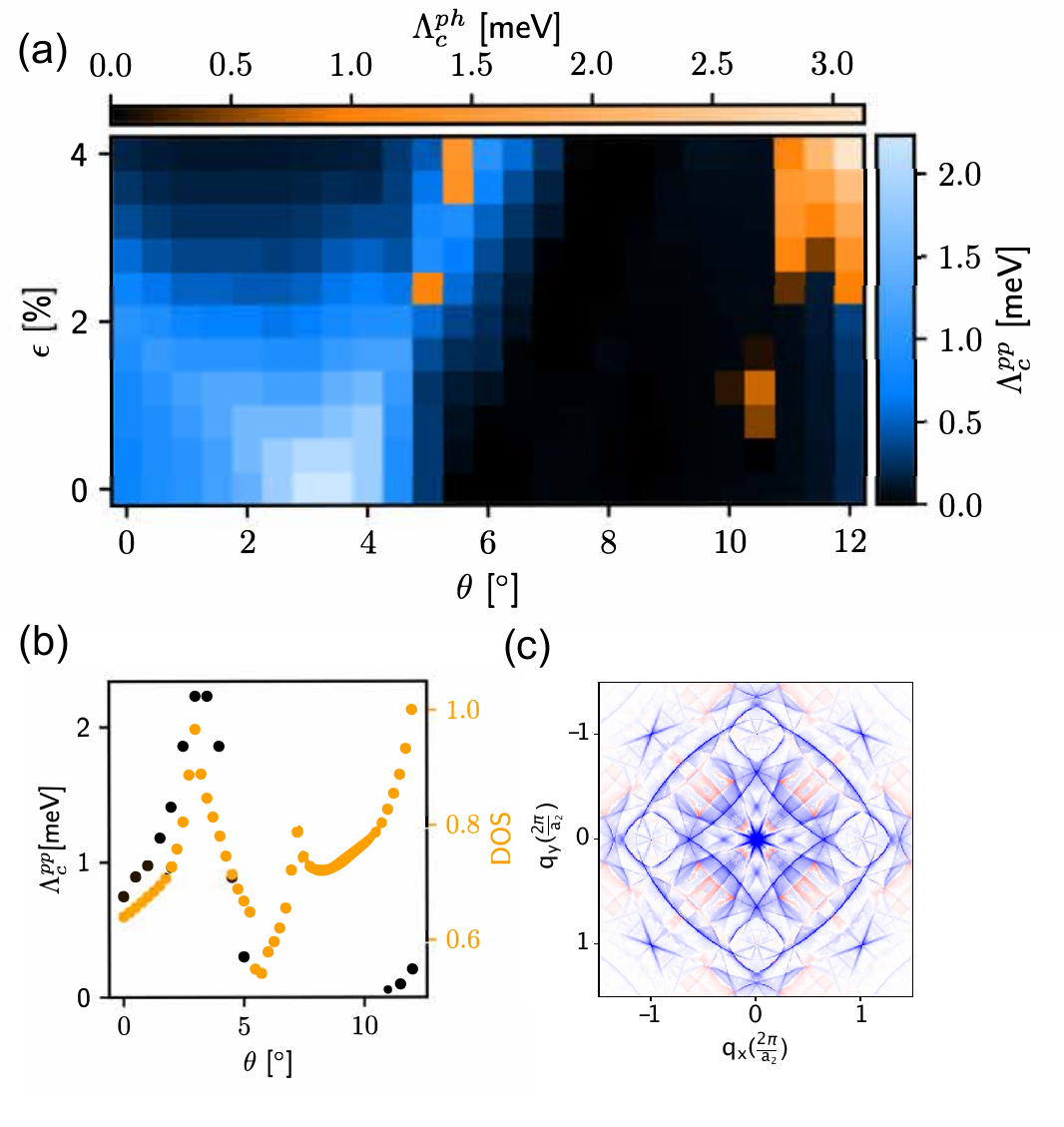}
    \caption{\textbf{Superconductivity in the surface layer from spin-fluctuation pairing.} (a) Phase diagram of \ce{Sr2RuO4} as a function of octahedral rotation $\theta$ and uniaxial strain $\epsilon$, showing how superconductivity is practically completely suppressed in the surface layer around $\theta\sim8^\circ$. (b) Comparison of density of states at the Fermi energy with the superconducting instability obtained from FRG. It can be seen that $T_c$ is not simply following the density of states, but remains suppressed even when the density of states has recovered again. (c) Calculated Bogoliubov QPI as it would be obtained from a phase-referenced Fourier transformation for the leading pairing instability obtained from FRG close to the magic angle, $\theta=3^\circ$ (figure adapted from \citet{profe_magic_2024}).}
    \label{superconductivityfrg}
\end{figure}

As described in previous sections, the surface reconstruction in \ce{Sr2RuO4} gives rise to changes in the surface electronic structure. The most notable changes are (1) the $d_{xy}$ Van Hove singularity moving from above the Fermi energy to below it, and (2) the formation of a SOC-induced hybridization gap at the Fermi energy, significantly reducing the density of states\cite{morales_hierarchy_2023,chandrasekaran_engineering_2024,valadkhani_why_2024}. The detailed knowledge of the low energy electronic structure on a millielectronvolt energy scale from QPI (compare sect. \ref{sro214socgap}) allows modelling of how the superconducting pairing changes in a spin-fluctuation scenario due to the surface reconstruction. The discussion here will focus on how the surface reconstruction modifies a possible spin-fluctuation mediated pairing, however note that there is a wide range of studies investigating spin-fluctuation pairing in the bulk,\cite{eremin_unconventional_2004} including by random phase approximation
(RPA)\cite{Scaffidi2014,romer_leading_2022} and functional renormalization group (FRG)\cite{profe_competition_2024}. We here concentrate on the case with octahedral rotations, as realized in the surface layer of \ce{Sr2RuO4}. Fig.~\ref{superconductivityfrg}(a) shows the phase diagram of the leading instability of the surface layer as a function of octahedral rotation and uniaxial strain obtained from FRG calculations for a Hubbard-Kanamori model. \cite{profe_magic_2024} Along the uniaxial strain axis, it confirms the behaviour known from experiments with an increased $T_c$ as one pair of $d_{xy}$ VHs's moves through the Fermi energy.\cite{hicks_strong_2014} As a function of octahedral rotation, it reveals a magic angle at which $T_c$ is maximized when both $d_{xy}$ VHs's cross the Fermi energy. Consistent with the large increase in density of states compared to the case of uniaxial strain, a larger increase in $T_c$ is seen. As the Fermi energy enters into the SOC gap with further increase of the octahedral rotation $\theta$, the superconducting transition temperature is completely suppressed (Fig.~\ref{superconductivityfrg}(b)). Interestingly, this is not purely a consequence of the reduction of the density of states, but also a consequence of the overall change in the electronic structure and its influence on the spin fluctuations. Even when the density of states recovers for larger octahedral rotation $\theta$, once the hybridization gap has moved through the Fermi energy, the superconducting $T_c$ remains completely suppressed. The order parameter obtained from the FRG calculations is of $d_{x^2-y^2}$ symmetry throughout the phase diagram, leaving clear signatures of sign changing scattering in the phase-referenced Fourier transform (Fig.~\ref{superconductivityfrg}(c)). If it was possible to completely suppress the octahedral rotations in the surface layer, QPI should enable determining the symmetry of the order parameter\cite{akbari_multiorbital_2013,bhattacharyya_superconducting_2023}.

We note that this does not exclude the possibility of a phonon-driven mechanism. If, in a phonon-mediated scenario, the dominant pairing interaction would be due to the phonon mode associated with octahedral rotations in the bulk of the material, this mode would be frozen out in the surface layer and could be expected to result in a significantly modified phonon density of states and potentially suppression of superconductivity. The rotation mode in the bulk has a relatively small excitation energy of only a few millielectronvolts\cite{braden_lattice_2007} and is strongly coupled to the $d_{xy}$ Van Hove singularity. One of the major challenges in evaluating this scenario is that there is currently no consistent theoretical description of electron-phonon coupling in strongly correlated electron materials. Therefore, experimental verification of the phase diagram in Fig.~\ref{superconductivityfrg}(a) along the axis of octahedral rotation would provide a robust test of the coupling mechanism.

\section{Interplay of magnetism and spin-orbit coupling in \NoCaseChange{\ce{Sr3Ru2O7}}}
\label{sect327}

While for \ce{Sr2RuO4} the principal interest in the material was deriving from its seemingly unconventional superconductivity, the related bilayer compound exhibits unexpected metamagnetic behaviour with signatures of quantum criticality (compare Fig.~\ref{327fieldani}(a)) \cite{grigera_magnetic_2001} and evidence for a field-induced nematic electron liquid\cite{borzi_formation_2007}. Both are connected to correlated electron behaviour and are highly disorder sensitive\cite{grigera_disorder-sensitive_2004}. While many attempts have been made at a microscopic description\cite{kee_signatures_2003,yamase_theory_2008,lee_theory_2009,raghu_microscopic_2009,puetter_microscopic_2010,behrmann_multiorbital_2012}, contrary to \ce{Sr2RuO4}, there is limited knowledge of the band structure in the vicinity of the Fermi energy, rendering a microscopic understanding of its quantum criticality and field-driven nematicity challenging. The low temperatures below $1\mathrm{K}$ at which the interesting emergent properties are observed in the bulk,  and the need to apply magnetic fields to reach the quantum critical point and the nematic phase have limited the spectroscopic studies in the relevant parameter regimes. The combination of ARPES and STM here promises a microscopic understanding of the electronic structure in the vicinity of the Fermi energy, with ARPES providing the basis for models of the electronic structure, and STM enabling spectroscopic studies of the nematic phase. It turns out that the surface behaves again significantly different than the bulk, even though here it does not undergo a reconstruction.

\subsection{Bulk properties}

\begin{figure}
    \includegraphics[width=\singlecolumnwidth]{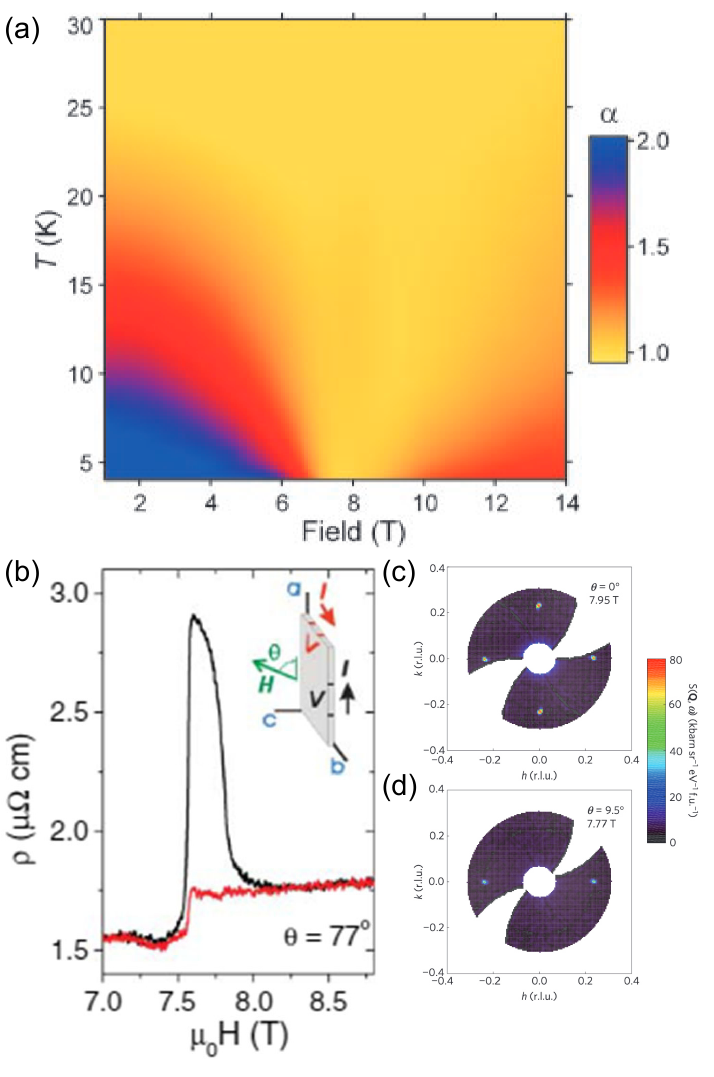}
    \caption{\textbf{Magnetoresistance of \ce{Sr3Ru2O7}.} (a) Coefficient $\alpha$ of the temperature dependence of the resistivity at low temperature in $\rho(T)=\rho_0+A\cdot T^\alpha$, showing evidence of quantum critical behaviour around $\mu_0 H\sim 8\mathrm{T}$. (b) Resistivity as a function of magnetic field for field $\mathbf{B}$ and at an angle of $13^\circ$ with respect to the $c$-axis tilted towards the $a$-axis. A clear difference in the current around $B=7.75\mathrm{T}$ can be seen ($T=50\mathrm{mK}$). (c, d) neutron diffraction for field at (c) $0^\circ$ and (d) $9^\circ$ with respect to the $c$-axis, showing a SDW phase which becomes unidirectional in a tilted field ($T=50\mathrm{mK}$).(Panel (a) taken from \citet{grigera_magnetic_2001}, (b) from \citet{borzi_formation_2007}, (c, d) from \citet{lester_field-tunable_2015})}
    \label{327fieldani}
\end{figure}

The crystal structure of \ce{Sr3Ru2O7} exhibits octahedral rotations of $\theta\approx 6.8^\circ$ already in the bulk of the material at room temperature. For lower temperatures, the rotation angle increases to $8^\circ$\cite{huang_oxygen_1998,hu_surface_2010} below about $80\mathrm{K}$. Different from \ce{Sr2RuO4}, the ruthenium atoms do not reside any more exactly in the center of the \ce{RuO6} octahedra, but are displaced slightly away from the \ce{RuO2} plane.\cite{huang_oxygen_1998} The unit cell is orthorhombic, with a tiny difference between the lattice constants in the $a$ and $b$ directions of about $0.5\text{\textperthousand}$\cite{kiyanagi_investigation_2004}. \ce{Sr3Ru2O7} still has a paramagnetic ground state in zero magnetic field like \ce{Sr2RuO4}, which however can be driven into a ferromagnetic state by pressure\cite{ikeda_ground_2000}. With both in-plane and out-of-plane field, it exhibits metamagnetic behaviour through a field-induced transition to a polarized phase with a moment of about $0.5\mu_\mathrm B$ per Ru atom.\cite{perry_metamagnetism_2001} For out-of-plane magnetic field, there is evidence that this transition is a quantum phase transition which is accompanied by a field-induced resistivity anisotropy possibly suggesting a nematic state (see Fig.~\ref{327fieldani}(b)),\cite{grigera_magnetic_2001} though the origin of this field-induced transition, and whether it is linked to quantum criticality, remains controversial\cite{gegenwart_metamagnetic_2006,efremov_multicritical_2019}. Improved sample quality revealed the presence of an additional metamagnetic transition at slightly higher fields.\cite{Bruin2013,Stingl2013, lester_field-tunable_2015} Subsequent characterization of the field-induced phases by neutron diffraction showed that they exhibit additional diffraction peaks at low temperatures whose intensity changes with the in-plane component of the field, suggesting that the nematic state is accompanied by a field-induced spin density wave phase or at least a magnetically ordered state (Fig.~\ref{327fieldani}(c, d)).\cite{lester_field-tunable_2015}  A field-induced spin density wave phase would offer an explanation for the resistivity anisotropy, but the continuous evolution of its angular dependence \cite{brodsky_strain_2017} would, e.g., require a coexistence of unidirectional domains.

The bulk band structure has been studied in detail using quantum oscillations,\cite{borzi_haasvan_2004,mercure_quantum_2010} so that the Fermi surface in the low field state can be well constrained, whereas the situation is less clear in the polarized phase. A key result from the quantum oscillation experiments is that the effective masses are somewhere between $5m_e$ and $10m_e$, almost independent of applied field, suggesting significant electron correlations. The almost constant effective mass seen in quantum oscillations remains a puzzle in comparison to specific heat, which shows a dramatic increase on approaching the transition to the metamagnetic phase from the low field side\cite{rost_thermodynamics_2011}. Possible reasons for this include that not all bands can be traced by quantum oscillations.\cite{mercure_quantum_2010} 

Theoretical models to describe the field-induced nematicity include a Pomeranchuk instability of the Fermi surface due to strong electronic correlations, resulting in a spontaneous reduction of the symmetry of the Fermi surface\cite{yamase_theory_2008} and an instability towards nematic order in mean-field treatments\cite{kee_signatures_2003,puetter_microscopic_2010,lee_theory_2009}. Also the impact of the interplay of magnetism and spin-orbit coupling on the band structure was proposed to explain the resistivity anisotropy.\cite{raghu_microscopic_2009} 
Full ab-initio calculations of the electronic structure show that the orthorhombicity of the crystal structure results in a small symmetry breaking of the electronic structure which is often neglected and shows a field-dependent reconstruction of the Fermi surface.\cite{behrmann_multiorbital_2012}

Dynamical mean field theory (DMFT) calculations show increased correlations compared to \ce{Sr2RuO4},\cite{deng_transport_2016,sarvestani_effective_2018} however interestingly without the significant differences in effective mass between the orbitals, rather the mass enhancement $m^\star/m_\mathrm{LDA}$ remains close to $6$ across the bands with $d_{xz/yz}$ character and $d_{xy}$ character.

\subsection{Surface crystal structure}
Different from \ce{Sr2RuO4}, \ce{Sr3Ru2O7}  exhibits octahedral rotations already in the bulk with a rotation angle close to the one found in the surface layer of \ce{Sr2RuO4}. Therefore, the bulk unit cell in \ce{Sr3Ru2O7} has the same size in the in-plane direction as that of the surface of \ce{Sr2RuO4}. An increase of the octahedral rotation angle in the surface layer of \ce{Sr3Ru2O7} would only result in a relaxation, i.e. maintaining the symmetry of the crystal structure, but not in a reconstruction. Studies by IV-LEED suggest a small additional rotation in the surface layer to $\theta\sim 12^\circ$, and possibly also a small tilt of the octahedra\cite{hu_surface_2010}. Structural relaxation of slab calculations in DFT reproduce the increased octahedral rotation angle (see table~\ref{tab:Octahedral rotations} in Section~\ref{sec:oct_rot})\cite{rivero_predicting_2017,mayr-schmolzer_adsorption_2019}. The tilt angle is however at the limit of the resolution of the LEED experiment and was not found in some of the DFT studies\cite{stoger_high_2014,mayr-schmolzer_adsorption_2019}. 
\begin{figure}
    \includegraphics[width=\singlecolumnwidth]{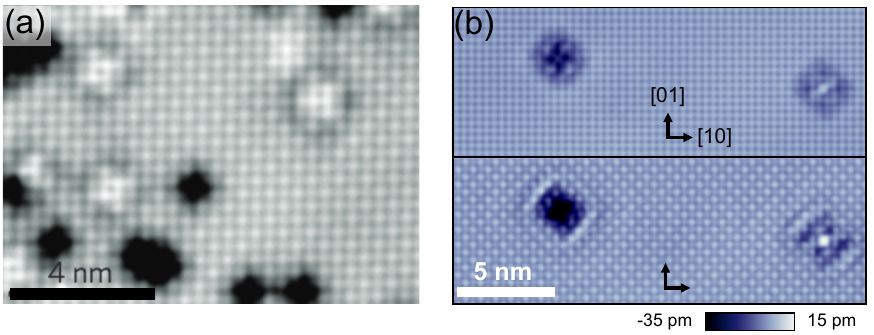}
\caption{\textbf{Topography of \ce{Sr3Ru2O7}}. (a) Topography of \ce{Sr3Ru2O7} with Ti defects substituted on the Ru site, showing a checkerboard pattern on top of the Sr lattice ($T=4.2\mathrm{K}$). (b) Topographies of the SrO-terminated surface of \ce{Sr3Ru2O7} at $V=+45$~mV (top) and at $V=-5$~mV ($T=80\mathrm{mK}$) (bottom). While the top topography shows the Sr square lattice, the bottom shows a strong checkerboard pattern on top of it. The defects show clear anisotropic scattering patterns along the $[-11]$ direction. (a) adapted from \citet{lee_heavy_2009}, (b) adapted from \citet{marques_atomic-scale_2022}.}
    \label{topo_327}
\end{figure}

Topographic STM images show large scale atomically clean surfaces for both Ti-doped and pristine samples, with a bias dependent checkerboard pattern (Fig.~\ref{topo_327}(a,b))\cite{hanaguri_development_2006,iwaya_local_2007,lee_heavy_2009,marques_atomic-scale_2022}. Defects show strong QPI patterns already in topographic images, with a bias-dependent symmetry breaking pattern (Fig.~\ref{topo_327}(b)).
The STM images show no evidence for octahedral tilts\cite{lee_heavy_2009,marques_atomic-scale_2022,naritsuka_compass-like_2023}, where it should have been visible as a static symmetry breaking, as observed in the case of \ce{Ca3Ru2O7}~\cite{halwidl2017ordered,halliday_correlated_2026}.

\subsection{Surface electronic structure}

\begin{figure}   
    \includegraphics[width=\singlecolumnwidth]{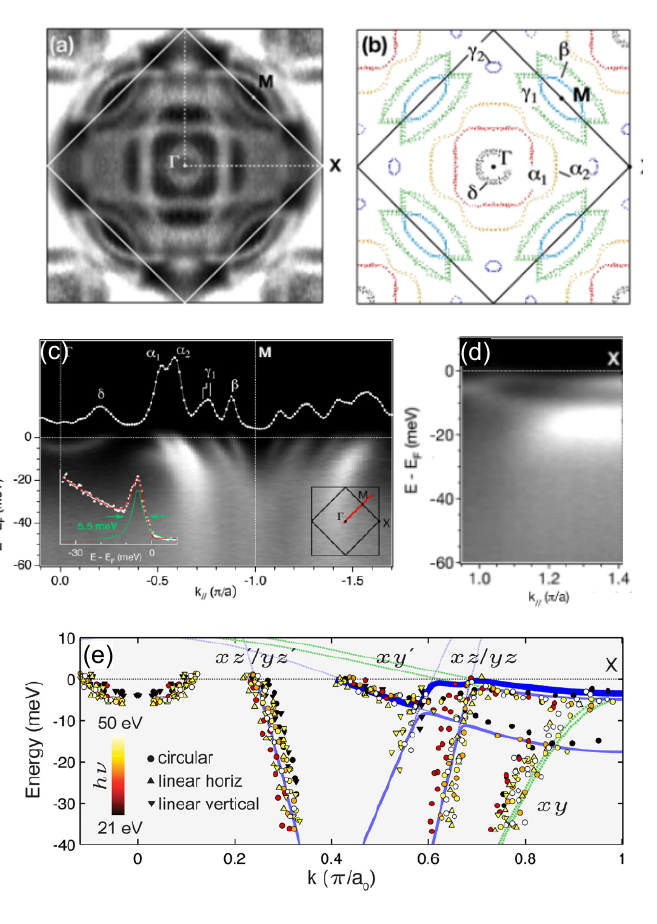}
    \caption{\textbf{ARPES of \ce{Sr3Ru2O7}.} (a, b) Fermi surface obtained from ARPES. (c, d) show the dispersion along the $\Gamma-M$ and $\Gamma-X$ directions, respectively. In the $\Gamma-X$ direction, a VHs can be see in the vicinity of the Fermi energy at the $X$ point. The electronic structure as seen by ARPES has commonly been interpreted in terms of nonmagnetic DFT calculations, with a pair of $d_{xy}$ VHs's very close to the Fermi energy, see panel (e). (a-d adapted from \citet{tamai_fermi_2008}, e from \citet{allan_formation_2013}.)}
    \label{327arpes}
\end{figure}

Because the in-plane size of the unit cell is the same as for the surface layer of \ce{Sr2RuO4} due to the presence of the octahedral rotations, also here, the band structure is similarly affected by backfolding (compare Fig.~\ref{fig:Sr2RuO4_tightBinding}). In addition, here the presence of two $\ce{RuO2}$ planes results in two copies of the $t_{2g}$ manifold separated due to a bilayer splitting. 
This basic motif of the electronic structure is seen by ARPES\cite{tamai_fermi_2008,allan_formation_2013}, revealing in the vicinity of the Fermi energy a set of two VHs right below the Fermi energy. The Fermi surface is comparable to what is found in non-magnetic DFT calculations (compare Fig~\ref{327arpes}).\cite{tamai_fermi_2008} The VHs's at the X point have been related to the $d_{xy}$ VHs, which, once octahedral rotations are accounted for, ends up at similar energies as in the surface layer of \ce{Sr2RuO4} (compare sect.~\ref{sro214socgap}, Fig.~\ref{arpes214}). Due to the bilayer nature of the crystal structure, a pair of these VHss is expected and is consistent with the ARPES dispersions, see Fig.~\ref{327arpes}(e). In addition, in \ce{Sr3Ru2O7}, an electron-like band is seen at the $\Gamma$ point, which is expected from calculations also in the surface layer of \ce{Sr2RuO4} (compare figs.~\ref{fig:Sr2RuO4rotations} and \ref{qoarpes}), but is not seen there. The bands seen in ARPES quickly broaden out with increasing binding energy, Fig.~\ref{327arpes}(c), which is additional evidence for either strong correlation effects or coupling to a bosonic mode.
Comparison of the band structure extracted from the ARPES measurements with DFT calculations suggest mass enhancements compared to DFT calculations that are about a factor of $6$ for the $xz/yz$-and $xy$-bands, however significantly larger for the $xy^\prime$ band that is backfolded in the two-atom unit cell (compare Fig.~\ref{327arpes}(e)), where the enhancement has been estimated to be about $20- 30$\cite{allan_formation_2013}.

\begin{figure}
    \includegraphics[width=\singlecolumnwidth]{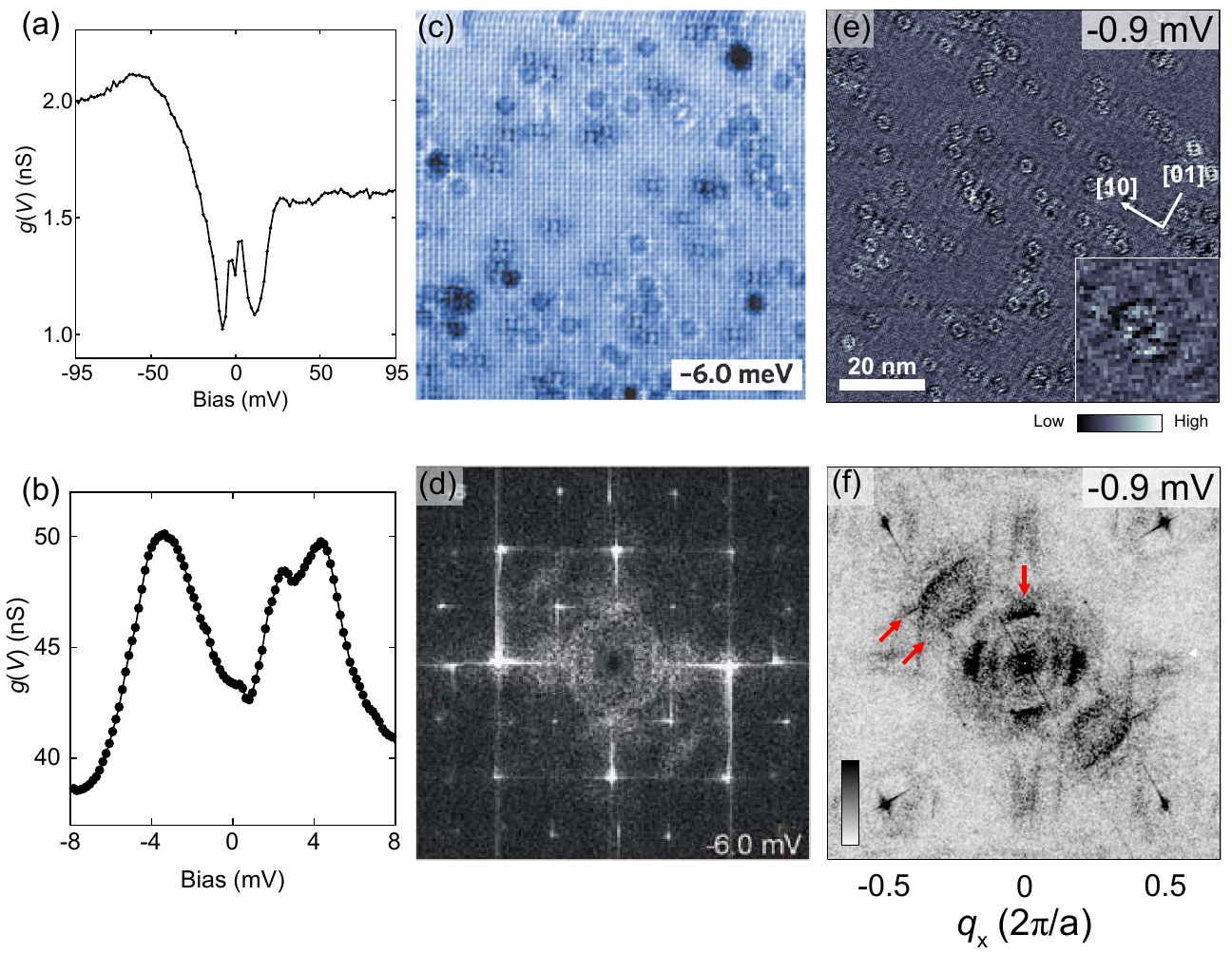}
\caption{\textbf{Tunneling spectroscopy and quasiparticle interference of \ce{Sr3Ru2O7}}. (a) Characteristic tunneling spectrum $g(V)$ of \ce{Sr3Ru2O7} ($T=80\mathrm{mK}$). The inset shows a zoom-in in the vicinity of $E_{\mathrm{F}}$, revealing finer structure. (b) Spectroscopic map at $V=-6\mathrm{mV}$ showing quasiparticle interference, (c) corresponding Fourier transformation showing QPI, including signals breaking the $C_4$ symmetry. (d) Real-space image at $-0.9$~mV extracted from a spectroscopic map of the low energy QPI in \ce{Sr3Ru2O7}. The inset shows the average image of one type of defect with clear dispersive $C_4$-symmetry breaking features. (e) Fourier transform of (d), after unfolding and correcting for drift. The peaks at $(\pm 0.5,\pm 0.5)$ are due to the octahedral rotations and correspond to the Bragg peaks of the orthorhombic unit cell. The values of $q$ are shown in units of $2\pi/a$, where $a=3.89$~\AA~is the lattice constant of the tetragonal unit cell. (a, d, e) adapted from \citet{marques_atomic-scale_2022}, (b, c) adapted from \citet{lee_heavy_2009}.}
    \label{t_depend_327}
\end{figure}

Tunnelling spectra (Fig.~\ref{t_depend_327}(a)) acquired at low temperature reveal a characteristic structure around the Fermi energy with two peaks at about $\pm4\mathrm{mV}$\cite{iwaya_local_2007,marques_atomic-scale_2022}, suggesting two VHs singularities, and two shoulders at about $\pm25\mathrm{mV}$ that are symmetric with respect to zero bias and at which the differential conductance increases by about $\sim 50\%$ with increasing voltage $|V|$.\cite{marques_atomic-scale_2022} The spectra show relatively little temperature dependence up to 9~K with only the peak at $-4\mathrm{meV}$ showing a significantly stronger suppression than would be expected just from broadening\cite{de_almeida_marques_imaging_2022}.
Spectroscopic maps exhibit significant symmetry breaking (Fig.~\ref{t_depend_327}(b-e)), suggesting that the electronic structure itself has a strong in-plane anisotropy. This is a-priori not expected from the Fermi surface obtained from DFT calculations.

\begin{figure*}
    \includegraphics[width=\doublecolumnwidth]{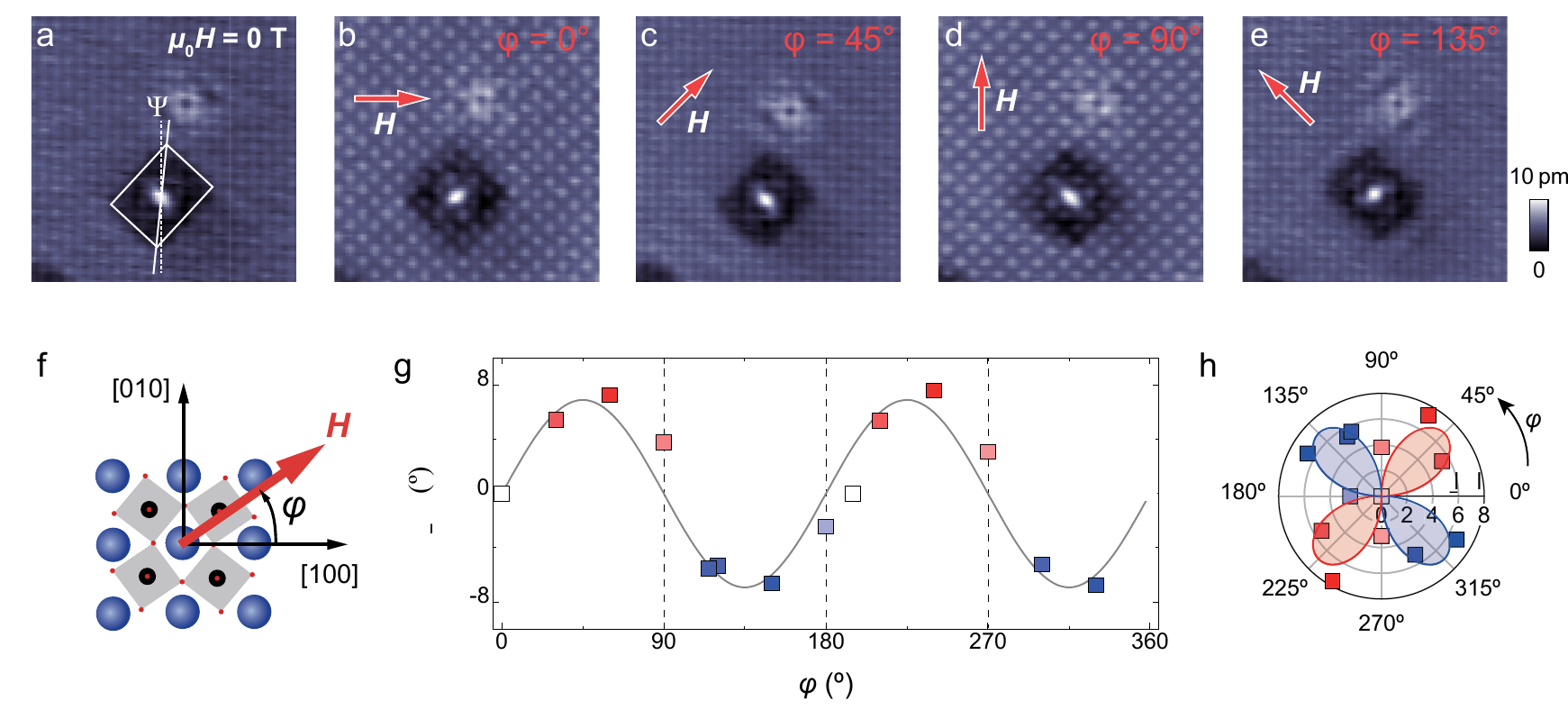}
    \caption{\textbf{Magnetic-field controlled nematicity.} (a) topographic STM image of a defect in the surface layer of \ce{Sr3Ru2O7}, (b-e) topographic images with a magnetic field of 5T applied in different directions; (f) geometry of the crystal structure and applied field. (g, h) anisotropy of the defect shape as a function of field direction.  Taken from \citet{naritsuka_compass-like_2023}}
    \label{327topofield-dependence}
\end{figure*}

To evaluate the electronic structure in the vicinity of the Fermi energy from quasi-particle interference requires spectroscopic maps with sub-millielectronvolt resolution at low biases. Early work on Ti-doped samples has studied the quasi-particle interference at bias voltages below $-6\mathrm{mV}$ and identified that the dominant scattering vector originate from the $\alpha_1$ and $\alpha_2$ bands of $d_{xz, yz}$ character.\cite{lee_heavy_2009} In later work on pristine samples, this was extended to higher resolution maps and lower temperatures obtained in the immediate vicinity of zero bias\cite{marques_atomic-scale_2022}.
In spectroscopic maps, strong quasi-particle interference is observed around defects (Fig.~\ref{t_depend_327}(b, d)), with rather dramatic changes of the QPI patterns in real space when changing the energy by just a few millielectronvolts, suggesting highly dispersive states and requiring sub-K temperatures to trace the dispersions. The Fourier transformations reveal rich QPI patterns with several sharp features (Fig.~\ref{t_depend_327}(e)), most notably, at several energies a strong symmetry breaking along the high symmetry axis of the orthorhombic unit cell is seen\cite{marques_atomic-scale_2022}. The symmetry-breaking QPI patterns become particularly pronounced at negative bias voltage. Usually such strong symmetry breaking is associated with electronically driven nematicity of the states, as observed, for example, in the iron-based superconductors\cite{chuang_nematic_2010}.
The QPI patterns further show evidence for multiple VHs's as expected from the tunneling spectra -- through the scattering patterns near $q=0$ with a hole-like dispersion with a maximum near $2\mathrm{mV}$ and an electron-like dispersion near the $(\pi,\pi)$ peaks with an onset at $-1.5\mathrm{meV}$. Indeed, consistent with the interpretation of the ARPES data that has been put forward\cite{tamai_fermi_2008,allan_formation_2013}, also the QPI dispersions can largely be accounted for by the non-magnetic electronic structure\cite{marques_atomic-scale_2022}, with the exception of the strong symmetry breaking for which there is no basis in the crystal structure or the non-magnetic electronic structure.

\subsection{Emergent surface magnetism}
\subsubsection{In-plane field dependence}

The origin of the strong symmetry-breaking QPI is revealed by its in-plane magnetic field dependence. \cite{naritsuka_compass-like_2023} Fig.~\ref{327topofield-dependence}(a) shows a topographic STM image of a defect which exhibits symmetry-breaking contrast of the charge density due to an anisotropy of the electronic structure. Fig.~\ref{327topofield-dependence}(b-e) show topographic images taken with a field of $5\mathrm{T}$ applied in different in-plane directions. When rotating the applied field, the apparent shape of the pattern follows the direction of the applied field faithfully. While shown here for a field of $5\mathrm{T}$, the charge density follows the field already for magnetic fields as low as $1\mathrm{T}$. This is reminiscent of the component of the in-plane field required to observe the nematicity found in transport experiments in the polarized state of the bulk\cite{borzi_formation_2007}. 
Detailed analysis of the shape of the defect as a function of field direction shows a continuous evolution (Fig.~\ref{327topofield-dependence}(f-h)), excluding a sudden change of an ordered phase with rotating field. 
In addition, the intensity of the checkerboard order observed at low bias voltages changes with the direction of the magnetic field, being strongest when the field is along the Ru-Ru direction, and vanishing for when the field is $45^{\circ}$ rotated.
The field dependence demonstrates that the strong symmetry breaking of the QPI together with the checkerboard order is indeed not simply due to an anisotropy of the normal state electronic structure originating from structural distortions or a purely electronic nematicity per se, but closely linked to the magnetic properties of the surface layer.

These findings suggest that the surface exhibits surface magnetism with an easy magnetization axis along the direction of the QPI patterns.

\subsubsection{Out-of-plane field dependence}

\begin{figure}
    \includegraphics[width=\singlecolumnwidth]{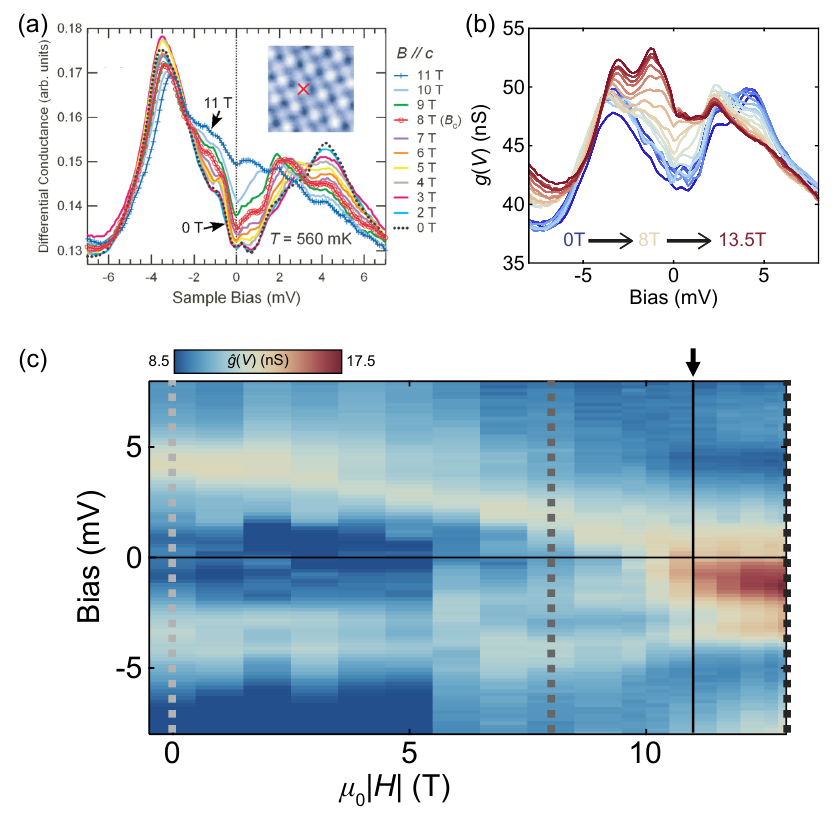}
    \caption{ \textbf{Magnetic field dependence of bias spectrum in \ce{Sr3Ru2O7}.} \textbf{a}, Tunneling spectra $g(V,H)$ as a function of field $\mu_0 H=0\ldots 11\mathrm{T}$. A clear spectral weight shift from positive to negative bias voltages is observed ($T=560\mathrm{mK}$, taken from \citet{iwaya_local_2007}). \textbf{b}, Tunneling spectra $g(V,H)$ as a function of field $\mu_0 H=0\ldots 13.4\mathrm{T}$. A clear spectral weight shift from positive to negative bias voltages is observed ($T=80\mathrm{mK}$). \textbf{c}, Colormap plot of the differential conductance $\hat{g}(V,H)$ after subtracting the field average of the spectra, $\hat{g}(V,H)=g(V,H)-\langle g(V,H)\rangle_H$, as a function of bias $V$ and magnetic field $\mu_0 H$. The arrow indicates the field $\mu_0H_c=11\mathrm{T}$ at which a peak in $g(V,H)$ crosses the Fermi level. (panels b, c taken from \citet{marques_atomic-scale_2022}) }
    \label{b_field_didv_327}
\end{figure}

To investigate how the electronic structure changes across the quantum phase transition at $8.1\mathrm{T}$, one can follow the out-of-plane magnetic field-dependence of the differential conductance spectra, however, while there are changes in the appearance of the spectra with field (compare Fig.~\ref{b_field_didv_327}), they are continuous and do not show any abrupt change at the critical field of the bulk, a behavior that has been confirmed by multiple groups \cite{iwaya_local_2007,marques_atomic-scale_2022}. The transition to the polarized phase in the bulk can be detected in STM-based magnetostriction measurements at the expected critical field (see Fig.~\ref{327magnetostriction})\cite{marques_atomic-scale_2022}, confirming that the sample itself does indeed show the expected behaviour and that the surface exhibits a distinct phase diagram from the bulk.

In magnetic fields applied out of the surface plane, the field dependence is relatively weak for fields up to $5\mathrm{T}$. 
However, measurements at  higher magnetic fields and lower temperatures reveal more dramatic changes for fields close to $10\mathrm{T}$\cite{iwaya_local_2007,marques_atomic-scale_2022}, suggesting that a significant change in the magnetism and electronic structure occurs (see Fig.~\ref{b_field_didv_327}). No particular feature occurs for fields close to the quantum critical point in the bulk, however at fields above $10\mathrm{T}$, one of the peaks in the spectrum crosses the Fermi energy and the surface undergoes a Lifshitz transition. The field dependence of the main peak in the spectra crossing from positive to negative bias suggests a $g$-factor of 15 \cite{marques_atomic-scale_2022}. 

\begin{figure}
    \includegraphics[width=\singlecolumnwidth]{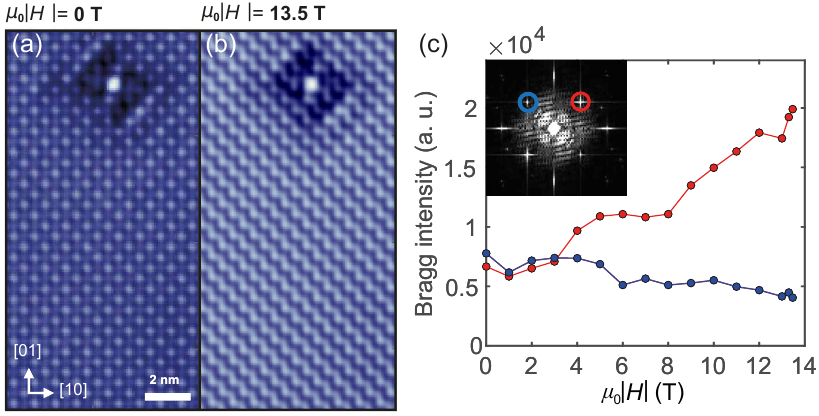}
    \caption{\textbf{Field-dependent stripe order in \ce{Sr3Ru2O7}}. (a, b) Topographic STM images recorded at zero field (a) and a field of $13.5\mathrm{T}$, showing the appearance of a strong stripe-like order. (c) Intensity of the Fourier peaks associated with the stripe-like order (red points) and the symmetry-equivalent peak at $90^\circ$ (blue points) as a function of applied field. The red points show a practically continuous increase in the intensity of the stripe-like order with applied field. Figure adapted from \citet{marques_atomic-scale_2022}.}
    \label{stripeorder}
\end{figure}

The out-of-plane field dependence is accompanied by a field-induced stripe modulation (Fig.~\ref{stripeorder}). In real space, it is apparent as a modulation of the charge density on top of the atomic resolution (Fig.~\ref{stripeorder}(a, b)). In the Fourier transformation, it is noticeable through a difference in the intensity of the peaks related to the two-atom unit cell, i.e. at $(\pi,\pi)$ (inset of Fig.~\ref{stripeorder}(c)). The stripe modulation does not break any additional symmetries beyond the symmetry-breaking quasiparticle interference found in zero magnetic field. The difference in the intensities of the peaks associated with the two-atom unit cell shows a significant field dependence, starting at zero field with no noticeable intensity difference that then continuous increases with increasing field once it becomes noticeable.

\subsection{Magnetism-controlled electronic structure}

\begin{figure}
    \includegraphics[width=\singlecolumnwidth]{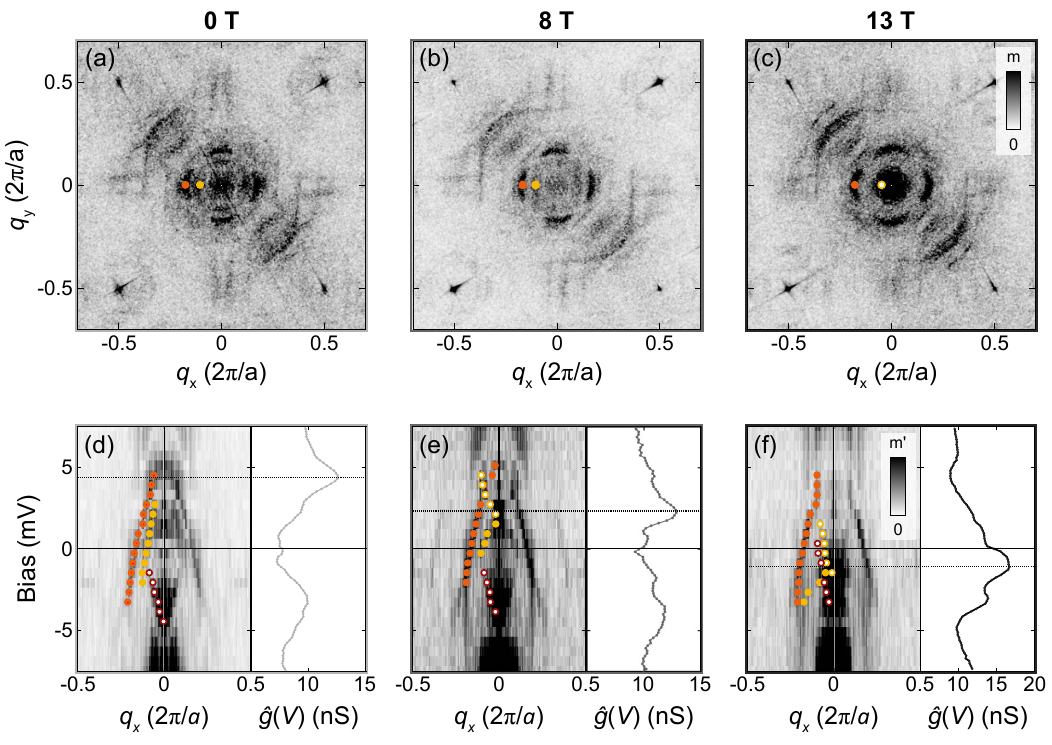}
    \caption{ \textbf{Out-of-plane field-dependence of the quasiparticle interference of \ce{Sr3Ru2O7}}. (a) Fourier transform of a QPI map taken at $-0.3\mathrm{mV}$ showing symmetry-breaking quasi-particle interference at $0\mathrm{T}$. (b, c) Fourier transform of QPI maps at the same energy as (a), but in out-of-plane magnetic fields of $8\mathrm{T}$ (b) and $13\mathrm{T}$ (c). (d-f) Energy line cuts through the Fourier transform of the QPI maps at increasing field $0\mathrm{T}$, $8\mathrm{T}$ and $13\mathrm{T}$, respectively. The VHs indicated by the yellow circles is observed to move across the Fermi level between $8\mathrm{T}$ and $13\mathrm{T}$. Reproduced from \citet{marques_atomic-scale_2022}}
    \label{qpimagfield}
\end{figure}


The surface Lifshitz transition seen in the field-dependence of tunneling spectra can be traced in QPI measurements recorded in field (Fig.~\ref{qpimagfield}). We show here QPI data for zero magnetic field, for a field around the quantum critical point of the bulk and at $13\mathrm{T}$, after the surface has undergone the Lifshitz transition. Clear and characteristic changes in the QPI patterns can be observed: a VHs is seen moving across the Fermi energy towards the occupied states with increasing magnetic field. The movement of these features directly traces the movement of the peaks in the tunneling spectra (Fig.~\ref{b_field_didv_327}) and provides direct evidence for the surface Lifshitz transition. In addition, none of the QPI dispersions seems to be splitting under magnetic field, as expected from a paramagnetic state, thus suggesting that the surface is already in a magnetic state.

\begin{figure}
\includegraphics[width=\singlecolumnwidth]{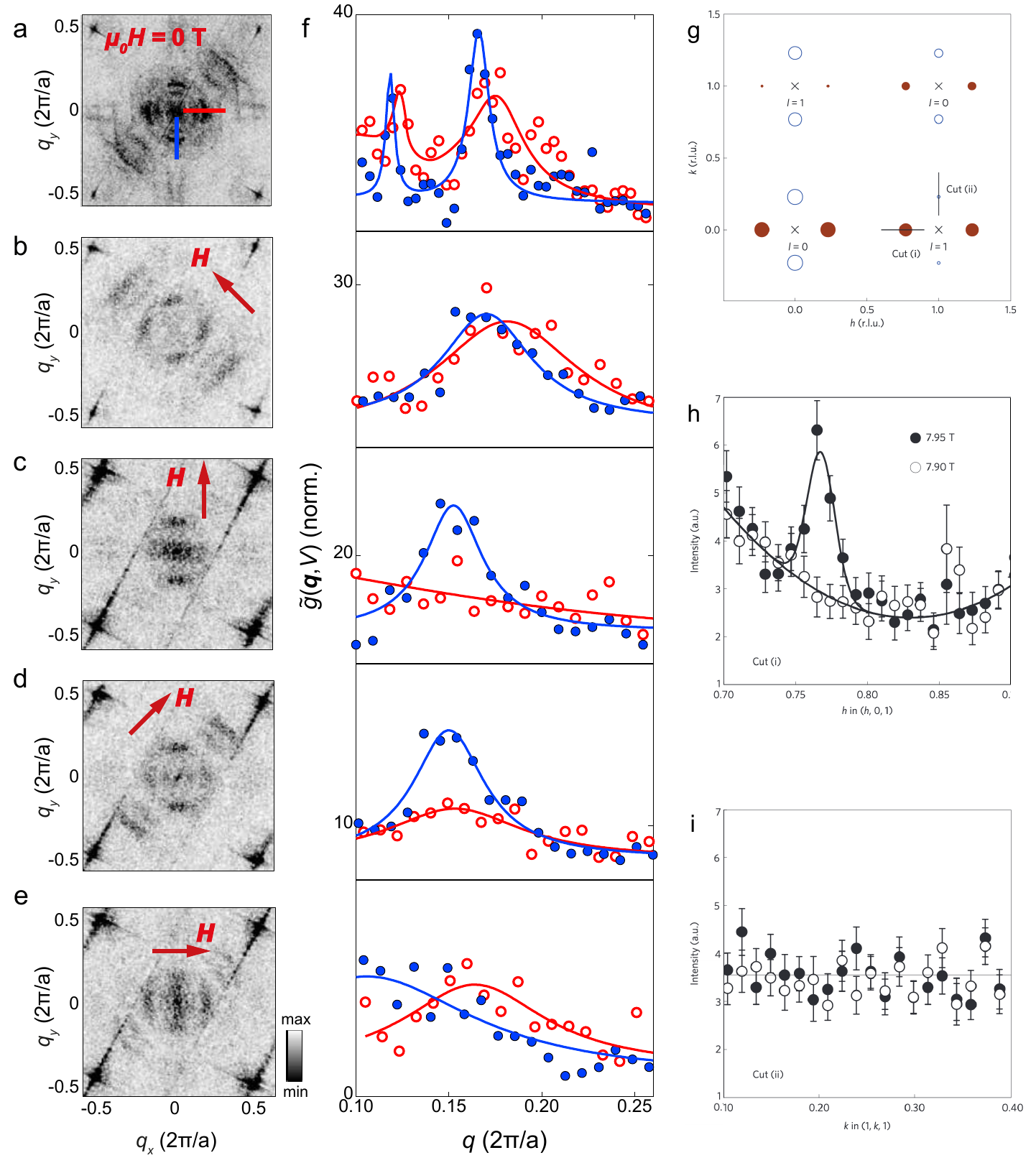}
\caption{\textbf{Field-angle-dependence of QPI in \ce{Sr3Ru2O7}.} (a-e) show constant energy cuts of the QPI. (a) in zero magnetic field, and in (b-d) for in-plane magnetic field as indicated by the red arrow. (f) shows cut along the horizontal and vertical direction (see panel a). The cuts exhibit a maximum at $q\sim0.16$, somewhat smaller but not dissimilar to the feature seen in neutron scattering. (g) Main diffraction peaks due to the spin-density wave seen in neutron scattering, (h, i) Cuts through the $(h,k)$-plane along the paths shown in (g), (h) shows the SDW peak close to $q\sim0.22$ from the structural peak (at $q\sim 1$) when a field of $7.95\mathrm{T}$ is applied, tilted in the $h$-direction (g), whereas no signal is see in the orthogonal direction. (Panels a-f reproduced from \citet{naritsuka_compass-like_2023} and g-i reproduced from \citet{lester_field-tunable_2015}).}
\label{QPI327angle}
\end{figure}

For a magnetic field applied in-plane, the Fourier transform of QPI maps not only show that the anisotropic scattering patterns follow the direction of the field, they also reveal that scattering vectors that were symmetric in out-of plane field, become anisotropic with magnetic fields applied along the Ru-Ru bond. In Fig.~\ref{QPI327angle} we show a direct comparison between the STM/QPI data (panels a-f) and neutron scattering\cite{lester_field-tunable_2015} (panels g-i). The $q$ vector at which symmetry breaking quasiparticle interference is seen is not dissimilar, but not the same either. A notable difference is also that, consistent with the bulk reaching the polarised state only at a magnetic field of about $8\mathrm T$, in the neutron scattering data the spin density wave is not visible for smaller fields, whereas in STM the $\mathbf{q}$-vectors due to the symmetry-breaking QPI are visible already in zero magnetic field. A possible interpretation that links the two techniques is that QPI detects the nesting which then drives the spin-density wave order detected in neutron scattering.

The magnetic field dependent measurements discussed above point towards the surface being already magnetic in zero magnetic field, different from the bulk, and in particular that it is already ferromagnetic. The interpretation of the surface being magnetic is based on the low field required to change the characteristic QPI patterns, suggesting a strong coupling between the electronic structure and the magnetism, but also from the out-of-plane field-dependent spectroscopy, which shows spectroscopic features that shift in field but do not split, pointing to them being already polarized. This is surprising, given how well both ARPES and QPI match with the non-magnetic electronic structure.\cite{Tamai2008a,allan_formation_2013,marques_atomic-scale_2022} A possible explanation is that the self-similarity of the electronic structure allows such seemingly good agreement to persist also in the presence of ferromagnetism and a significant exchange interaction.

\begin{figure}
    \includegraphics[width=\singlecolumnwidth]{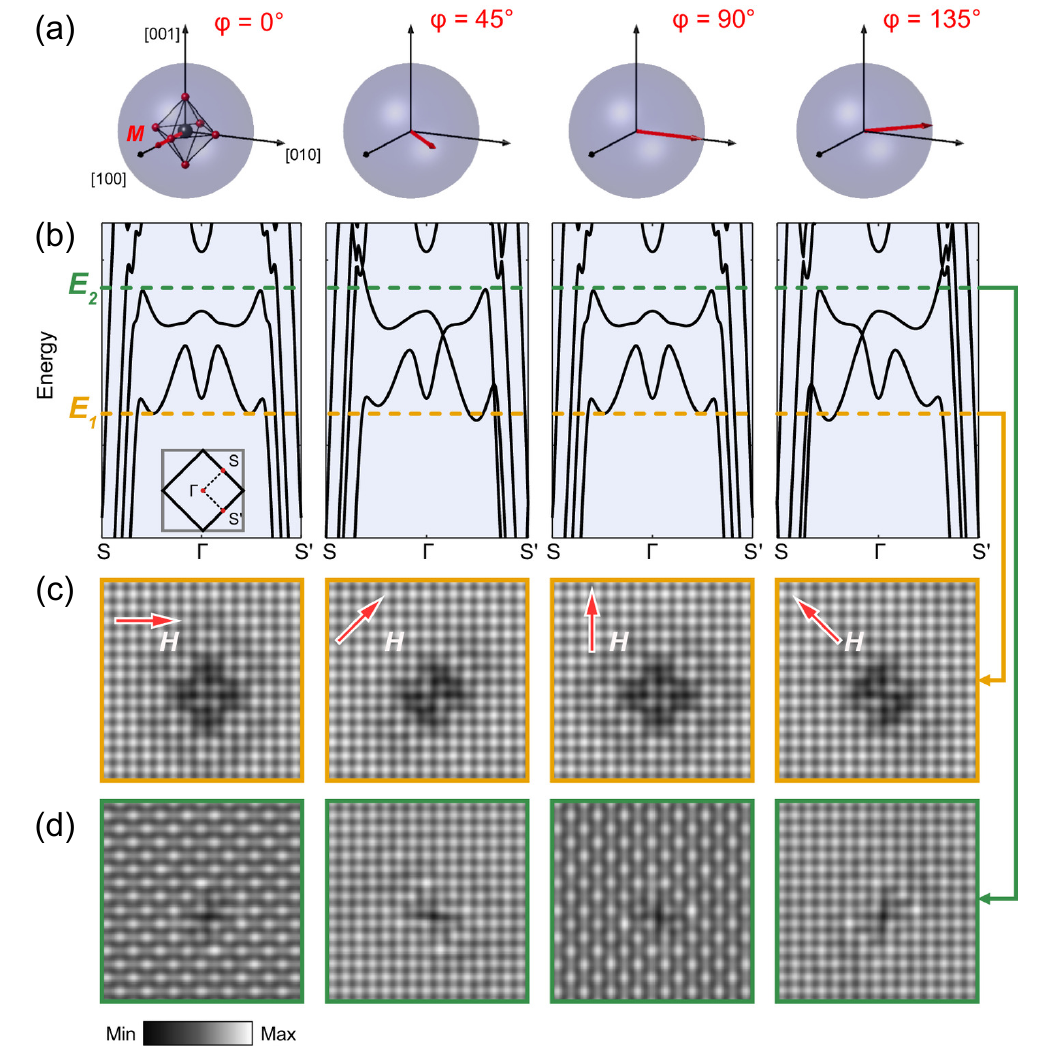}
     \caption{\textbf{Nematicity and checkerboard charge order for a minimal model with ferromagnetism and spin-orbit coupling.} (a) Direction of the magnetization introduced in the model, assumed to be in the direction of the applied magnetic field. (b) Band structure of the minimal model for each magnetization direction in (a), showing that the band structure changes quite dramatically to whether the magnetization is aligned along $[100]$ direction, or $45^{\circ}$ direction, due to spin-orbit coupling. (c,d) Real space cLDOS calculations at the energies indicated in yellow and green in (b), respectively. While at energy $E_1$ the QPI patterns show symmetry breaking QPI patterns, at energy $E_2$, the changes in the intensity and phase of the checkerboard are most noticeable. Reproduced from \citet{naritsuka_compass-like_2023}.}
    \label{327model}
\end{figure}

These observations beg the question how such behaviour of the electronic structure can be understood. Indeed, models of the electronic structure of \ce{Sr3Ru2O7} that are ferromagnetic and incorporate spin-orbit coupling exhibit key features of the phenomenology shown here.\cite{raghu_microscopic_2009} In this scenario, through the spin-orbit coupling, the magnetization distorts the electronic structure, so that for an in-plane magnetization the electronic structure breaks the crystal symmetry. In Fig.~\ref{327model}\cite{naritsuka_compass-like_2023}, we show model calculations for such a model to rationalize the behaviour. The model contains only the two key ingredients, magnetism and spin-orbit coupling, based on a single layer of \ce{Sr2RuO4}. The Hamiltonian has the form
\begin{equation}
H=H_0+I\mathbf{M}\cdot\mathbf{S}+\lambda\mathbf{L}\cdot\mathbf{S},
\label{msochamiltonian}
\end{equation}
i.e. starting from a non-magnetic model $H_0$ of the band structure, including an exchange splitting $I$ for a magnetization in direction $\mathbf{M}$ and spin-orbit coupling $\lambda$. While the minimal model reproduces qualitatively key features, it does not allow for a quantitative comparison between theory and experiment.

We note that the model to explain the symmetry-breaking QPI per se does not require a spin-density wave\cite{lester_field-tunable_2015}, but only the coupling of the magnetization to the electronic structure through spin-orbit coupling, which can introduce significant in-plane anisotropy of the electronic structure.

The STM experiments suggest that the surface layer is already in a polarized state, which in the bulk is only reached for magnetic fields above $8\mathrm T$. The surface magnetism exhibits properties that are remarkably similar to those of the nematic phase of the bulk material, with a similar in-plane field component required to control the symmetry breaking. 

A useful future benchmark for this interpretation would be how well ARPES and QPI measurements\cite{tamai_fermi_2008,allan_formation_2013,marques_atomic-scale_2022} can be related to a ferromagnetic band structure in the surface layer and whether a similarly good agreement as with the non-magnetic model can be achieved.

\section{Metamagnetism of \NoCaseChange{\ce{Sr4Ru3O10}}}
\label{sect4310}
While for both \ce{Sr2RuO4} and \ce{Sr3Ru2O7}, the possibility of surface magnetism has been discussed in the literature for systems which in the bulk are non-magnetic, \ce{Sr4Ru3O10} exhibits ferromagnetic order already in the bulk, like \ce{SrRuO3}. Moreover, it exhibits a metamagnetic transition at which the ordered moment changes.\cite{zhou_electronic_2005,fobes_phase_2007} Therefore, it is an important benchmark system to understand the electronic structure for a ferromagnetic Ruddlesden-Popper ruthenate, while a detailed characterization of the rather complex band structure provides a useful comparison with the band structures of the $n=1$ and $2$ counterparts. 

\subsection{Bulk properties}

\begin{figure}
    \includegraphics[width=\singlecolumnwidth]{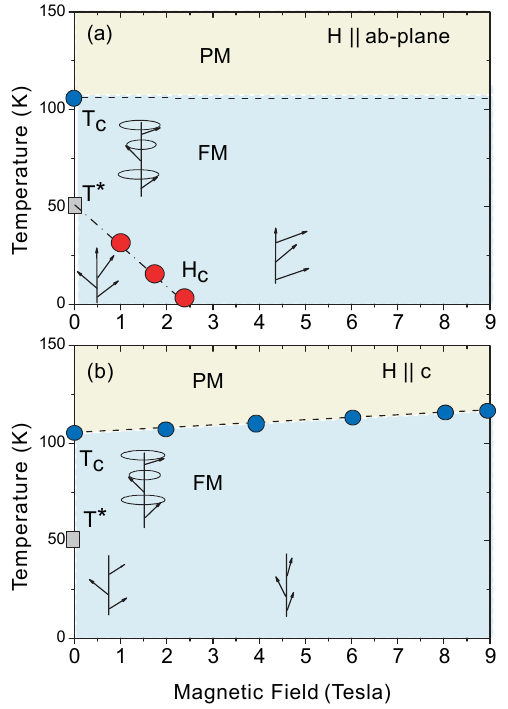}
    \caption{\textbf{Bulk phase diagram of \ce{Sr4Ru3O10}.} (a) The phase diagram from Raman spectra as a function of magnetic field $H|| ab$ and temperature $T$ showing the metamagnetic transition, where PM and FM denote paramagnetic and ferromagnetic phases, respectively. The transition temperature to the metamagnetic phase occurs at $T\sim50\mathrm K$ in $0\mathrm T$, and is suppressed as a function of in-plane field up to $B\sim 2.5\mathrm T$. (b) Phase diagram for $H||c$ as a function of temperature, with the ferromagnetic transition occuring at $T\sim100\mathrm K$. Figure reproduced from \citet{gupta2006field}.}
    \label{4310bulkphasediagram}
\end{figure}

\ce{Sr4Ru3O10} is an itinerant ferromagnet that consists of triple-layer stacks of \ce{RuO6} octahedra with alternating octahedral rotations between the layers, such that the outer two layers exhibit the opposite rotation compared to the inner layer.\cite{crawford_structure_2002} The octahedral rotation angle of the inner layer is slightly larger than that of the outer two layers, and likewise the Ru magnetic moment is slightly larger in the inner layer. 

The ferromagnetic transition of \ce{Sr4Ru3O10} occurs at $T\sim105\mathrm K$, with the ordered moment on the Ru atoms aligned mostly along the $c$-axis, but with evidences for a small canting.\cite{crawford_structure_2002, Iliev2005, gupta2006field, capogna_layer_2020} With decreasing temperature,  it undergoes a transition into an itinerant metamagnetic phase at $T\sim 50\mathrm{K}$ (see Fig.~\ref{4310bulkphasediagram}), which is already visible in the temperature dependence of the magnetic susceptibility at zero applied field through a transition from a high moment phase to a low moment state.\cite{crawford_structure_2002} The transition temperature of the metamagnetic phase is suppressed with in-plane magnetic field, reaching close to $0\mathrm{K}$ at a moderate field of $\mu_0H\sim 2.5\mathrm{T}$, where \ce{Sr4Ru3O10} enters a high-moment phase. There is evidence that the edge of the metamagnetic phase is accompanied by a second transition into a mixed phase from magnetotransport\cite{mao2006phase, fobes_phase_2007} and magnetization\cite{carleschi_double_2014, weickert_missing_2017} measurements. The magnetotransport curves at temperatures below $1\mathrm{K}$ show several steps in the resistivity as a function of magnetic field, due to the appearance of magnetic domains close to the transition temperature,\cite{fobes_phase_2007} observed in magneto-optical imaging and scanning Hall probe measurements.\cite{nakajima2009real} The highly anisotropic transport\cite{zhou_electronic_2005} and quantum oscillation\cite{Jo2007Quantumoscillations} measurements indicate a quasi-two dimensional electronic structure, contrary to what would be expected from the trilayer crystal structure of the material.

From a number of studies, \ce{Sr4Ru3O10} is found to exhibit a remarkably strong magnetoelastic coupling, evidenced for example by a large and anisotropic magnetostriction\cite{schottenhamel_dilatometric_2016}, and a magnetic ground state that becomes antiferromagnetic under hydrostatic pressure\cite{zheng_observation_2018}.

\subsection{Surface electronic structure}

\begin{figure}
    \includegraphics[width=\singlecolumnwidth]{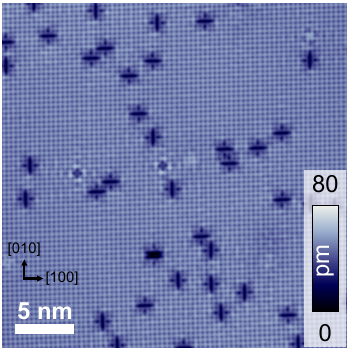}
    \caption{\textbf{Topography of \ce{Sr4Ru3O10}.} Topography of the SrO-terminated surface of \ce{Sr4Ru3O10}. It shows defects with different chirality, as expected from the octahedra rotations. Adapted from \citet{marques_spin-orbit_2024}.}
    \label{topo_4310}
\end{figure}

As for the other strontium ruthenates, high-quality surfaces are obtained from cleaving between the \ce{SrO} layers. The clean surface shows Ru-site defects which show a characteristic chirality due to the octahedral rotations (compare Fig.~\ref{topo_4310}), as well as CO-induced defects which break the $C_4$ symmetry\cite{stoger_high_2014}.

\begin{figure}[h!]
    \includegraphics[width=\singlecolumnwidth]{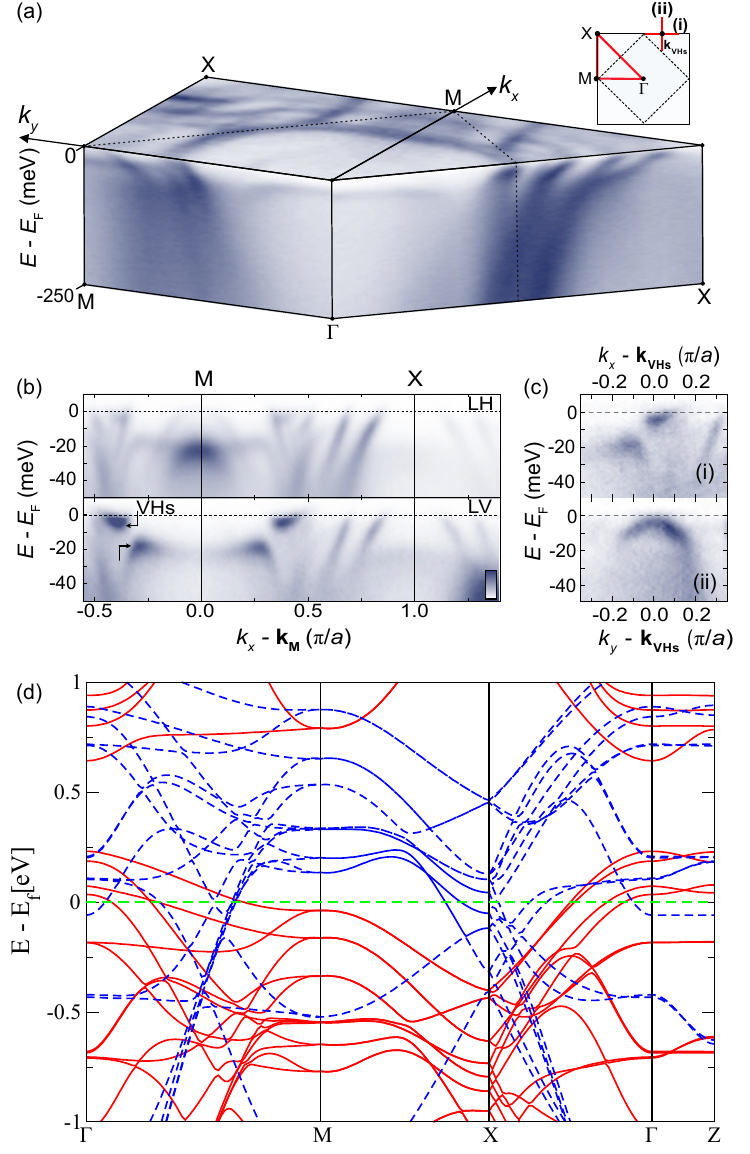}
    \caption{\textbf{ARPES of \ce{Sr4Ru3O10}.} (a) Band structure and Fermi surface of \ce{Sr4Ru3O10} measured by ARPES. From the cut along M-$\Gamma$-X over the one-atom unit cell, indicated in the inset, it is seen that the bands are sharp close to the Fermi energy, but then quickly become incoherent with increasing energy. (b) High-resolution cut showing the electronic structure close to the Fermi energy, clearly revealing the hybridization gap with the formation of two additional Van Hove singularities (indicated by arrows). The $d_{xz/yz}$ VHs at the M point is visible at about $25\mathrm{meV}$ binding energy, as well as a flat band around the $\Gamma$ point. (c) Zoom in around the VHs, showing the saddle-point nature of the VHs: panel i shows a cut along M-X though the VHs, and ii in the orthogonal direction with a downward dispersion. Figure adapted from \citet{marques_spin-orbit_2024}. (d) Spin-polarized bands of \ce{Sr4Ru3O10} calculated by DFT, without spin-orbit coupling. The blue dashed lines indicate spin-minority and the red lines indicate spin-majority. The Fermi level is indicated by a dashed green line. Figure adapted from \citet{gebreyesus_electronic_2022}.}
    \label{4310arpes}
\end{figure}

The band structure is again dominated by bands with $t_{2g}$-character, however due to the triple-layer structure and the ferromagnetic exchange splitting, the band structure of \ce{Sr4Ru3O10} is significantly more complex compared to the single- and double-layer compounds. Hence, assignment of the bands and even the geometry of the Fermi surface becomes difficult\cite{ngabonziza_fermi_2020}. While the material could be expected to be significantly less correlated than \ce{Sr2RuO4} and \ce{Sr3Ru2O7}, in ARPES measurements, the bands still become incoherent fairly quickly when going away from the Fermi energy, Fig.~\ref{4310arpes}(a), with sharp quasiparticles only visible up to $\sim 50\mathrm{mV}$ below the Fermi energy\cite{ngabonziza_fermi_2020,marques_spin-orbit_2024,watanabe_ferromagnetism_2024,ngabonziza_layer-dependent_2025}, similar to what is observed for both \ce{Sr2RuO4} and \ce{Sr3Ru2O7}. High-resolution ARPES measurements close to the Fermi level, Fig.~\ref{4310arpes}(b), reveal a VHs at $\sim25\mathrm{meV}$ binding energy at the M-point, and a hybridization gap at $0.3\pi/a$ from the M-point . Dispersions measured across the hybridization gap along two perpendicular directions, Fig.~\ref{4310arpes}(c), reveal that the upper edge of this hybridization gap is a saddle-point VHs. 

Despite the complexity of the electronic structure and the apparent importance of electronic correlation effects, DFT calculations still provide a good starting point for an understanding of the electronic structure\cite{gebreyesus_electronic_2022}, requiring, however, non-negligible renormalization. From comparing ARPES measurements with DFT calculations in the ferromagnetic state (Fig.~\ref{4310arpes}(d)), the observed VHs at the M point can be identified with a saddle point of the $d_{xz/yz}$ bands of spin-majority character below the Fermi level \cite{marques_spin-orbit_2024,ngabonziza_layer-dependent_2025}. The DFT calculations reveal a crossing close to the Fermi level between a spin-majority $d_{xz/yz}$ band and a spin-minority $d_{xy}$ band, with M-point VHs's below and above the Fermi level, respectively (Fig.~\ref{4310arpes}(d)). The bands hybridize at this crossing when spin-orbit coupling is included, originating a small gap, consistent with the observed hybridization gap in ARPES. It is similar to the SOC-induced  gap observed at the surface of \ce{Sr2RuO4}, however there it was between the spin-degenerate bands of $d_{xy}$ and $d_{xz/yz}$ orbital characters (see sect.~\ref{sro214socgap}).

\begin{figure}[h!]
    \includegraphics[width=\singlecolumnwidth]{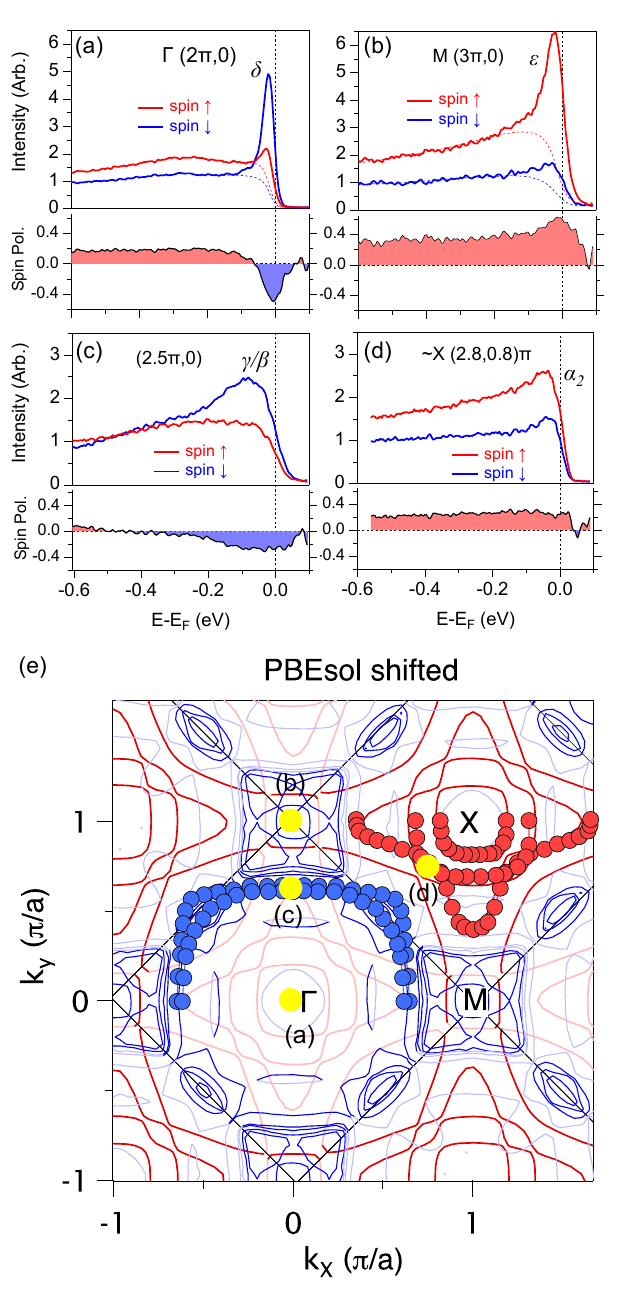}
    \caption{\textbf{Spin-polarized ARPES of \ce{Sr4Ru3O10}.} (a-d) Spin-polarized ARPES spectra taken at the points of the Brillouin zone indicated as yellow circles in (e), showing the spin-split nature of different features in the electronic structure. (e) Comparison of the Fermi surface contours extracted from ARPES (blue and red circles) with a DFT PBEsol bands including exchange splitting, renormalization by $2$ and Fermi level shift to fit the ARPES data. The yellow circles indicate where in the Brillouin zone (a-d) were taken. Blue represent bands of spin-minority and red of spin-majority character. Figure adapted from \citet{ngabonziza_layer-dependent_2025}.}
    \label{4310spin-arpes}
\end{figure}

Spin-resolved ARPES measurements\cite{ngabonziza_layer-dependent_2025} taken at distinct points of the Brillouin zone show spin-polarized bands at the $\Gamma$-point (Fig.~\ref{4310spin-arpes}(a)) and confirm a spin-majority character of the $d_{xz/yz}$ band VHs at the M-point (Fig.~\ref{4310spin-arpes}(b)). The spin-resolved ARPES measurements also show that the outer square pockets around the $\Gamma$-point have a spin-minority character (Fig.~\ref{4310spin-arpes}(c)) while the intermediate-sized square Fermi pocket has spin-majority character (Fig.~\ref{4310spin-arpes}(d)). It is consistent with the DFT calculations in the ferromagnetic state, and best agreement is found when including energy shift corrections of $\sim \pm0.10\mathrm{eV}$ to the spin-minority (-) and spin-majority (+) bands and for an overall renormalization of $2$, (Fig.~\ref{4310spin-arpes}(d)), with higher renormalization values up to $5$ needed for the narrower bands close to $E_{\mathrm{F}}$.\cite{ngabonziza_layer-dependent_2025} The renormalizations are expected to be orbitally dependent as in \ce{Sr2RuO4}, however DMFT calculations have not been reported so far. It is, however, valuable to compare to \ce{SrRuO3} -- in particular on the question of how the ferromagnetism affects the correlations. For \ce{SrRuO3}, (band averaged) renormalizations of $2.5\ldots 4.5$ are found for a Coulomb repulsion of $U=2.3\mathrm{eV}$ and Hund's coupling of $J=0.35\mathrm{eV}$\cite{dang_electronic_2015}. While in the non-magnetic phase, the renormalization increases with decreasing temperature, this increase is stopped in the ferromagnetic phase, seemingly suppressing the correlation effects. The renormalization becomes dependent on the spin-character of the bands, with a renormalization close to $4.5$ for the spin majority bands, and of about $2.5$ for the minority bands. Overall, it is interesting to observe that for a significantly different band structure than in \ce{Sr2RuO4}, the renormalization remains comparable. Aside from the renormalizations, the ARPES measurements are reasonably consistent with DFT calculations for the bulk\cite{ngabonziza_layer-dependent_2025}, suggesting that modifications due to the presence of the surface play a rather minor role here.
 
\subsection{Controlling VHs's with magnetic field}

\begin{figure}
    \includegraphics[width=\singlecolumnwidth]{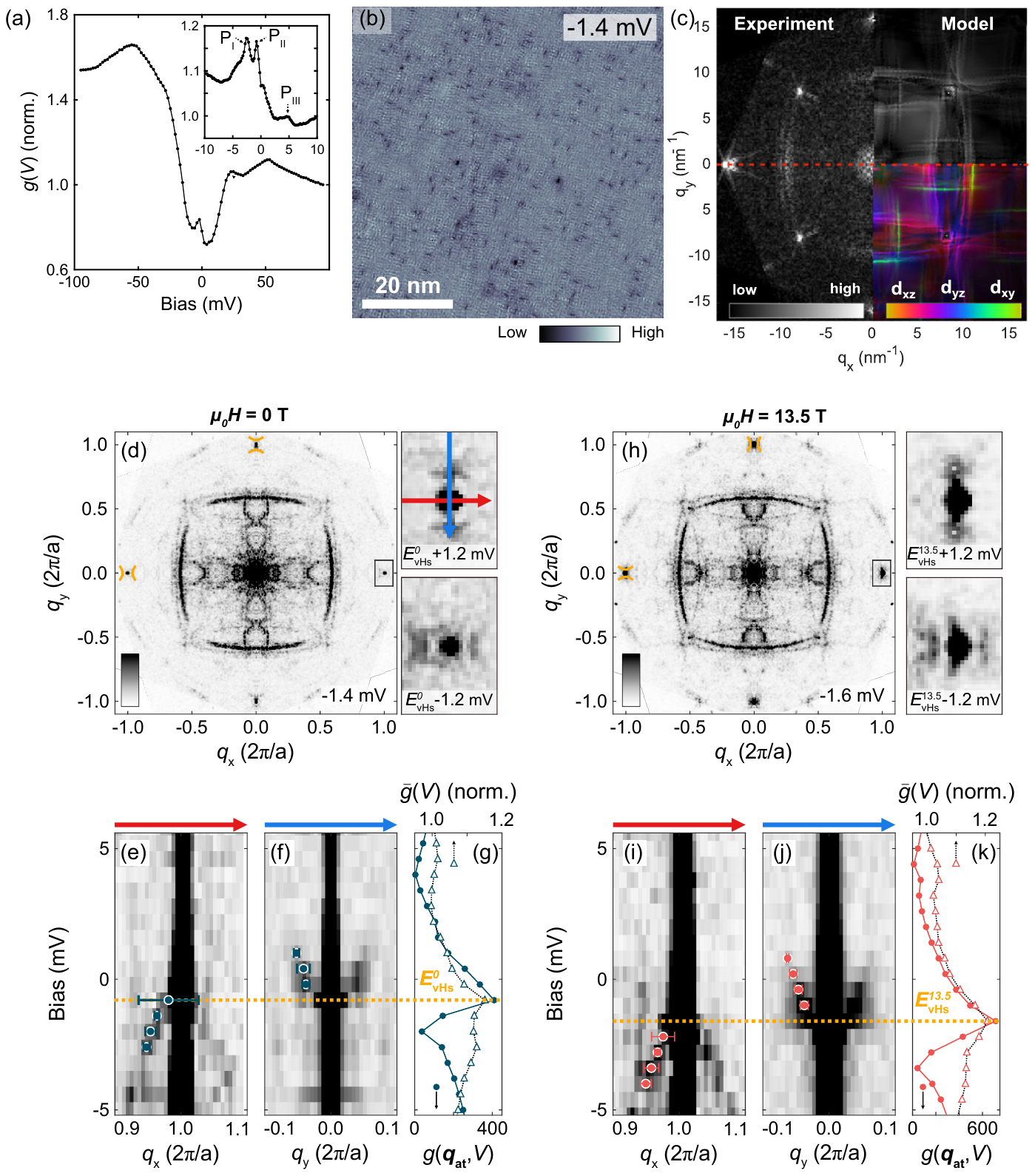}
    \caption{\textbf{Tunneling spectroscopy and QPI of the VHs in \ce{Sr4Ru3O10}.} (a) tunneling spectrum in a wide energy range, inset for energies close to the Fermi energy. (b) differential conductance map of \ce{Sr4Ru3O10} and (c) correpsonding Fourier transform. The right half is from a model calculation, showing that the split square is predominantly of $d_{xz/yz}$-character. (d)  QPI of the VHs in zero magnetic field, showing in insets (i) and (ii) the QPI at an energy above and below the energy of the VHS, highlighting its saddle point nature. (e-g) show the corresponding cuts along $\mathbf{q}=(1\pm\delta q,0)$ and $\mathbf{q}=(1,\pm\delta q)$ (e, f). (g) shows for comparison the spatially averaged differential conductance, demonstrating the the peak in the tunneling spectrum coincides with the energy of the VHs. (h) shows a cut along $\mathbf{q}=(0.5,q_y)$, showing the signatures of the VHs at the $\mathbf{q}=(0.5,0.5)$ points. (i-k) show the same measurements done in a magnetic field $\mu_0H=13.5\mathrm{T}$, showing the VHs shifted to lower energy, confirming its spin-majority character (Panels a, d-k adapted from \citet{marques_spin-orbit_2024}, panel b, c from \citet{benedicic_interplay_2022}).}
    \label{qpi4310}
\end{figure}

With ARPES measurements confirming the nature of the VHs close to the Fermi energy, STM can be used to establish its magnetic field dependence, information that can be use to relate the changes in the electronic structure to the metamagnetic properties. 

The tunneling spectra (Fig.~\ref{qpi4310}) obtained on \ce{Sr4Ru3O10} show remarkable similarity with those in \ce{Sr3Ru2O7} (compare Fig.~\ref{t_depend_327}(a)). In particular, the gap-like feature at $\pm 20\mathrm{meV}$ is present in both cases. In addition, a peak-like structure is seen at about $-3\mathrm{meV}$ (inset of Fig.~\ref{qpi4310}(b)), which in high-resolution spectra recorded at millikelvin temperatures can be seen to consist of four overlapping peaks (inset of Fig.~\ref{topo_4310}(b)). Real-space differential conductance maps show strong scattering patterns around all defects (Fig.~\ref{topo_4310}(c)).

Early studies of the quasi-particle interference of \ce{Sr4Ru3O10} at $1.8\mathrm{K}$ already identified a dominant square-like feature (see Fig.~\ref{topo_4310}(d)) due to scattering between bands of $d_{xz/yz}$ character \cite{benedicic_interplay_2022}, which from comparison with DFT calculations can be identified as spin-minority bands and is in agreement with the spin-resolved ARPES measurements shown in Fig.~\ref{4310arpes}(c).\cite{ngabonziza_layer-dependent_2025} 
QPI measurements with high energy resolution taken at temperatures below $100\mathrm{mK}$ enable mapping out the QPI signature of the Van Hove singularity related to the peak in the tunneling spectrum, compare Fig.~\ref{qpi4310}(a-d). The VHs can be most clearly seen around the atomic peak, highlighted by the rectangular frame in Fig.~\ref{qpi4310}(a). Details of that region in $\mathbf{q}$-space, Fig.~\ref{qpi4310}(a) right panels, show a dispersion in the horizontal and vertical for energies above and below the energy of the VHs. Energy cuts, Fig.~\ref{qpi4310}(b, c), reveal a saddle point like dispersion -- showing a hole-like dispersion in horizontal cuts (Fig.~\ref{qpi4310}(b)) and an electron-like dispersion in a vertical cut (Fig.~\ref{qpi4310}(c)). Despite the complex multi-band nature of the electronic structure, the QPI signal from this VHs is very clear. From QPI in magnetic field (Fig.~\ref{qpi4310}(f-j), one can clearly see the VHs moving to lower energies, confirming its identification with a spin-majority VHs\cite{marques_spin-orbit_2024}.

The magnetic field dependence shows that the whole structure around $-2\mathrm{meV}$ behaves as spin majority character, shifting to lower energies with field. The individual peaks in the spectra exhibit slightly different field dependencies, evidencing different apparent g-factors.\citet{marques_exchange-driven_2025}

A detailed understanding of the quasi-particle interference and the low energy electronic structure can be obtained from comparison of ARPES and QPI with calculations.\cite{marques_spin-orbit_2024} Using the continuum QPI calculations and the spectral function, one can directly relate the quasi-particle interference to ARPES data, enabling simultaneous matching of the tight-binding model for the band structure to data from both techniques. The QPI data can be described remarkably well by a tight-binding model that is based on just a single layer of \ce{Sr2RuO4} with octahedral rotations to mimic the surface layer and an exchange splitting as expected for a ferromagnet. Such a model captures the VHs which forms as a spin-orbit coupling induced hybridization gap in the electronic structure once the octahedral rotations that are present in the material (Fig.~\ref{lifshitztransition4310}(a)). As mentioned above, this is similar to the case of \ce{Sr2RuO4}\cite{chandrasekaran_engineering_2024}, however with the orbital character of the bands which cross flipped: where the spin-orbit coupling induced gap in \ce{Sr2RuO4} is due to hybridization between a heavy band of $d_{xy}$ character and a light band of $d_{xz/yz}$ character (compare section \ref{sro214socgap}). Here, the hybridization gap is between a heavy band of $d_{xz/yz}$ character of spin majority character and a light band of $d_{xy}$ character of spin minority character. The differences in orbital character directly impact how the gap appears in the tunneling spectrum. The gap emerging from an avoided crossing of bands with different spin character also has direct consequences for the apparent $g$-factor of the field-dependence of the VHs -- the exact slope of the field dependence of the VHs  depends on the dispersions of the two bands from which they originate, explaining the variation in the field dependence seen experimentally\cite{marques_exchange-driven_2025}. 

The band structure obtained from this model is, apart from band renormalizations, consistent with what is obtained from first-principles calculations.\cite{gebreyesus_electronic_2022}

\subsection{A microscopic model for metamagnetism}

\begin{figure*}[!h]
    \begin{center}
    \includegraphics[width=\doublecolumnwidth]{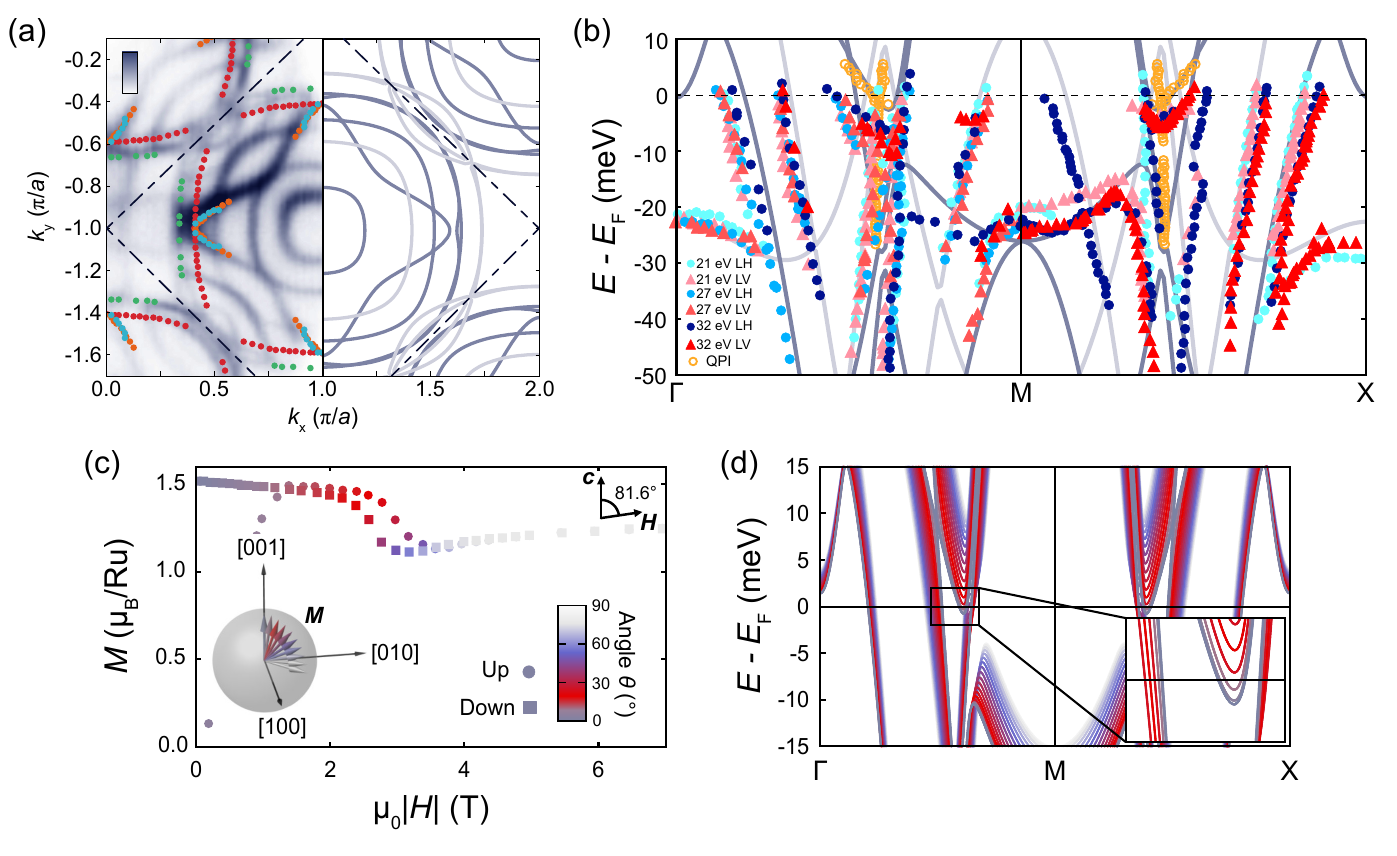}
    \end{center}
    \caption{\textbf{Comprehensive picture of electronic structure and spin-orbit-coupling-driven Lifshitz transition.}  
    \textbf{a,b}, Comparison of the minimal model for the low-energy electronic structure with spin-orbit coupling to the electronic structure extracted from ARPES and QPI, showing excellent overall agreement. (a) shows a constant energy cut from ARPES (left side) with the QPI data superimposed, right half shows the tight-binding model for the surface layer (dark grey lines), and addition light grey lines arising from subsurface layers. (b) dark lines show the model as fit to the QPI data, light lines additional bands arising due to the multilayer nature of the material, coloured points the dispersion extracted from ARPES and open yellow circles the dispersion extracted from QPI. \textbf{c}, Magnetization $\mathbf{M}$ of bulk \ce{Sr4Ru3O10} as a function of the in-plane component $\mu_0H_{||}$ of a field $\mu_0\textbf{H}$ applied at an angle of $81.6^\circ$ from the $c$-axis (data reproduced from Fig.~2 of \cite{weickert_missing_2017}). Round symbols show the magnetization during the up-sweep starting from a zero-field cooled state, and square symbols when ramping the field down again. The metamagnetic transition can be seen at an in-plane field of about $2.8$~T. The angle of the magnetization with respect to the $c$-axis is encoded in the color and illustrated in the inset in the lower left corner.
    \textbf{d}, Band structure of the minimal model for magnetization along the $[001]$-axis ($\theta=0^\circ$) and with increasing angle $\theta$ towards the in-plane $[110]$-direction ($\theta=90^\circ$). The axes are relative to the tetragonal unit cell.  The inset shows a close-up around the VHs, showing in more detail the curves for angles from $\theta=0^\circ$ to $\theta=25^\circ$. (adapted from \citet{marques_spin-orbit_2024}).
    }    
    \label{lifshitztransition4310}
\end{figure*}

A comprehensive comparison of the QPI and ARPES data is shown in Fig.~\ref{lifshitztransition4310}(a, b). Overall, there is excellent agreement, though clearly the ARPES data exhibits additional bands compared to the QPI. This can be rationalized by the different probing depth of the two techniques (compare section~\ref{probingreal}): ARPES probes the electronic states up to about $1\mathrm{nm}$ deep, whereas QPI probes the wave function overlap between the states in the sample and those of the tip which typically decay within a few \AA. This explains why a model based on a single layer of \ce{Sr2RuO4} can match the QPI so well in a material with dozens of bands crossing the Fermi energy.  

The model can be used to attempt to rationalize the metamagnetic behaviour of \ce{Sr4Ru3O10}: the metamagnetic transition is seen with in-plane magnetic field, which rotates the magnetization from its easy axis out-of-plane direction into the sample plane. To link the electronic structure model to the field-dependence of the macroscopic properties, in the model the angle of the magnetization with applied field extracted from magnetization data is changed (Fig.~\ref{lifshitztransition4310}(b))\cite{weickert_missing_2017}. If one inserts this angle into the model for the electronic structure, indeed a Lifshitz transition is found for an in-plane field corresponding to the one at which the metamagnetic transition is observed in bulk samples (Fig.~\ref{lifshitztransition4310}(c)).

\subsection{Surface magnetism and domain physics}
To be able to use quantum materials for device applications, it is desirable to control and switch their properties between discrete states, with reproducible manipulation and read-out of that switching, ideally both in an electronic fashion. For \ce{Sr4Ru3O10}, evidence for discrete switching has been seen in bulk crystals in magnetotransport experiments\cite{fobes_phase_2007}. The switching behaviour was interpreted as a consequence of domain formation and physics, where parts of the sample switch under an applied field. Recently, such switching behaviour has also been observed on an atomic scale at the surface using Scanning Tunneling Microscopy.\cite{marques_exchange-driven_2025}
The measurements have shown that the influence of the surface does not only affect the electronic structure and results in emergent phenomena, but can also leave a fingerprint in other properties due to the modified environment and symmetry the surface layer is exposed to. 

\begin{figure}
    \begin{center}
    \includegraphics[width=\singlecolumnwidth]{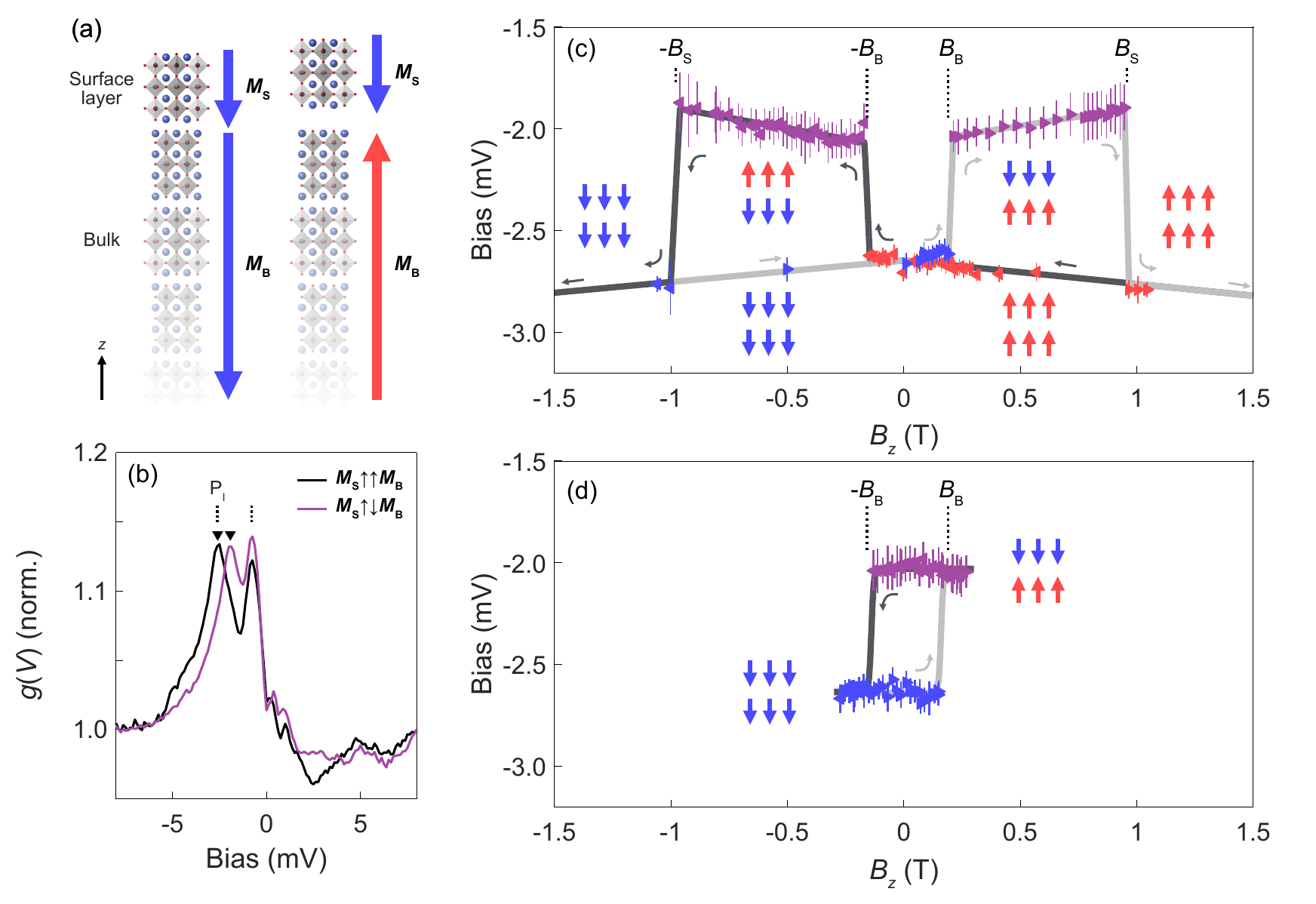}
    \end{center}
    \caption{\textbf{Surface magnetism probed by VHss.}  
    \textbf{a}, Model of the surface and first few bulk layers in \ce{Sr4Ru3O10} with the surface layer parallel (left) or antiparallel (right) magnetized compared to the bulk of the material. Dependent on the relative orientation of the magnetization, the surface layer will also exhibit a small structural change (not drawn to scale). 
    \textbf{b}, Tunneling spectra acquired for the surface magnetization parallel (black line) and antiparallel (purple line) to that of the bulk, showing a small shift in the energy of the VHs by about $0.6\mathrm{meV}$. Tracking the peak P as a function of field allows recording magnetization curves.
    \textbf{c}, Hysteresis loop acquired by tracking the peak position of the VHs P in (b) as a function of field during a field loop. Two transitions can be seen in each field ramp, which can be linked to the bulk and surface magnetizations switching, respectively.
    \textbf{d}, Hysteresis loop in a smaller field range, where only the bulk switches magnetization while the surface retains the same magnetization throughout.
    Fig. adapted from \citet{marques_exchange-driven_2025}.
    }    
    \label{surfacemagnetism4310}
\end{figure}

At the surface of \ce{Sr4Ru3O10}, the VHs's detected in tunnelling spectroscopy can be used as semaphores signaling the magnetic configuration of the surface layer.  Fig.~\ref{surfacemagnetism4310}(a, b) shows how the tunneling spectrum changes between ferromagnetic and antiferromagnetic alignment of the magnetizations of the surface layer and the bulk of the material. The VHs labelled with $\mathrm{P_I}$ is about $0.6\mathrm{meV}$ lower in energy for ferromagnetic alignment compared to antiferromagnetic alignment. The magnitude of the shift is comparable to the exchange interaction expected between adjacent triplet layers of \ce{Sr4Ru3O10} and provides a marker that can be traced to map out how the relative magnetization between the two changes with an applied field. In Figure~\ref{surfacemagnetism4310}(c, d), the position of peak $\mathrm{P_I}$ is plotted as a function of applied field for a full magnetization loop that aligns both surface and bulk at its turning points (c), and for a loop where only the bulk magnetization changes (d), but the field direction is reverted before the surface layer follows. The measurements demonstrate that the surface and bulk coercive fields differ significantly, enabling field control of the magnetic configuration of the surface/bulk system. It is worth noting that the field $B_\mathrm{B}$, at which the bulk switches, is fully consistent with the coercive field determined in bulk magnetization measurements.\cite{marques_exchange-driven_2025}

\begin{figure}
    \begin{center}
    \includegraphics[width=\singlecolumnwidth]{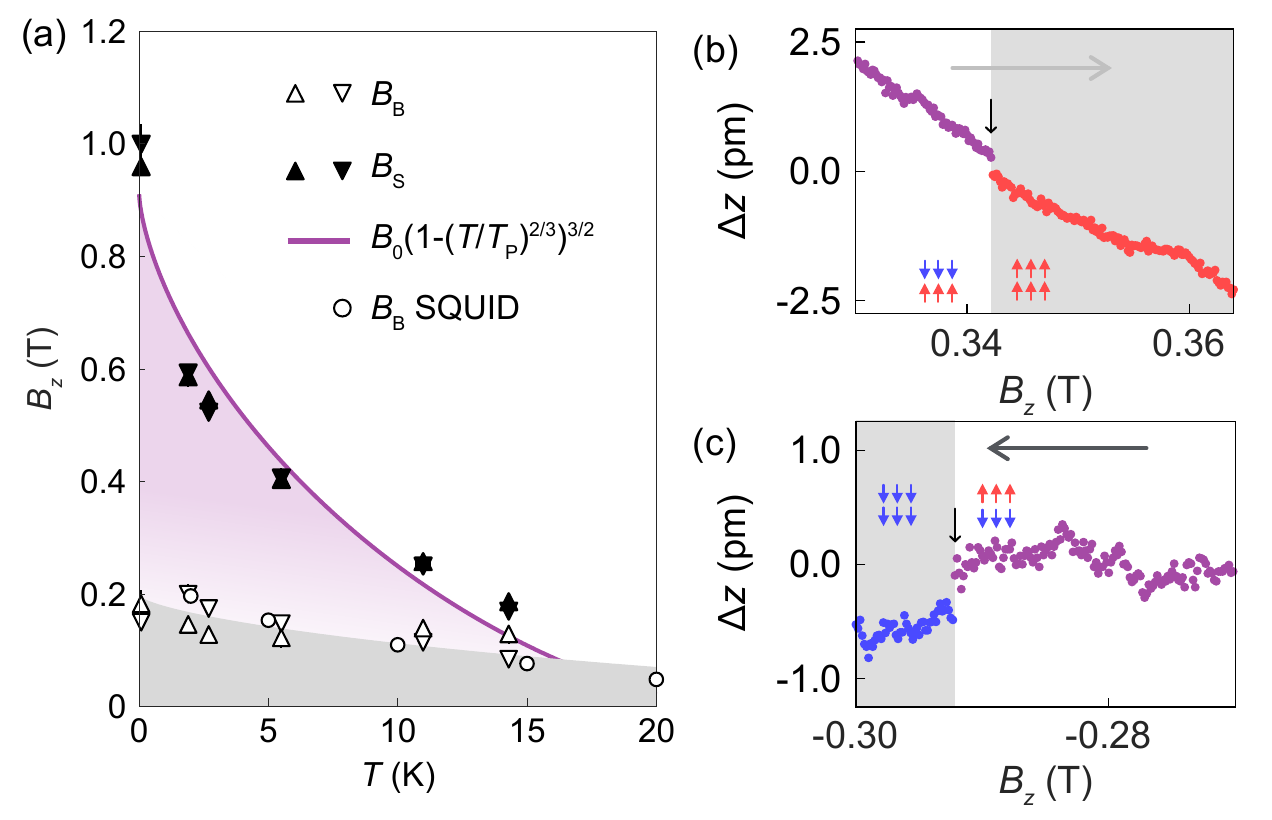}
    \end{center}
    \caption{\textbf{Surface magnetic phases of \ce{Sr4Ru3O10}.}  
    \textbf{a}, Magnetic phase diagram as a function of temperature and field of the bulk and surface of \ce{Sr4Ru3O10}, showing the surface and bulk coercive field as a function of temperature. The surface behaviour can only be described by a model for 2D ferromagnetism and with strong pinning of the domain walls.
    \textbf{b, c}, tip height $z$ recorded while ramping the magnetic field to positive/negative fields, showing a small jump when the surface magnetization changes from antiparallel to parallel relative to the bulk of the material. 
    Fig. adapted from \citet{marques_exchange-driven_2025}.
    }    
    \label{surfacephases4310}
\end{figure}

The mechanism of the increased coercive field of the surface layer can be traced back to strong pinning of domain walls, likely at defects that only exist in the surface layer. Fig.~\ref{surfacephases4310}(a) shows the temperature dependence of the switching fields of the bulk and the surface, as well as comparison to a model with strong pinning, showing excellent agreement. Through the ability to switch only the magnetization of the surface layer, one can trace the structural changes that accompany the change in magnetic configuration. Figs.~\ref{surfacephases4310}(b,c) show traces of the tip height $z$ recorded while the magnetic field is ramped, showing jumps when the surface magnetization aligns with the bulk magnetization due to the magnetostructural coupling in \ce{Sr4Ru3O10}.\cite{marques_exchange-driven_2025} What is found experimentally is a contraction of the sample by about $350\mathrm{fm}$ when the magnetization of the surface and the bulk becomes aligned. This behaviour is consistent with the magnetostriction of the bulk of the material, which exhibits a maximum at the bulk coercive field of $\sim0.1\mathrm{T}$ and then decreases with increasing magnetic field\cite{schottenhamel_dilatometric_2016}.

The magnetostriction is an example where DFT calculations miss part of the picture: despite capturing the general structural relaxations in the material, they appear to fail at describing the change in the interlayer distance between ferromagnetic and antiferromagnetic coupling\cite{marques_exchange-driven_2025}, which is underestimated by almost an order of magnitude. Arguably, both, the small structural change as well as the small energy scales involved due to an interlayer coupling of only about $1\mathrm{meV}$ are at the limit of the resolution of DFT calculations, however, at the same time, this highlights that DFT appears to underestimate electron--lattice coupling in this correlated electron material.

%% file: summary.tex
\section{Conclusions and future directions}
The study of the surfaces of the Ruddlesden-Popper series of the strontium ruthenates, as well as the approach to fuse information from multiple surface spectroscopies to achieve a consistent picture, holds promise for a better future understanding and control of the properties of these materials.
\subsection{Insights into the physics of ruthenates}
The spectroscopic work reviewed here exposes a number of commonalities in the electronic properties of the strontium ruthenates, that are expected to play a role not only for the surface physics but also for their bulk properties. Key threads that emerge are (1) the presence of Van Hove singularities in the vicinity of the Fermi energy, where vicinity here means on a scale of less than $15\mathrm{meV}$, and (2) the importance of spin-orbit coupling and small octahedral rotations for the formation of these Van Hove singularities. Both have significant implications for the tunability of their electronic structure by external parameters such as magnetic field or strain. It is astonishing that in three material systems, across electronic structures affected by surface reconstruction, bilayer splitting and magnetism and strong electronic correlations, in each case the key motif of the electronic states near the Fermi energy remains quite similar. The detailed knowledge of the electronic structure from combined characterization by ARPES and STM offers at the same time a unique opportunity to gain a microscopic understanding of their properties, and allows us to revisit the key questions about an understanding of the properties of the ruthenates.

\subsubsection{What is the nature of the superconducting state in \ce{Sr2RuO4}?}
While STM is blind to the superconductivity in \ce{Sr2RuO4} due to the octahedral rotations in the surface layer, the detailed understanding that can be gained of the electronic structure and advanced modeling using functional renormalization group calculations allow us to draw some key conclusions nevertheless: (1) the suppression of superconductivity in the surface layer is captured in models for the pairing interactions based on spin-fluctuation pairing due to a suppression of those fluctuations.\cite{profe_magic_2024}  (2) throughout the phase diagram as a function of octahedral rotation and uniaxial strain, for spin-fluctuation mediated pairing a $d_{x^2-y^2}$ symmetry of the order parameter is expected, suggesting a state with singlet pairing. The increased superconducting transition temperature with uniaxial strain\cite{steppke_strong_2017} is correctly reproduced by these models\cite{profe_competition_2024}, which is suggestive that they capture the dominant physics. For a conclusive statement about the pairing symmetry and mechanism, however, to this date a phase sensitive measurement, e.g., through neutron scattering\cite{jenni_neutron_2021} or phase-referenced QPI, is missing. Alternatively, the condensation of the rotational mode at the surface may substantially modify the phonon spectrum and the coupling between the lattice modes and the electronic states. Establishing whether these changes contribute to the suppression of superconductivity would require a quantitative comparison of the electron–phonon coupling in the reconstructed and unreconstructed structures.

\subsubsection{What is the origin of the field-induced nematicity in \ce{Sr3Ru2O7}?}
Ever since its discovery, the field-induced nematicity detected in transport in \ce{Sr3Ru2O7} has captivated theorists, due to the possible links to nematicity in quantum Hall systems and in other strongly correlated materials. Recently, an interpretation based on spin-density wave physics became more accepted due to the evidence of field-controlled order from neutron scattering\cite{lester_field-tunable_2015}. This interpretation however is difficult to reconcile with the continuous dependence of the transport anisotropy on the in-plane field direction.\cite{brodsky_strain_2017} STM measurements in vector magnetic fields support models where the driving force behind the nematicity is the interplay of (ferro-)magnetism and spin-orbital coupling, which opens hybridization gaps on parts of the Fermi surface dependent on the direction of the applied magnetic field. Such a model was previously proposed to explain the nematicity in the bulk, here we demonstrate its relevance for the surface electronic structure, suggesting that the two might have a common origin.\cite{raghu_microscopic_2009} 

\subsubsection{What drives the metamagnetism in \ce{Sr4Ru3O10}?}
From a detailed characterization of the electronic structure using scanning tunneling microscopy and ARPES, one can show that the same interplay between ferromagnetism and spin-orbit coupling that results in the field-induced nematicity in \ce{Sr3Ru2O7} can give rise to a field-driven Lifshitz transition in \ce{Sr4Ru3O10}. This mechanism would suggest that the metamagnetism is a consequence of Van Hove singularities in proximity of the Fermi energy, and a spin-orbit coupling mediated coupling of the energy of the VHs to the magnetic field. In this scenario, it is not simply a Zeeman-driven Lifshitz transition that triggers the metamagnetic phase, but rather the spin-orbit coupling mediating a \emph{magnetization-direction-dependence} of the energy of the VHs, with more dramatic changes to the electronic structure already in moderate fields than expected otherwise.

In the following, we will discuss some of the broader implications also for other classes of materials.

\subsection{Surface vs bulk properties}
One of the hallmarks of the physics of strongly correlated electron systems is a much stronger response of physical properties to rather modest stimuli than would be expected in a mean-field picture. It should therefore not come as a surprise that the surfaces of these materials exhibit properties that can be quite different from their bulk properties. The strontium ruthenates provide a particularly good test case to establish these differences: because of the quasi-2D nature of their electronic structure, the vicinity of Van Hove singularities to the Fermi energy and layers that are rather decoupled and hence their description as separate entities is actually meaningful. We show here that in order to derive understanding of bulk properties from surface spectroscopies a proper assessment of the impact of the surface layer on the structure, electronic structure and ground state of the surface layer is required. In two of the examples presented here, \ce{Sr2RuO4} and \ce{Sr3Ru2O7}, the surface exhibits a different ground state compared to the bulk, but also in \ce{Sr4Ru3O10} there are subtle but clearly detectable differences between the surface and the bulk through a different magnetic behaviour of the surface layer compared to the bulk. From a detailed understanding of these differences, new and valuable insights can be derived, which contribute to new insights into the physics of correlated electron systems but also the bulk properties of the materials as demonstrated here. 

Beyond just noticing that the surface exhibits a different ground state compared to the bulk, an interesting observation is that the surface appears to stabilise incipient instabilities of the bulk: in \ce{Sr2RuO4}, the bulk of the material exhibits a soft phonon mode at the zone corner due to octahedral rotations\cite{braden_structural_1998}, while in the surface layer, that octahedral rotation is frozen out\cite{matzdorf_ferromagnetism_2000} resulting in the surface reconstruction. In \ce{Sr3Ru2O7}, the bulk is paramagnetic with a transition to a polarized state with applied field\cite{perry_metamagnetism_2001}, whereas the surface appears already in a polarized state in zero magnetic field\cite{naritsuka_compass-like_2023}. The surface hence appears to be what tips the system into a new ground state, which appears as a leading instability of the bulk. In general, there may be a number of reasons for this tendency to stabilize metastable phases of the bulk, including possible charge transfer due to the surface termination and the formation of a surface dipole, as well as small vertical relaxations which effectively mimic a situation under pressure\cite{rivero_predicting_2017}. 
This picture of the surface stabilizing a different ground state from the bulk carries over to other correlated materials, both within the family of ruthenate perovskites and beyond. Recently, for example, for \ce{Ca3Ru2O7}, a surface-stabilized Mott insulator has been found, while the bulk remains metallic, again a case where this stabilization is due to small structural differences in the surface layer.\cite{halliday_correlated_2026,Markovic2020}

There are many examples where the differences between bulk and surface properties are even more dramatic and not driven by structural distortions, but surface polarity and charge transfer, such as, for example, in the delafossite oxides\cite{sunko_maximal_2017,yim_quasiparticle_2021}, the copper-oxide high temperature superconductors\cite{hossain_situ_2008} and  iron pnictides\cite{zheng_direct_2024}. In particular in the cases of the copper-oxide and iron-based superconductors, the differences can often be inferred from the differences in the charge carrier concentration in the surface layer. 

We are looking forward to more insights that can be gained from studying other quantum materials in regimes not accessible in the bulk and the enlarged parameter space and enhanced control afforded by the presence of the surface. We expect that such studies will become more challenging where the surface and bulk can not be as clearly separated as is the case for the Ruddlesden-Popper ruthenates or delafossite oxides. In materials which have a more isotropic electronic structure, such as intermetallic heavy fermion compounds or kagome materials, the delineation of what constitutes the surface region and where the bulk properties are recovered will be more ambiguous.

\subsection{DFT calculations in a correlated metal}
While DFT calculations fail to capture some of the details of the band structures and do not always represent the relative occupations of bands correctly, in the ruthenates they serve as a valuable starting point to understand the low energy electronic structure. In all cases discussed here, the DFT calculations have provided a valuable initial guess for the band structures, and while correlations result in significant changes such as band renormalizations, here they do not change the overall characteristics of the band structure. Using them as a starting point also provides a route to realistic simulation of the wave function overlaps for QPI calculations which can then be directly compared to STM measurements.
Structural relaxation of surface slabs capture qualitative features of the surface structure, e.g., when compared to the surface structure obtained from IV-LEED, despite the importance of electronic correlations beyond DFT and the significant band renormalisations that are observed. This suggests that on the scales of chemical bonds, the correlation effects play a rather minor role. On the other hand, for phenomena where electron correlations are important, DFT does not provide accurate predictions or a framework for the inclusion of electronic correlations is missing. This is apparent here in the case of \ce{Sr4Ru3O10}, where the magnetostriction is not reproduced in DFT\cite{marques_exchange-driven_2025}, but also in general the estimation of electron-phonon coupling in quantum materials appears still challenging. 

\subsection{Electronic correlation effects}
When comparing the band structure obtained from tight-binding parameterizations to the spectral function as measured by ARPES or QPI, the most obvious deviation from the single-particle behaviour beyond renormalization is the loss of coherence with increasing energy $|E|$. Otherwise the description of the electronic structure is often consistent, and, in the case of QPI, also its field dependence. In particular, it appears that across the series, especially for \ce{Sr2RuO4} and \ce{Sr4Ru3O10}, similarly an orbitally-dependent band renormalization by a factor between 2 to 5 is required. In principle one would have expected the system to become less correlated on entering the ferromagnetic state, as is, for example, observed in DMFT calculations for \ce{SrRuO3}\cite{kim_nature_2015}. We note though that despite tremendous progress in the ability to carry out DMFT calculations for ever more complex systems, in the energy range and for the low temperatures required to model the correlated phases in the ruthenates and QPI experiments, they are very challenging to carry out. With Monte-Carlo-based methods to solve the impurity problem, it is computationally prohibitively expensive to go significantly below $\sim30\mathrm{K}$ (see, e.g., \cite{tamai_high-resolution_2019}), whereas techniques that can naturally reach those regimes, such as Numerical Renormalization Group theory calculations, are currently not possible for systems where the orbitals are not orthogonal.\cite{kugler_strongly_2020}

\subsection{Imaging electronic structure in real and momentum space}
The high quality surfaces and quasi-two-dimensional electronic structure of the ruthenate oxides provide an ideal model system to establish a full understanding of the two-dimensional electronic structure, enabling detailed studies from the combination of angle resolved photoemission spectroscopy and quasi-particle interference. Using two independent methods aids in separating what the processes that, e.g., contribute to the tunneling and thus contribute towards a quantitative understanding of the physics of strongly correlated electron materials. We have shown that excellent agreement can be reached between calculations, ARPES and QPI, providing tight-binding models of the surface electronic structure with sub-millielectron volt precision. Similarly, good agreement has been seen for the closely related \ce{Sr2RhO4}, where also excellent agreement with quantum oscillations has been observed.\cite{battisti_direct_2020} We expect parallels to the Ruddlesden-Popper series of the nickelates, where recently superconductivity has been discovered\cite{sun_signatures_2023} and also a delicate interplay between structural distortions and the superconducting state is observed.

In the future, to achieve a more quantitative understanding of the physics of quantum materials and their low energy electronic structure, the electronic correlation effects could be included in a more \emph{ab-initio} approach by basing the calculations of QPI and the spectral function on DMFT calculations of the Green's function, as done, e.g., in \citet{rhodes_revealing_2026} for \ce{Sr2RuO4}.
An important shortcoming of the current description of low energy electronic structure of quantum materials is that bosonic effects and, in the case of QPI, inelastic tunneling are usually neglected. For QPI, this on one hand means that the modelling misses out a potentially non-negligible contribution to the tunneling current, but, more importantly, it discards information about the physics of the material encoded in the inelastic contribution, which will contain contributions from phonon and magnon excitations. In the ruthenates, there is, for example, some evidence of inelastic vibrational excitations at about $40\mathrm{meV}$ originating from vibrational modes of the \ce{SrO} surface\cite{wang_quasiparticle_2017}. While these might be considered unimportant for the physics of the material, lower lying excitation of bosonic modes, such as, for example, coupling to spin excitations, is not accounted for. An approach that would also incorporate these effects would be highly desirable, as it should enable extraction of the coupling of quasiparticles to the bosonic modes in the material, magnons or phonons, quantitatively and, in some materials, may even allow measuring the dispersion of the bosonic modes. A quantitative assessment of the coupling of the quasiparticles to bosonic modes might provide the missing link in our understanding of unconventional superconductivity in ruthenates and other correlated materials.

\subsection{Outlook}
While the surfaces of the bulk materials for the strontium ruthenates are now fairly well understood, there is a clear path how future experiments can build on these advances to control emergent states in ruthenates:

\subsubsection{In-operando imaging of control of emergent phases}
Developing the capability for in-operando imaging of the transitions of emergent phases will enable characterization of the dynamics of these phase transitions and optimizing the stability of the ground state, as well as, e.g. pinning and domain wall dynamics. For single crystal samples, magnetic field is the most straightforward \textit{in-situ} tuning parameter in STM measurements, which however is unsuitable for ARPES for any sizeable field. Other tuning parameters are desirable for miniaturization and possible exploitation in device geometries. Uniaxial strain\cite{hicks_piezoelectric-based_2014}, applied current\cite{suen2024electronic} and gating\cite{xie2019spectroscopic, jiang2019charge,nguyen2019visualizing} provide alternatives that are compatible with both ARPES and STM. ARPES studies of device structure benefit strongly from the development of nano-ARPES, which enables spatial mapping of the band structure. For STM measurements, the main challenge is to locate device structures and, for uniaxial strain, the more confined measurement space. 

\subsubsection{Imaging of emergent phases in thin films}
So far, with some notable exceptions, atomic scale imaging and spectroscopy on transition metal oxides has been carried out largely on bulk samples, because the surfaces of thin film samples have been hard to achieve with comparable quality to the best bulk crystals. While for a long time, it proved challenging to grow films of \ce{Sr2RuO4} that exhibited superconductivity, the last few years have seen tremendous progress in the quality of such films\cite{shai2013quasiparticle,goodge_disentangling_2022}, with multiple reports of films that have comparable transition temperatures as bulk samples\cite{uchida_molecular_2017,nair_demystifying_2018}. So far, we are not aware of studies of such films with STM, however if they achieved a similar level of surface quality as obtained for single crystals it would open up a whole new range of opportunities by tuning the materials into regimes that are neither achievable in the bulk nor at the surfaces of single crystals, and would allow probing the emergent quantum states in these systems in the true 2D limit. Thin films, grown, e.g., by molecular beam epitaxy, enable a layer-by-layer control of the stoichiometry far beyond what is possible in single crystals\cite{schlom_perspective:_2015}, as well as control of structural distortions via biaxial strain by the choice of the substrate\cite{sajeev2026electronic}. It opens up the opportunity to stabilize new designer electronic states. Controlled thin film growth would also enable the growth of device structures for gating of the surface layer and thus \emph{in-situ} control of the charge carrier concentration.

\subsubsection{Imaging of non-equilibrium states in transition metal oxides} 
The detailed knowledge of the interplay of structural and electronic degrees of freedom in the strontium ruthenates enables informed assumptions of the response of the electronic system to the excitation of specific phonon modes. In particular exciting the rotational mode in the ruthenates will have fairly well established signatures in the density of states which could be probed experimentally. With the development of THz pump-probe STM\cite{cocker_ultrafast_2013,cocker_tracking_2016,garg_attosecond_2020} and ever-increasing spectral resolutions and possibility for mode-selective pumping in time-resolved ARPES\cite{gerber_femtosecond_2017,hein_mode-resolved_2020,boschini_time-resolved_2024}, such experiments should come into reach and provide smoking-gun evidence to confirm the nature of light-induced non-equilibrium phases in quantum materials\cite{fausti_light-induced_2011,mankowsky_nonlinear_2014}, but here in a clean system where the low energy physics is robustly established. 

As we hope to have shown in this review, the surfaces of the strontium ruthenates provide excellent model systems to study correlated electron physics spectroscopically. The characterization of the electronic structure over a wide parameter range, as a function of energy, magnetic field, strain, and temperature, has provided benchmark spectroscopic data of a quality difficult to obtain in many other correlated materials, and has allowed quantitative comparison with theory and microscopic models. Through this, surface probes have provided insights not only into surface properties -- of substantial interest in their own right -- but also to the bulk phenomenology of these systems, which remain topics of intense interest and current debate. We are confident that the surfaces of these systems will remain active playgrounds for further exploration of the rich correlated physics of ruthenates, and in helping to unlock their ultimate secrets.

\begin{acknowledgments}
We acknowledge insightful discussions with numerous collaborators and colleagues over many years, including: Felix Baumberger, Izidor Benedičič, Siri Berge, Joseph Betouras, Rebecca Bisset, Anirudh Chandresakaran, Hugo Decitre, Matteo Dürrnagel, Antoine Georges, Alex Gibbs, Olivier Gringas, Daniel Halliday, Tetsuo Hanaguri, Christoph Heil, Clifford Hicks, Peter Hirschfeld, Andreas Kreisel, Fabian Kugler, Andy Mackenzie, Edgar Abarca Morales, Philip Murgatroyd, Yoshiko Nanao, Masahiro Naritsuka, Jonas Profe, Andreas Rost, Emil Rozbicki, Tilman Schwemmer, Kyle Shen, Veronika Sunko, Anna Tamai, Christopher Trainer, Roser Valenti and Antonio Vecchione.

CDAM acknowledges support from portuguese national funds through FCT – Fundação para a Ciência e a Tecnologia, I.P., under the Individual Call to Scientific Employment Stimulus - 7th Edition (CEEC Individual) – 2024.11253.CEECIND. CDAM and PW acknowledge support from the Leverhulme Trust through Research Project Grant RPG-2022-315 and CDAM, PW and PDCK from UKRI through UKRI1107, LCR from UKRI3345, and PDCK from the Leverhulme Trust through Research Project Grant RPG-2023-256.
\end{acknowledgments}